\documentclass[aps,prl,reprint,groupedaddress,longbibliography,floatfix,secnumarabic,nofootinbib]{revtex4-2}
\usepackage{titletoc}
\usepackage{amsmath,amssymb,amsthm,bm,graphicx}
\usepackage[colorlinks=true,allcolors=blue,bookmarksnumbered=true,hypertexnames=false]{hyperref}
\hypersetup{
  pdftitle={Thermodynamic Precision Limits in Non-Abelian Quantum Transport},
  pdfauthor={Hongzhen Chen}
}

\newtheorem{theorem}{Theorem}

\titlecontents{section}[1.78em]{\addvspace{.15em}}
  {\contentslabel[\thecontentslabel.]{1.78em}}{}{\hfill\contentspage}
\titlecontents{subsection}[4.63em]{}
  {\contentslabel[\hfill\thecontentslabel.\hspace{.45em}]{2.85em}}{}{\hfill\contentspage}

\begin{document}

\title{Thermodynamic Precision Limits in Non-Abelian Quantum Transport}

\author{Hongzhen Chen}
\email{hzchen@szu.edu.cn}
\affiliation{Institute of Quantum Precision Measurement, State Key Laboratory of Radio Frequency Heterogeneous Integration, College of Physics and Optoelectronic Engineering, Shenzhen University, Shenzhen, China}

\date{\today}

\begin{abstract}
Thermodynamic uncertainty relations reveal a fundamental trade-off between single-current precision and dissipation.
Realistic nonequilibrium processes, however, sustain multiple coupled currents, whose simultaneous observation is essential to capture cross-correlations and total dissipation.
In non-Abelian quantum transport, conserved charges and the resulting currents need not commute, forbidding joint measurement without added noise.
Here we establish attainable thermodynamic precision limits for unbiased joint measurements of noncommuting currents in collisional transport.
Dissipation limits how little the currents fluctuate, while their mean commutators bound the added noise.
For precessing spins and bosonic quadratures near equilibrium, joint measurement costs at least half a quantum beyond thermal and zero-point fluctuations, so the leading high-temperature quantum correction comes from the measurement rather than the currents.
Heterodyne detection attains this bound in a single bosonic collision, whereas spin exchange requires collective measurements across many collisions.
These limits also bound driving-force estimation, linking thermodynamic uncertainty relations to quantum sensing.
\end{abstract}

\maketitle

\pdfbookmark[1]{Introduction}{intro}
Thermodynamic uncertainty relations (TURs) express the principle that precision costs dissipation.
For classical continuous-time Markov jump processes in a steady state, the standard TUR relates the mean $\langle J\rangle$ and variance $\operatorname{Var}(J)$ of an integrated current $J$ to the entropy production $\Sigma$ in units of $k_{\mathrm{B}}$~\cite{BaratoSeifert2015,Gingrich2016,Pietzonka2016,HorowitzGingrich2020},
\begin{equation}
  \mathcal{Q}\equiv\frac{\Sigma\,\operatorname{Var}(J)}{2\langle J\rangle^{2}}\;\ge\;1 .
  \label{eq:TUR}
\end{equation}
Tight near equilibrium~\cite{BaratoSeifert2015,Macieszczak2018} and interpretable as a Cram\'er--Rao bound~\cite{HasegawaVanVu2019,Dechant2019,Guarnieri2019}, Eq.~\eqref{eq:TUR}, with its refinements~\cite{Dechant2019,HasegawaVanVu2019,DechantSasa2020,Timpanaro2019,Falasco2020}, constrains nonequilibrium machines and turns observed fluctuations into estimates of dissipation~\cite{Seifert2019,Li2019}.
In quantum transport, coherence can raise or lower $\mathcal{Q}$~\cite{Ptaszynski2018,AgarwallaSegal2018,Brandner2018,Kalaee2021,Prech2023,VanVuHonmaSaito2026}, modifying the single-current trade-off~\cite{Guarnieri2019,Carollo2019,Hasegawa2020,Hasegawa2021,Miller2021,VanVuSaito2022,Pal2020,Friedman2020}.

Beyond a single observable, most nonequilibrium systems sustain several coupled currents, and resolving their cross-correlations is key to characterizing transport and inferring dissipation.
Multidimensional TURs have been derived for currents recorded jointly along a single classical~\cite{Dechant2019} or quantum-jump~\cite{Moreira2025} trajectory.
Quantum systems, however, routinely exchange noncommuting charges---such as spin components or field quadratures---that underlie non-Abelian thermodynamics and transport~\cite{Jaynes1957II,YungerHalpern2016,Guryanova2016,Lostaglio2017,Majidy2023,Manzano2022,Upadhyaya2024,ScandiManzano2026,RodriguesLutz2026}, and thermalization with such charges has been observed in a trapped-ion simulator~\cite{Kranzl2023}.
For the resulting currents, a recent matrix TUR~\cite{Salazar2026} and quasiprobability approaches~\cite{Lostaglio2023KD,Upadhyaya2024,YoshimuraHamazaki2026} characterize intrinsic operator statistics rather than the outcomes of a single experiment.
Yet capturing all coupled currents, their correlations, and the total dissipation within a single transport process demands a joint measurement.
For noncommuting currents, no projective measurement accesses them simultaneously, so any unbiased joint measurement inevitably adds noise~\cite{ArthursKelly1965,ArthursGoodman1988,Ozawa2004,BuschLahtiWerner2014,Beyer2022}.
How thermodynamic dissipation and measurement incompatibility together set the attainable precision limits of jointly measured currents remains open.

Here we establish these precision limits for charge-conserving collision models of non-Abelian quantum transport, considering joint measurements unbiased in every carrier state.
Near equilibrium, our TUR separates two costs above the classical bound: an intrinsic cost from noncommutation with the state and a readout cost set by the mean current commutators.
For precessing spins and bosonic quadratures at frequency $\omega$, this readout cost corresponds to the zero-point energy $\frac12\hbar\omega$.
Commutator fluctuations decide whether single-collision or collective readout reaches this bound.
We further extend these bounds far from equilibrium.
For force sensing, we show that the near-equilibrium hierarchy maps onto the Kubo--Mori, quantum Cram\'er--Rao, and Holevo bounds.

\pdfbookmark[1]{Results}{results}

\begin{figure}[t]
  \includegraphics[width=\columnwidth]{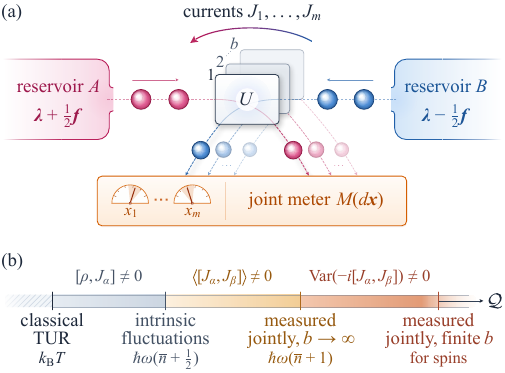}
  \caption{Joint measurement of noncommuting currents.
  (a)~After $b$ charge-conserving collisions between carriers from $A$ and $B$, the meter returns $\bm x$ with mean $b\bm j$ and covariance $bV+N$.
  (b) Commutators open three gaps above the classical TUR: the intrinsic, readout, and finite-$b$ costs.
  The energies are $k_{\mathrm{B}} T\,\mathcal{Q}$ for precessing spins and bosonic quadratures of frequency $\omega$, with the Bose--Einstein factor $\bar n$.}
  \label{fig:scheme}
\end{figure}

\pdfbookmark[2]{Setup}{currents}
\emph{Setup.}---Consider two reservoirs $A$ and $B$ exchanging conserved charges through pairwise carrier collisions (Fig.~\ref{fig:scheme}(a)), as in collision models of open quantum systems~\cite{Scarani2002,Strasberg2017,Ciccarello2022} and non-Abelian transport~\cite{Manzano2022,ScandiManzano2026}.
Each carrier, finite-dimensional unless stated otherwise, holds Hermitian charges $Q_1,\dots,Q_m$ that need not commute and leaves its reservoir in a generalized Gibbs state $\gamma(\bm\lambda)\propto\exp(-\sum_\alpha\lambda_\alpha Q_\alpha)$~\cite{Jaynes1957II,YungerHalpern2016,Guryanova2016}, with affinities $\bm\lambda\pm\bm f/2$ for $A$ and $B$ separated by the thermodynamic force $\bm f$.
Unmeasured conserved charges, such as the energy, may also enter with equal affinities in $A$ and $B$.
A collision is a known unitary $U$ conserving every total charge, $[U,Q_\alpha^{A}+Q_\alpha^{B}]=0$.
The charge gained by carrier $A$ defines the Heisenberg-picture current $J_\alpha=U^{\dagger}Q_\alpha^{A}U-Q_\alpha^{A}$.

For a pair in $\rho_{\bm f}=\gamma(\bm\lambda+\bm f/2)\otimes\gamma(\bm\lambda-\bm f/2)$, a collision produces the entropy~\cite{Strasberg2017,LandiPaternostro2021,Manzano2022}
\begin{equation}
  \Sigma=D\bigl(U\rho_{\bm f}U^{\dagger}\big\|\rho_{\bm f}\bigr)=\bm f\cdot\bm j,\qquad j_\alpha=\operatorname{Tr}(\rho_{\bm f}J_\alpha),
  \label{eq:entropyProduction}
\end{equation}
where $D$ is the relative entropy.
This is the sum of fluxes times forces, exact for any $\bm f$ (see Sec.~\ref{sec:setting} of the \mbox{Supplemental Material}~\cite{SM}).
The entropy is thus produced by the driven currents, and Eq.~\eqref{eq:TUR} weighs it against their relative fluctuations.
A projective measurement of a single current reproduces these fluctuations exactly.
With several charges, however, the force drives several currents, and those that do not commute have no projective measurement in common.
The question is then what Eq.~\eqref{eq:TUR} becomes for a measurement that reports all of them at once.

We answer this question for unbiased joint measurements, whose outcome $\bm x=(x_1,\dots,x_m)$ has the same mean as the currents $\bm J=(J_1,\dots,J_m)$ in every state of the carriers~\cite{ArthursKelly1965,ArthursGoodman1988,Ozawa2004,Hall2004,BuschLahtiWerner2014,Holevo2011}.
For a positive operator-valued measure (POVM) $M(d\bm x)$ on one collision in the Heisenberg picture, \hypertarget{unbiasedJoint}{unbiasedness} requires the operator identities $\int x_\alpha\,M(d\bm x)=J_\alpha$ for $\alpha=1,\dots,m$, which ensure the correct mean even for an unknown input state.

With the mean fixed, precision is governed by the outcome covariance $\operatorname{Cov}(\bm x)$, which replaces $\operatorname{Var}(J)$ in Eq.~\eqref{eq:TUR}.
In any state $\varrho$ of a pair, it reads
\begin{equation}
  \operatorname{Cov}(\bm x)\equiv\int(\bm x-\langle\bm J\rangle)\,(\bm x-\langle\bm J\rangle)^{\mathsf{T}}\,\operatorname{Tr}[\varrho\,M(d\bm x)].
  \label{eq:outcomeCovariance}
\end{equation}
It splits into two parts, $\operatorname{Cov}(\bm x)=V+N$, with
\begin{equation}
  \begin{aligned}
  V_{\alpha\beta}&=\operatorname{Re}\operatorname{Tr}[\varrho\,(J_\alpha-\langle J_\alpha\rangle)\,(J_\beta-\langle J_\beta\rangle)],\\
  N_{\alpha\beta}&=\operatorname{Re}\operatorname{Tr}\Bigl[\varrho\int(x_\alpha-J_\alpha)\,M(d\bm x)\,(x_\beta-J_\beta)\Bigr].
  \end{aligned}
  \label{eq:noise}
\end{equation}
The matrix $V$ describes the intrinsic fluctuations of the currents.
Only the added noise $N\succeq0$ depends on the meter, so a more precise joint measurement adds less noise.
A single current, or several commuting ones, can be measured with $N=0$.
As a separate-setting baseline, random switching measures current $\alpha$ with probability $p_\alpha$ per collision, divides its reading by $p_\alpha$, and reports zero for the others.
For $p_\alpha=1/m$, each zero-mean variance is inflated to $\operatorname{Var}(x_\alpha)=mV_{\alpha\alpha}$, and single-collision cross-correlations are lost.

\begin{figure*}[t]
  \includegraphics[width=\textwidth]{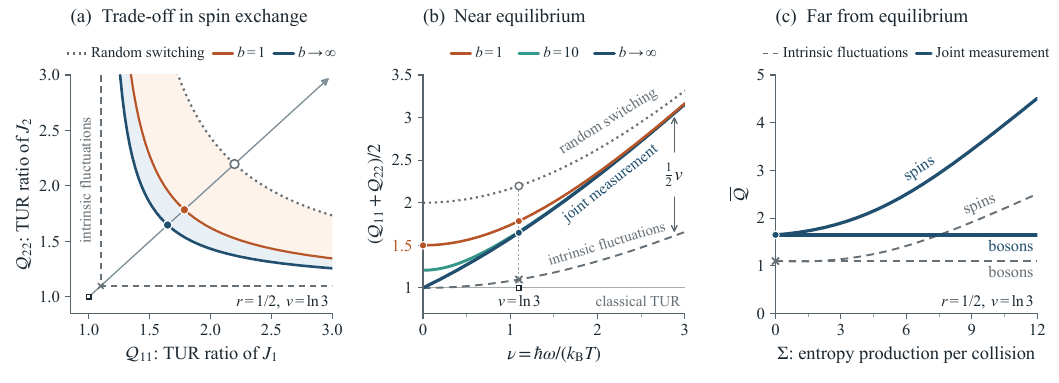}
  \caption{Bounds on unbiased joint measurements over $b$ collisions.
  Dashed lines show intrinsic fluctuations.
  (a)~For spin-$1/2$ exchange near equilibrium, the solid curves trace the optimal trade-off between $\mathcal{Q}_{11}$ and $\mathcal{Q}_{22}$.
  The square (classical TUR), cross (intrinsic fluctuations) and filled circles mark the four levels in Fig.~\ref{fig:scheme}(b).
  (b)~The five diagonal markers in (a) reappear at $\nu=\ln 3$.
  Random switching (dotted) uses equal probabilities at the open circle in (a) and throughout (b).
  For spins ($r=\tanh(\nu/2)$), the orange curve gives the minimum of $\tfrac12\operatorname{Tr}\mathcal{Q}$ at $b=1$ and the green curve an attainable upper bound at $b=10$.
  The blue curve gives the minimum for spins ($b\to\infty$) and bosons ($b=1$).
  (c)~Under complete exchange, the solid curves give the minimum of $\bar{\mathcal{Q}}=\Sigma\,\operatorname{Tr}\operatorname{Cov}(\bm x)/(4b|\bm j|^2)$ at fixed $\Sigma>0$ for spins ($r=1/2$, $b\to\infty$) and bosons ($b=1$).}
  \label{fig:swap}
\end{figure*}

\pdfbookmark[2]{Precision limits for joint measurements}{precision}
\emph{Precision limits for joint measurements.}---How precise can an unbiased joint measurement be?
In every state $\varrho$ of a pair, its added noise obeys the measurement uncertainty relation~\cite{Ozawa2004,BuschLahtiWerner2014,Holevo2011,TsangAlbarelliDatta2020,Branciard2013,Lu2014,ChenWangYuan2024}
\begin{equation}
  \operatorname{Tr}(WN)\ge\bigl\|\sqrt{W}\,\Omega\sqrt{W}\bigr\|_{1},\quad \Omega_{\alpha\beta}=\frac{1}{2i}\langle[J_\alpha,J_\beta]\rangle,
  \label{eq:price}
\end{equation}
for any real weight matrix $W\succeq0$ setting the relative importance of the currents, where $\|\cdot\|_1$ denotes the trace norm.
For two currents and $W=\openone$, this gives the Arthurs--Kelly-type bound $N_{11}+N_{22}\ge|\langle[J_1,J_2]\rangle|$~\cite{ArthursKelly1965}, which can vanish even when $[J_1,J_2]\ne0$.

To obtain a TUR, the covariance must be weighed against the dissipation.
We first consider the linear-response limit.
At $\bm f=0$, the reference state $\rho=\gamma(\bm\lambda)\otimes\gamma(\bm\lambda)$ is invariant under $U$ and all mean currents vanish.
To first order in $\bm f$, $\bm j=L\bm f$, where $L_{\alpha\beta}=\partial j_\alpha/\partial f_\beta|_{\bm f=0}$ is the Onsager matrix.
For every conserving collision we find
\begin{equation}
  \mathcal{B}=L+L^{\mathsf{T}},\qquad \Sigma=\tfrac12\,\bm f^{\mathsf{T}}\mathcal{B}\bm f+O(|\bm f|^{3}),
  \label{eq:FDT}
\end{equation}
where $\mathcal{B}$ is the Kubo--Mori inner-product matrix of the currents~\cite{Kubo1957,PetzToth1993} (see Appendix~\ref{app:A}).
Equation~\eqref{eq:FDT} is a fluctuation--dissipation relation requiring no reciprocity, with $\mathcal{B}$ governing dissipation and $V$ governing intrinsic fluctuations.

For linearly independent currents, $\mathcal{B}\succ0$.
With a fixed joint measurement, driving along $\bm f=f\bm v$ couples $f$ to $J_{\bm v}=\bm v^{\mathsf{T}}\bm J$ with outcome $x_{\bm v}=\bm v^{\mathsf{T}}\bm x$ and $\Sigma=f\langle x_{\bm v}\rangle$.
Choosing $\bm v=\mathcal{B}^{-1/2}\bm u$ with $|\bm u|=1$ fixes $\Sigma=f^2/2+O(f^3)$ across directions by Eq.~\eqref{eq:FDT}, \mbox{giving a directional TUR}
\begin{equation}
  \lim_{f\to0}\frac{\Sigma\,\operatorname{Var}(x_{\bm v})}{2\langle x_{\bm v}\rangle^2}
  =\frac{\bm v^{\mathsf{T}}\operatorname{Cov}_{\rho}(\bm x)\bm v}{\bm v^{\mathsf{T}}\mathcal{B}\bm v}
  =\bm u^{\mathsf{T}}\mathcal{Q}\,\bm u ,
  \label{eq:direction}
\end{equation}
where $\mathcal{Q}\equiv\mathcal{B}^{-1/2}\operatorname{Cov}_{\rho}(\bm x)\mathcal{B}^{-1/2}$ is evaluated at equilibrium and $\operatorname{Tr}(W\mathcal{Q})$ weights force directions along the eigenvectors of $W$.

With $\tilde{V}=\mathcal{B}^{-1/2}V\mathcal{B}^{-1/2}$ and $\tilde{\Omega}=\mathcal{B}^{-1/2}\Omega \mathcal{B}^{-1/2}$, Eqs.~\eqref{eq:noise} and \eqref{eq:price}, which hold in every state, give
\begin{equation}
  \operatorname{Tr}(W\mathcal{Q})\;\ge\;\operatorname{Tr}(W\tilde{V})+\bigl\|\sqrt{W}\,\tilde{\Omega}\sqrt{W}\bigr\|_{1}.
  \label{eq:main}
\end{equation}
In the limit $f\to0$, Eq.~\eqref{eq:main} is a TUR that separates the first three levels of Fig.~\ref{fig:scheme}(b).
(i) At the classical level, $\mathcal{Q}=\openone$, the TUR ratio in Eq.~\eqref{eq:direction} is unity for every force direction.
(ii) The currents' intrinsic fluctuations already lie above it, because $\tilde{V}\succeq\openone$, that is, $\mathcal{B}\preceq V$.
This intrinsic cost, $\tilde{V}-\openone$, can arise even for a single current and vanishes only for currents that commute with $\rho$ (see Appendix~\ref{app:A}).
(iii) Measuring the currents jointly adds at least the trace norm, and no unbiased joint measurement avoids this readout cost.

Equation~\eqref{eq:main} takes a simple form when the evolution generated by $G_0$, with $\rho\propto e^{-G_0}$, rotates two currents into each other, $[G_0,J_1+iJ_2]=\nu\,(J_1+iJ_2)$, with the sign of $J_2$ chosen such that $\nu>0$.
This holds for the quadratures of a bosonic mode under linear collisions, and for the spin components transverse to a polarizing field, with carriers of any spin and any rotation-invariant collision.
In both cases $\nu=\hbar\omega/k_{\mathrm{B}} T$, with $\omega$ the mode or Larmor frequency and $T$ the temperature.
Whatever the collision, $\mathcal{B}\propto\openone$, $\tilde{V}=(\nu/2)\coth(\nu/2)\,\openone$, and $\tilde{\Omega}_{12}=-\nu/2$.
When the two charges are driven separately, the same meter gives the TUR ratios $\mathcal{Q}_{11}$ and $\mathcal{Q}_{22}$, whose trade-off from diagonal weights in Eq.~\eqref{eq:main} forms the blue curve in Fig.~\ref{fig:swap}(a).
With $W=\openone$ we obtain a lower bound on their mean $\tfrac12\operatorname{Tr}\mathcal{Q}$,
\begin{equation}
  \frac12\sum_{\alpha=1}^{2}\lim_{f\to0}\frac{\Sigma\,\operatorname{Var}(x_\alpha)}{2\langle x_\alpha\rangle^{2}}\ge\frac\nu2\coth\frac\nu2+\frac\nu2=\frac{\nu}{1-e^{-\nu}} .
  \label{eq:thermal}
\end{equation}
The first term on the right gives level (ii), set by the currents' intrinsic fluctuations (dashed curve in Fig.~\ref{fig:swap}(b)).
Adding the readout cost $\nu/2$ gives level (iii), the lower bound for unbiased joint measurements (blue curve).
Multiplied by $k_{\mathrm{B}} T$, levels (i)--(iii) of Fig.~\ref{fig:scheme}(b) read $k_{\mathrm{B}} T$, $\hbar\omega(\bar n+\frac12)$, and $\hbar\omega(\bar n+1)$, with the Bose--Einstein factor $\bar n=(e^{\nu}-1)^{-1}$.
The quantum fluctuation--dissipation theorem~\cite{CallenWelton1951} accounts for the intrinsic cost $\hbar\omega(\bar n+\frac12)-k_{\mathrm{B}} T$, and the readout cost corresponds to the zero-point energy $\frac12\hbar\omega$.
This half quantum always exceeds the intrinsic cost.
At high temperature it is of first order in $\hbar\omega/k_{\mathrm{B}} T$ and the intrinsic cost of second order, so that the leading quantum correction to the classical TUR comes from the measurement, not from the currents themselves.

For any two currents, the readout cost also sets a lower bound on their intrinsic fluctuations.
Writing $\kappa=\|\tilde{\Omega}\|_1$, we find $\frac12\operatorname{Tr}\tilde{V}\ge(\kappa/2)\coth(\kappa/2)$~\cite[Sec.~\ref{sec:lower}]{SM}.
Both precessing spins and bosonic quadratures attain this minimum at $\kappa=\nu$.
Adding the readout cost $\kappa/2$ gives $\frac12\operatorname{Tr}\mathcal{Q}\ge\kappa/(1-e^{-\kappa})$.

\pdfbookmark[2]{Attainability of the precision limits}{attainability}
\emph{Attainability of the precision limits.}---Can physical meters reach the lower bounds in Eqs.~\eqref{eq:price} and \eqref{eq:main}?
To answer this, we allow the meter to act adaptively or collectively on a block of $b$ independent, identically prepared pairs.
The block currents $J_\alpha^{(b)}=\sum_{k=1}^{b}{\openone^{\otimes(k-1)}\otimes J_\alpha\otimes\openone^{\otimes(b-k)}}$, the sums of $J_\alpha$ over the $b$ pairs, then take the place of $J_\alpha$ in the unbiasedness condition.
The block produces entropy $b\Sigma$ and the outcome has covariance $\operatorname{Cov}(\bm x)=bV+N$. The bounds per collision use $N/b$ and $\mathcal{Q}=\mathcal{B}^{-1/2}\operatorname{Cov}(\bm x)\mathcal{B}^{-1/2}/b$, with $\mathcal{B}$ evaluated at equilibrium.
For every $W\succeq0$ and every state $\varrho$ of a pair, the infima of $\operatorname{Tr}(WN)/b$ and $\operatorname{Tr}(W\mathcal{Q})$ over the set $\mathcal M_b$ of these measurements approach the bounds in Eqs.~\eqref{eq:price} and \eqref{eq:main}, respectively, as $b\to\infty$ (see Appendix~\ref{app:C}).

Whether a finite block suffices is decided for two currents in $\varrho_b=\varrho^{\otimes b}$ by a Nagaoka-type bound~\cite{Nagaoka2005} refining Eq.~\eqref{eq:price} (see Appendix~\ref{app:A}),
\begin{equation}
  N_{11}+N_{22}\ge\bigl\|\sqrt{\varrho_b}\,[J_1^{(b)},J_2^{(b)}]\sqrt{\varrho_b}\bigr\|_{1}\ge b\,\bigl|\langle[J_1,J_2]\rangle\bigr| .
  \label{eq:nagaoka}
\end{equation}
If the commutator is a number, as for quadratures under a linear collision, the two bounds coincide and heterodyne detection~\cite{ArthursKelly1965,YuenShapiro1980} attains them at $b=1$.
For noncommuting currents in finite dimensions, $K_b=-i[J_1^{(b)},J_2^{(b)}]$ can take either sign in any full-rank state, making the second inequality strict so that no finite block attains Eq.~\eqref{eq:price} for $W\succ0$, though the two bounds per collision merge as $b\to\infty$.

To approach the limit at finite $b$, measuring one block current weakly with a Gaussian meter and projectively measuring the other after compensating for dephasing is unbiased in every state (Eq.~\eqref{eq:series} in Appendix~\ref{app:C}), and two-stage adaptive protocols approach Eq.~\eqref{eq:price} uniformly without prior knowledge of the input state~\cite[Sec.~\ref{sec:attain}]{SM}.
When both currents commute with $\rho$ but not with each other, $\tilde V=\openone$ and $\Omega=0$, reducing Eq.~\eqref{eq:main} to the classical TUR.
Although $\langle K_b\rangle=0$, $\operatorname{Tr} N$ is bounded below by $\langle|K_b|\rangle$, \mbox{which grows as $\sqrt b$, with $|K_b|=\sqrt{K_b^{2}}$}.
An adaptive meter that coarsely measures $K_b$ before tuning its resolution yields to leading order as $b\to\infty$ (see Appendix~\ref{app:C})
\begin{equation}
  \inf_{\mathcal M_b}\operatorname{Tr}\mathcal{Q}-2\;\simeq\;\frac{\langle|K_b|\rangle}{b\sqrt{\det\mathcal{B}}}\;\simeq\;\sqrt{\frac{2}{\pi b}}\,\sigma_K ,
  \label{eq:sqrtb}
\end{equation}
with $\sigma_K^{2}=\operatorname{Tr}(\rho K_1^{2})/\det\mathcal{B}$.
Fluctuations of a zero-mean commutator thus set the minimum block size $\sigma_K^{2}/(2\pi\varepsilon^{2})$ needed to bring $\tfrac12\operatorname{Tr}\mathcal{Q}$ within $\varepsilon$ of its classical value~\cite[Sec.~\ref{sec:attain}]{SM}.

For spin-$1/2$ carriers in $\gamma=\openone/2+rS_z$ ($r=2\langle S_z\rangle$) that swap states, the transverse currents $J_{x,y}=S_{x,y}^{B}-S_{x,y}^{A}$ have $V=\openone/2$, $[J_x^{(b)},J_y^{(b)}]=i\mathcal S_z$ with total spin $\mathcal S_z$ along $z$, and realize Eq.~\eqref{eq:thermal} with $\nu=2\operatorname{artanh}|r|$.
At fixed $\mathcal{Q}_{11}$, a single-collision joint measurement already outperforms random switching (Fig.~\ref{fig:swap}(a)).
For equal weights, symmetry about $z$ gives $N=g_b\,bV$ and $\inf_{\mathcal M_b}\tfrac12\operatorname{Tr}\mathcal{Q}=(1+g_b)(\nu/2)\coth(\nu/2)$, against $\nu\coth(\nu/2)$ for random switching, with $g_b\ge\langle|\mathcal S_z|\rangle/b$ and $g_1=(1+r^2)/2$~\cite{Conlon2023}.
Figure~\ref{fig:swap}(b) compares this $b=1$ minimum (orange) with an attainable $b=10$ bound (green) and the $b\to\infty$ limit (blue)~\cite[Sec.~\ref{sec:attain}]{SM}.
At $r=0$, $g_1=1/2$ lowers $\tfrac12\operatorname{Tr}\mathcal{Q}$ from $2$ to $3/2$, and $g_b\simeq1/\sqrt{\pi b}$ approaches the classical value $1$ algebraically, requiring $b\sim1/(\pi\varepsilon^2)$.
At fixed $0<|r|<1$, by contrast, collective measurements within total-spin sectors make $g_b-|r|$ decay exponentially with $b$~\cite[Sec.~\ref{sec:attain}]{SM}, reducing the block size needed for excess $\varepsilon$ to $O(\log(1/\varepsilon))$.

In all, the three gaps of Fig.~\ref{fig:scheme}(b) are opened by noncommutation with the state ($\tilde{V}$), the mean current commutator ($\tilde{\Omega}$), and commutator fluctuations ($\sigma_K$).
Even collisions sharing identical $L$, $\mathcal{B}$, $V$, and $\Omega$ can require block sizes differing by an arbitrarily large factor to reach the same precision~\cite[Sec.~\ref{sec:attain}]{SM}.

\pdfbookmark[2]{Precision limits far from equilibrium}{finite}
\emph{Precision limits far from equilibrium.}---Far from equilibrium, the added-noise bounds~\eqref{eq:price} and \eqref{eq:nagaoka} still hold in every state, whereas at finite force $\bm f$ a single-current TUR ratio can fall below unity~\cite{Timpanaro2019,ProesmansVandenBroeck2017} and the forward entropy production $\Sigma$ alone gives no universal positive lower bound on relative current fluctuations~\cite[Sec.~\ref{sec:finite}]{SM}.

Comparing a collision $U$ with its inverse $U^{\dagger}$ on identically prepared pairs yields a general TUR, as in hysteretic bounds~\cite{ProesmansHorowitz2019}.
Separate unbiased joint measurements on independent blocks of $b$ forward and $b$ inverse collisions return outcomes $\bm x_\pm$ with $\langle\bm x_\pm\rangle=b\bm j_\pm$.
Let bars denote arithmetic averages over $U$ and $U^{\dagger}$, including the mean entropy production per collision $\bar\Sigma=(\Sigma_++\Sigma_-)/2>0$ from all driven charges and $\overline{\operatorname{Cov}(\bm x)}=[\operatorname{Cov}(\bm x_+)+\operatorname{Cov}(\bm x_-)]/2$.
For any real $W\succeq0$, we find
\begin{equation}
  \frac{1}{b}\operatorname{Tr}\!\left[W\,\overline{\operatorname{Cov}(\bm x)}\right]
  \ge\frac{\bar{\bm j}^{\mathsf{T}}W\bar{\bm j}}{\sinh^2 y_\Sigma}
  +\frac12\sum_{\ell=\pm}\left\|\sqrt W\,\Omega_\ell\sqrt W\right\|_1 ,
  \label{eq:finiteTUR}
\end{equation}
where $y_\Sigma>0$ solves $y_\Sigma\tanh y_\Sigma=\bar\Sigma/2$ and $\Omega_\pm$ are the per-collision mean-commutator matrices for $U$ and $U^{\dagger}$.
A two-state uncertainty relation~\cite{Timpanaro2019,Salazar2024} gives the first term, while the second bounds the mean added noise.
Collective measurements approach the readout bound as $b\to\infty$, whereas the dissipation term is generally not tight for nonzero currents in finite-dimensional conserving collisions with full-rank inputs~\cite[Sec.~\ref{sec:finite}]{SM}.

Two classes of collisions admit tight bounds for all $\Sigma>0$ (Fig.~\ref{fig:swap}(c)).
For linear bosonic collisions, affinities displace the modes without altering $V$ or $\Omega$, so heterodyne detection attains a dissipation-independent limit on a single collision (see Appendix~\ref{app:B}), rendering the bosonic curves in Fig.~\ref{fig:swap}(c) horizontal at $\bar{\mathcal{Q}}=\tfrac12\operatorname{Tr}\mathcal{Q}=\nu/(1-e^{-\nu})$.
For spin-$1/2$ carriers that swap states, fix $\Sigma>0$ and the conserved mean polarization magnitude $0\le r<1$ along $z$, counting all three spin currents in $\Sigma$ while measuring only the two transverse components.
For any full-rank product state with nonzero mean transverse current $\bm j$, every unbiased joint measurement obeys
\begin{equation}
  \frac{\Sigma\,\operatorname{Tr}\operatorname{Cov}(\bm x)}{4b|\bm j|^{2}}
  \ge \Bigl(1-\frac{R^{2}-r^{2}}{2}\Bigr)\frac{\operatorname{artanh} R}{R}
  +r\,\frac{\operatorname{artanh} R}{R},
  \label{eq:frontier}
\end{equation}
where $R\in(r,1)$ solves $\Sigma=4(R^{2}-r^{2})\operatorname{artanh} R/R$.
On the right-hand side of this bound on $\bar{\mathcal{Q}}$, the two terms separate intrinsic fluctuations and the readout cost, and collective measurements on optimal states with equal longitudinal polarizations approach equality as $b\to\infty$~\cite[Sec.~\ref{sec:finite}]{SM}.
It recovers Eq.~\eqref{eq:thermal} as $\Sigma\to0$.
At large $\Sigma$, unlike displaced bosons, the bounded Bloch vector saturates the signal ($|\bm j|^{2}\le1-r^{2}$) while current fluctuations remain bounded away from zero, so both $\bar{\mathcal{Q}}$ and, for $r>0$, the spin readout cost grow linearly with $\Sigma$~\cite[Sec.~\ref{sec:finite}]{SM}.

\pdfbookmark[2]{Application to force sensing}{sensing}
\emph{Application to force sensing.}---Colliding carriers can also probe the thermodynamic force $\bm f$, such as a differential force displacing two bosonic modes or a transverse-field difference between two spins, forming a differential sensor with the common affinity $\bm\lambda$ as a nuisance parameter and only the measurement subject to optimization.
Let $-\ln\gamma$ preserve the span of the centered charges $\delta Q_\alpha=Q_\alpha-\operatorname{Tr}(\gamma Q_\alpha)$ and rotate $\delta Q_1$ and $\delta Q_2$ into each other with $\nu=\hbar\omega/k_{\mathrm{B}} T$.
For $\bm f=(f_1,f_2)$ along $Q_1$ and $Q_2$ with $|\bm f|>0$, any locally unbiased estimate $\hat{\bm f}$ from $b$ collisions~\cite{GarciaPintos2024,Hall2004,Helstrom1976,Holevo2011,Ragy2016,Suzuki2019,SuzukiYangHayashi2020,DemkowiczDobrzanski2020} obeys at equilibrium (see Appendix~\ref{app:D})
\begin{equation}
  \frac{\operatorname{Var}(\hat f_1)+\operatorname{Var}(\hat f_2)}{|\bm f|^{2}}\;\ge\;\frac{1}{b\,\Sigma_{\mathrm{ex}}^{(2)}}\,\frac{4\nu}{1-e^{-\nu}} ,
  \label{eq:sensing}
\end{equation}
where $\Sigma_{\mathrm{ex}}^{(2)}=\tfrac12\,\bm f^{\mathsf{T}}\mathcal{B}_{\mathrm{ex}}\bm f$ is the quadratic term in the complete-exchange entropy production $\Sigma_{\mathrm{ex}}=D(\rho_{-\bm f}\|\rho_{\bm f})$, which quantifies carrier distinguishability and bounds every conserving collision ($\Sigma\le\Sigma_{\mathrm{ex}}$).
Equation~\eqref{eq:sensing} holds for any known collision $U$, since $U$ can be reversed before measurement, and equality is approached as $b\to\infty$.

Under complete exchange, every unbiased joint current measurement yields a locally unbiased estimate $\hat{\bm f}=L^{-1}\bm x/b$ reducing Eq.~\eqref{eq:sensing} to Eq.~\eqref{eq:thermal} with $b\Sigma$ in place of $\Sigma$.
Equation~\eqref{eq:Dbound} identifies levels (i)--(iii) of Fig.~\ref{fig:scheme}(b) with the Kubo--Mori, quantum Cram\'er--Rao, and Holevo bounds on the force.
It also gives the full trade-off between $\operatorname{Var}(\hat f_1)$ and $\operatorname{Var}(\hat f_2)$~\cite[Sec.~\ref{sec:estimators}]{SM}.

\pdfbookmark[1]{Discussion}{discussion}
\emph{Discussion.}---Our results highlight a dual role of noncommutativity in quantum transport: while noncommuting charges can reduce dissipation~\cite{Manzano2022} or alter exchange statistics and entropy balances~\cite{ScandiManzano2026,RodriguesLutz2026}, reading out incompatible currents jointly incurs unavoidable noise governed successively by state noncommutation, mean commutators, and commutator fluctuations.

These limits are within reach of current platforms.
Displaced thermal optical modes~\cite{Andersen2005} with heterodyne detection~\cite{YuenShapiro1980,Beck2001} after complete exchange could test the dissipation-independent bound in Fig.~\ref{fig:swap}(c).
SWAP gates in cold atoms~\cite{Bojovic2026} or superconducting qubits~\cite{Nguyen2024} with entangling two-qubit readout could probe the single-collision minimum in Fig.~\ref{fig:swap}(b).

In our collision model, the meter acts only on outgoing carriers and its own dissipation is excluded.
Extensions to continuously driven steady states with temporal correlations and back-action, and to meter dissipation in collective or adaptive readout, remain open.
By connecting thermodynamic and measurement uncertainty relations, our framework opens a route toward a unified theory of precision in quantum transport and sensing.

\begin{acknowledgments}
\emph{Acknowledgments.}---The author would like to thank Lingna Wang and Haidong Yuan for helpful discussions.
This work is supported by the National Natural Science Foundation of China (Grants No.~12505024 and No.~92476201), the Department of Science and Technology of Guangdong Province (Grant No.~2024QN11X234), the Guangdong Basic and Applied Basic Research Foundation (Grant No.~2025A1515011441), and the Shenzhen Science and Technology Program (Grants No.~ZDYJ20251211120900001 and No.~JCYJ20240813141350066).
\end{acknowledgments}

\nocite{Tsang2026,KahnGuta2009,YamagataFujiwaraGill2013,YangChiribellaHayashi2019}
\nocite{CavesMilburn1987,JacobsSteck2006,Clerk2010}
\bibliography{refs}

\pdfbookmark[1]{End Matter}{endmatter}
\begin{center}\textbf{End Matter}\end{center}
\begingroup
\setcounter{section}{0}
\renewcommand{\thesection}{\Alph{section}}
\numberwithin{equation}{section}
\renewcommand{\theequation}{\thesection\arabic{equation}}

\refstepcounter{section}\label{app:A}
\pdfbookmark[2]{Appendix A: Fluctuation--dissipation relation and the three costs}{endmatter-A}
\emph{Appendix \thesection: Fluctuation--dissipation relation and the three costs.}---Equation~\eqref{eq:FDT} holds because $[U,\rho]=0$, so $\mathcal O\mapsto U^{\dagger}\mathcal OU$ preserves the Kubo--Mori inner product $\langle\mathcal O,\mathcal O'\rangle_{\mathrm{KM}}=\int_0^1d\mu\,\operatorname{Tr}(\rho^{\mu}\mathcal O\rho^{1-\mu}\mathcal O')$, and $J_\alpha=U^{\dagger}Q_\alpha^{A}U-Q_\alpha^{A}$ gives, for $\mathcal{B}_{\alpha\beta}=\langle J_\alpha,J_\beta\rangle_{\mathrm{KM}}$,
\begin{equation}
  \mathcal{B}_{\alpha\beta}=-\langle J_\alpha,Q_\beta^{A}\rangle_{\mathrm{KM}}-\langle Q_\alpha^{A},J_\beta\rangle_{\mathrm{KM}}=L_{\alpha\beta}+L_{\beta\alpha} .
  \label{eq:kmidentity}
\end{equation}
Duhamel's formula gives $L_{\alpha\beta}=\tfrac12\langle J_\alpha,Q_\beta^B-Q_\beta^A\rangle_{\mathrm{KM}}=-\langle J_\alpha,Q_\beta^A\rangle_{\mathrm{KM}}$, as $J_\alpha$ is orthogonal to the conserved total charges. Thus $\Sigma=\bm f\cdot\bm j=\tfrac12\bm f^{\mathsf{T}}\mathcal{B}\bm f+O(|\bm f|^{3})$.

The intrinsic cost, $\mathcal{B}\preceq V$, holds because in an eigenbasis of $\rho$ with eigenvalues $p_i$, $J_{\bm v}=\sum_\alpha v_\alpha J_\alpha$ has $\bm v^{\mathsf{T}}V\bm v=\sum_{ij}[(p_i+p_j)/2]\,|(J_{\bm v})_{ij}|^{2}$ and $\bm v^{\mathsf{T}}\mathcal{B}\bm v=\sum_{ij}[(p_i-p_j)/\ln(p_i/p_j)]\,|(J_{\bm v})_{ij}|^{2}$, and the logarithmic mean is smaller than the arithmetic mean unless $p_i=p_j$.
Equality along $\bm v$ thus requires $[J_{\bm v},\rho]=0$.

The readout cost is the trace norm in Eqs.~\eqref{eq:price} and \eqref{eq:main}, which we first prove for one collision.
By Naimark's theorem the POVM of an unbiased joint measurement is $M(d\bm x)=\mathcal V^{\dagger}E(d\bm x)\mathcal V$, with an isometry $\mathcal V$ into an extended space and a projection-valued measure $E$ on it.
The pointers $O_\alpha=\int x_\alpha\,E(d\bm x)$ commute, and \hyperlink{unbiasedJoint}{\mbox{unbiasedness}} gives $\mathcal V^{\dagger}O_\alpha\mathcal V=J_\alpha$.
The error operators are $\Delta_\alpha=O_\alpha\mathcal V-\mathcal VJ_\alpha=(\openone-\mathcal V\mathcal V^{\dagger})O_\alpha\mathcal V$, and they obey $\Delta_\alpha^{\dagger}\Delta_\beta=(O_\alpha\mathcal V)^{\dagger}(O_\beta\mathcal V)-J_\alpha J_\beta$.
Since $\langle\bm x\rangle=\langle\bm J\rangle$ in any state $\varrho$ of a pair,
\begin{equation}
  \operatorname{Tr}\bigl(\varrho\,\Delta_\alpha^{\dagger}\Delta_\beta\bigr)=\langle x_\alpha x_\beta\rangle-\langle J_\alpha J_\beta\rangle=N_{\alpha\beta}-i\Omega_{\alpha\beta} ,
  \label{eq:gram}
\end{equation}
with $N$ and $\Omega$ as in Eqs.~\eqref{eq:noise} and \eqref{eq:price}, so positivity of this Gram matrix gives $N-i\Omega\succeq0$.
For any real matrix $S$, let $P=S(N-i\Omega)S^{\mathsf{T}}\succeq0$. Since $P-P^{\mathsf{T}}=-2iS\Omega S^{\mathsf{T}}$, the triangle inequality gives
\begin{equation}
  \|S\Omega S^{\mathsf{T}}\|_1=\tfrac12\|P-P^{\mathsf{T}}\|_1\le\operatorname{Tr} P=\operatorname{Tr}(SNS^{\mathsf{T}}) .
  \label{eq:trnorm}
\end{equation}
Taking $S=\sqrt W$ gives Eq.~\eqref{eq:price}, the nonparametric Holevo bound for the mean currents with no assumption on the state~\cite{TsangAlbarelliDatta2020,Tsang2026}. Taking $S=\sqrt W\mathcal{B}^{-1/2}$ gives Eq.~\eqref{eq:main} since $\mathcal{B}^{-1/2}N\mathcal{B}^{-1/2}=\mathcal{Q}-\tilde{V}$, with $\mathcal{B}$ evaluated at equilibrium for all input states.

To derive the Nagaoka-type bound in Eq.~\eqref{eq:nagaoka} for two currents on a block of $b$ collisions, replace $J_\alpha$ by $J_\alpha^{(b)}$ and $\varrho$ by $\varrho_b=\varrho^{\otimes b}$.
Let $Y_\alpha=\Delta_\alpha\sqrt{\varrho_b}$, so that $\operatorname{Tr}(Y_\alpha^{\dagger}Y_\alpha)=N_{\alpha\alpha}$ by Eq.~\eqref{eq:gram}.
Because the pointers commute, $Y_1^{\dagger}Y_2-Y_2^{\dagger}Y_1=-i\sqrt{\varrho_b}\,K_b\sqrt{\varrho_b}$ with $K_b=-i[J_1^{(b)},J_2^{(b)}]$, and the triangle and H\"older inequalities give
\begin{equation}
  \begin{aligned}
  \bigl\|\sqrt{\varrho_b}\,K_b\sqrt{\varrho_b}\bigr\|_1&\le\bigl\|Y_1^{\dagger}Y_2\bigr\|_1+\bigl\|Y_2^{\dagger}Y_1\bigr\|_1\\
  &\le2\sqrt{N_{11}N_{22}}\le N_{11}+N_{22} ,
  \end{aligned}
  \label{eq:noiseproduct}
\end{equation}
which gives the first inequality. The second follows from $\|Z\|_1\ge|\operatorname{Tr} Z|$, here with $|\langle K_b\rangle|=b\,\|\Omega\|_1$. For noncommuting currents in finite dimensions, $K_b$ is nonzero and traceless. If $\varrho$ has full rank, $\sqrt{\varrho_b}K_b\sqrt{\varrho_b}$ therefore has eigenvalues of both signs by Sylvester's law of inertia, making the second inequality strict.
When $[J_\alpha,\varrho]=0$, $[K_b,\varrho_b]=0$ and this trace norm equals $\langle|K_b|\rangle$.
In $\rho_b=\rho^{\otimes b}$, normalizing such currents as $X_\alpha=\sum_\beta(\mathcal{B}^{-1/2})_{\alpha\beta}J_\beta$ with $K=-i[X_1,X_2]$ gives $K_b^{(X)}=\sum_{k=1}^{b}K^{(k)}=K_b/\sqrt{\det\mathcal{B}}$.
Their added noise has trace $b\,(\operatorname{Tr}\mathcal{Q}-2)$ since $\tilde{V}=\openone$, yielding $\operatorname{Tr}\mathcal{Q}-2\ge\langle|K_b^{(X)}|\rangle/b$ in Eq.~\eqref{eq:sqrtb}.

\refstepcounter{section}\label{app:B}
\pdfbookmark[2]{Appendix B: Precessing spins and bosonic quadratures}{endmatter-B}
\emph{Appendix \thesection: Precessing spins and bosonic quadratures.}---To derive Eq.~\eqref{eq:thermal}, let $J_+=J_1+iJ_2$ satisfy $[G_0,J_+]=\nu J_+$, with the sign of $J_2$ chosen such that $\nu>0$.
A quarter turn generated by $G_0$ maps $(J_1,J_2)$ to $(-J_2,J_1)$ and preserves $\rho$, so $V$ and $\mathcal{B}$ are proportional to $\openone$.
The identity $\rho J_+=e^{-\nu}J_+\rho$ restricts both currents to transitions with $|\ln(p_i/p_j)|=\nu$.
Multiplying this identity by $J_1$ and taking the trace gives $V_{11}+\Omega_{12}=e^{-\nu}(V_{11}-\Omega_{12})$.
Using the ratio of the arithmetic to the logarithmic mean, we find
\begin{equation}
  V=-\Omega_{12}\coth\frac{\nu}{2}\,\openone,\qquad\mathcal{B}=-\frac{2\Omega_{12}}{\nu}\,\openone .
  \label{eq:Jpm}
\end{equation}
Hence $\tilde{V}=(\nu/2)\coth(\nu/2)\,\openone$ and $\tilde{\Omega}_{12}=-\nu/2$.

For spin-$1/2$ exchange with $r>0$, take $J_1=J_x$ and $J_2=-J_y$. Then $V=\openone/2$ and $\mathcal{B}=\tfrac12\mathcal E\,\openone$ with $\mathcal E=r/\operatorname{artanh} r$, so $\mathcal{Q}_{\alpha\alpha}=(1+2N_{\alpha\alpha}/b)/\mathcal E$. Since $K_b=-\mathcal S_z$ commutes with $\rho_b$, Eq.~\eqref{eq:noiseproduct} gives $2\sqrt{N_{11}N_{22}}\ge\langle|\mathcal S_z|\rangle$. At $b=1$ this equals $(1+r^2)/2$, attained by a five-outcome measurement along the orange curve in Fig.~\ref{fig:swap}(a).

For a bosonic mode with $[q,p]=i\hbar$ and $\mathcal H=\omega(q^2+p^2)/2$, take $\bm R=(q,-p)$ and $a=(q+ip)/\sqrt{2\hbar}$.
The collision $U=e^{-i\phi\,a_-^\dagger a_-}$ shifts only the phase of the relative mode $a_-=(a_A-a_B)/\sqrt2$, conserving both total quadratures and the total energy.
Thus $J_+=\sqrt\hbar\,(e^{i\phi}-1)\,a_-^\dagger$.
At $\bm f=0$ the relative mode is thermal, and $[G_0,J_+]=\nu J_+$ with $\nu=\hbar\omega/k_{\mathrm{B}} T$, because $a_-^{\dagger}$ raises $\mathcal H_A+\mathcal H_B$ by $\hbar\omega$ and commutes with $\bm R_A+\bm R_B$.
With $\tau=\sin^2(\phi/2)$, $[J_+,J_+^{\dagger}]=-4\hbar\tau$, so $\Omega_{12}=-\hbar\tau$.
Equation~\eqref{eq:Jpm} then gives
\begin{equation}
  \mathcal{B}=\frac{2\hbar\tau}{\nu}\,\openone,\enspace V=\hbar\tau\coth\frac\nu2\,\openone,\enspace[J_1,J_2]=-2i\hbar\tau .
  \label{eq:bosons}
\end{equation}
Affinities shift $\langle\bm R_X\rangle=-k_{\mathrm{B}} T\bm\lambda_X/\omega$ ($X=A,B$) without changing the fluctuations, so $\bm j=L\bm f$ and Eqs.~\eqref{eq:FDT} and \eqref{eq:bosons} hold at any force~\cite[Sec.~\ref{sec:bosons}]{SM}.
For $\tau>0$, Eq.~\eqref{eq:main} gives $\tfrac12\operatorname{Tr}\mathcal{Q}\ge\nu/(1-e^{-\nu})$ at each displacement, and displacement-independent noise gives both ratios in Eq.~\eqref{eq:thermal} when driving the charges separately at finite force.
Up to a phase and $\sqrt{2\tau}$, $J_+$ is $\sqrt{2\hbar}\,a_-^{\dagger}$, so heterodyne detection jointly measures the relative-mode quadratures.
A vacuum ancilla $(q',p')$ supplies $\bm Z=\sqrt{2\tau}\,(q',p')$ with $[J_1+Z_1,J_2+Z_2]=0$, making the joint measurement of the commuting pointers $J_\alpha+Z_\alpha$ unbiased for $\bm J$.
For $b=1$ and any displacement, its state-independent noise $N=\hbar\tau\,\openone$ saturates the two-current bound and the bound on $\tfrac12\operatorname{Tr}\mathcal{Q}$.

\refstepcounter{section}\label{app:C}
\pdfbookmark[2]{Appendix C: Attainability of the bounds}{endmatter-C}
\emph{Appendix \thesection: Attainability of the bounds.}---We require the first moments to reproduce the block currents exactly at each $b$. Local unbiasedness alone does not ensure this. To approach the asymptotic precision limit of quantum estimation~\cite{KahnGuta2009,YamagataFujiwaraGill2013,YangChiribellaHayashi2019,Tsang2026}, we use Gaussian meters and correct for their effect on the means of noncommuting currents measured later.
A Gaussian meter~\cite{CavesMilburn1987,JacobsSteck2006,Clerk2010} with Kraus operators $\Gamma_z=(2\pi s)^{-1/4}\exp[-(z-G)^{2}/(4s)]$ is unbiased for $G$, adds noise of variance $s$ and dephases subsequently measured observables $\mathcal O$ through random kicks,
\begin{equation}
  \begin{aligned}
  &\int z\,\Gamma_z^{2}\,dz=G,\qquad\int z^{2}\,\Gamma_z^{2}\,dz=G^{2}+s,\\
  &\mathcal{D}_{G,s}(\mathcal O)\equiv\int\Gamma_z\mathcal O\,\Gamma_z\,dz=e^{-\operatorname{ad}_G^{2}/(8s)}\mathcal O=\overline{e^{itG}\mathcal Oe^{-itG}},
  \end{aligned}
  \label{eq:gaussianMeter}
\end{equation}
with $\operatorname{ad}_G^{n}\mathcal O=[G,[G,\cdots,[G,\mathcal O]\cdots]]$ the $n$-fold commutator and the bar an average over a Gaussian $t$ of variance $1/(4s)$. The inverse $\mathcal{D}_{G,s}^{-1}(\mathcal O)=e^{+\operatorname{ad}_G^{2}/(8s)}\mathcal O$ is not a physical channel. It only specifies the observable to measure after the meter, and $\mathcal{D}_{G,s}(\mathcal{D}_{G,s}^{-1}\mathcal O)=\mathcal O$.

For the block sums $G_1^{(b)},G_2^{(b)}$, we first measure $G_1^{(b)}$ with a Gaussian meter of noise variance $s$, then measure $\check G_2^{(b)}=\mathcal{D}_1^{-1}(G_2^{(b)})$ projectively, where $\mathcal{D}_1=\mathcal{D}_{G_1^{(b)},s}$ (Fig.~\ref{fig:attain}(a)). The corrected observable is again a sum over the block, and $\mathcal{D}_1(\check G_2^{(b)})=G_2^{(b)}$, so both outcomes are unbiased.
In every state the mixed moment $\langle x_1x_2\rangle=\operatorname{Tr}(\varrho_b\{G_1^{(b)},G_2^{(b)}\}/2)=\operatorname{Re}\operatorname{Tr}(\varrho_bG_1^{(b)}G_2^{(b)})$ makes the added noise diagonal, with
\begin{equation}
  N_{11}=s,\quad N_{22}=\frac{\langle K_b^{2}\rangle}{4s}+\sum_{n\ge2}\frac{\bigl\langle(i^{n}\operatorname{ad}_{G_1^{(b)}}^{n}G_2^{(b)})^{2}\bigr\rangle}{n!\,(4s)^{n}} ,
  \label{eq:series}
\end{equation}
where $K_b=-i[G_1^{(b)},G_2^{(b)}]$, and the first term of $N_{22}$ is the back-action of the kicks, which shift $G_2^{(b)}$ by $-tK_b$ to first order.
In $\varrho_b$, $\langle K_b^{2}\rangle=\langle K_b\rangle^{2}+O(b)$, and for $s\propto b$ the sum over $n$ is $O(1)$, since each $i^{n}\operatorname{ad}_{G_1^{(b)}}^{n}G_2^{(b)}$ is a sum of bounded operators over the $b$ pairs.
For $s=bt$ with $t>0$ fixed, $(N_{11},N_{22})/b\to(t,\Omega_{12}^{2}/t)$. For spin exchange, $|\Omega_{12}|=r/2$, so varying $t$ traces the blue curve in Fig.~\ref{fig:swap}(a). For $\Omega\ne0$, $t=|\Omega_{12}|$ gives $\operatorname{Tr} N/b=\|\Omega\|_1+O(1/b)$.
When $\langle K_b\rangle=0$, $\inf_{\mathcal M_b}\operatorname{Tr} N/b$ is of order $b^{-1/2}$ provided $K_b\ne0$ and $\varrho$ has full rank.

When $[J_\alpha,\rho]=0$, take $G_\alpha=X_\alpha$, so $K_b$ in Eq.~\eqref{eq:series} becomes $K_b^{(X)}=K_b/\sqrt{\det\mathcal{B}}$ (denoted $K_b$ below).
If $s$ is chosen in advance, the minimum of $s+\langle K_b^2\rangle/(4s)$ in Eq.~\eqref{eq:series} is $\sqrt{\langle K_b^2\rangle}=\sigma_K\sqrt b$, above the bound $\langle|K_b|\rangle\simeq\sigma_K\sqrt{2b/\pi}$ of Eq.~\eqref{eq:sqrtb} given by the central limit theorem.
To approach the lower bound $\langle|K_b|\rangle$, we adapt $s$ to the measured value of $K_b$. For each eigenvalue $k$ of $K_b$, $s+k^2/(4s)=|k|+(2s-|k|)^2/(4s)$.
The meter in Fig.~\ref{fig:attain}(b) measures $K_b$ with noise variance $b^{2/3}$ and sets $2s=\max(|z|,b^{1/3})$ for outcome $z$.
Since $(2s-|k|)^2\le(z-k)^2+b^{2/3}$, the excess over $|k|$ averages to $O(b^{1/3})$.
This measurement preserves $\rho_b$ on average because $[K_b,\rho_b]=0$.
Correcting both currents for its back-action gives $\operatorname{Tr} N=\langle|K_b|\rangle+O(b^{1/3})$.
A quantitative central limit theorem gives $\langle|K_b|\rangle=\sigma_K\sqrt{2b/\pi}+O(1)$, proving Eq.~\eqref{eq:sqrtb} with an $O(b^{-2/3})$ remainder.

For $m$ currents and $W\succ0$, a linear change of variables brings $\sqrt W\Omega\sqrt W$ to a direct sum of $2\times2$ antisymmetric blocks and zeros.
We measure the transformed currents in sequence, correcting each for all preceding meters.
With suitable meter variances we approach Eq.~\eqref{eq:price} and, for the normalized currents, Eq.~\eqref{eq:main}.
For singular $W$, we apply this construction on its range and measure the remaining currents last.

\refstepcounter{section}\label{app:D}
\pdfbookmark[2]{Appendix D: Sensing the force}{endmatter-D}
\emph{Appendix \thesection: Sensing the force.}---Estimates of the force obey an analog of Eq.~\eqref{eq:main}, which gives Eq.~\eqref{eq:sensing}.
An estimate $\hat{\bm f}$ from $b$ collisions is locally unbiased at $\bm f=0$ if $\langle\hat f_\alpha\rangle=0$, $\partial_{f_\beta}\langle\hat f_\alpha\rangle=\delta_{\alpha\beta}$, and $\partial_{\lambda_\beta}\langle\hat f_\alpha\rangle=0$.
For the first-moment operators $G_\alpha=\int\hat f_\alpha\,M(d\hat{\bm f})$ of any estimate, unbiasedness holds by definition for the $G_\alpha$, and the Gram-matrix bound $N-i\Omega\succeq0$ of Eq.~\eqref{eq:gram} becomes Holevo's inequality $\operatorname{Cov}(\hat{\bm f})\succeq V^{G}+i\Omega^{G}$~\cite{Holevo2011}, with $V^{G}$ and $\Omega^{G}$ the matrices $V$ and $\Omega$ of the $G_\alpha$.
Let $J_\alpha=Q_\alpha^B-Q_\alpha^A$ and take $V$, $\Omega$, $\mathcal{B}$ and $L$ to be those of complete exchange. In finite dimensions the derivatives $\dot\rho_\beta=\partial_{f_\beta}\rho_{\bm f}^{\otimes b}|_{\bm f=0}$ span the same complex space as the $J_\beta^{(b)}\rho_b$. This follows from Duhamel's formula, invariance of the span of the centered charges under the evolution generated by $G_0$, and invertibility of $L$.
Since $\partial_{f_\beta}\langle J_\alpha^{(b)}\rangle=bL_{\alpha\beta}$, the operators $\bm P=L^{-1}\bm J^{(b)}/b$ have the same response to $\bm f$ as $\bm G$. Thus $\operatorname{Tr}[(G_\alpha-P_\alpha)\dot\rho_\beta]=0$ for every $\beta$, implying $\operatorname{Tr}[\rho_b(G_\alpha-P_\alpha)P_\beta]=0$.
The remainders therefore only add their positive Gram matrix, $V^{G}+i\Omega^{G}\succeq V^{P}+i\Omega^{P}=L^{-1}(V+i\Omega)L^{-1}/b$.
Since $\partial_{f_\alpha}\ln\rho_{\bm f}|_{\bm f=0}=J_\alpha/2$, the Kubo--Mori Fisher information satisfies $4F^{\mathrm{KM}}=\mathcal{B}=2L$. Holevo's inequality yields
\begin{equation}
  \mathcal{Q}_{\bm f}\equiv b\,(F^{\mathrm{KM}})^{1/2}\operatorname{Cov}(\hat{\bm f})(F^{\mathrm{KM}})^{1/2}\succeq\tilde{V}+i\tilde{\Omega} ,
  \label{eq:Dbound}
\end{equation}
which gives, as in Eq.~\eqref{eq:trnorm}, Eq.~\eqref{eq:main} for $\mathcal{Q}_{\bm f}$, the Holevo bound~\cite{Holevo2011,Suzuki2019,SuzukiYangHayashi2020}.
The real part of Eq.~\eqref{eq:Dbound} gives the quantum Cram\'er--Rao bound $\mathcal{Q}_{\bm f}\succeq\tilde{V}=(F^{\mathrm{KM}})^{1/2}(F^{\mathrm{SLD}})^{-1}(F^{\mathrm{KM}})^{1/2}$, with symmetric logarithmic derivative Fisher information $F^{\mathrm{SLD}}$. The Kubo--Mori bound $\mathcal{Q}_{\bm f}\succeq\openone$ follows from $\tilde{V}\succeq\openone$.
For any unbiased joint measurement of the exchange currents, $\hat{\bm f}=L^{-1}\bm x/b$ is locally unbiased with $G_\alpha=P_\alpha$ and $\mathcal{Q}_{\bm f}=\mathcal{Q}$.

When the evolution generated by $-\ln\gamma$ rotates two centered charges into each other, $F^{\mathrm{KM}}\propto\openone$ and the quadratic term in $\Sigma_{\mathrm{ex}}$ is $\Sigma_{\mathrm{ex}}^{(2)}=2\bm f^{\mathsf{T}}F^{\mathrm{KM}}\bm f$. Thus $b\,\Sigma_{\mathrm{ex}}^{(2)}[\operatorname{Var}(\hat f_1)+\operatorname{Var}(\hat f_2)]/|\bm f|^{2}=2\operatorname{Tr}\mathcal{Q}_{\bm f}$, and Eq.~\eqref{eq:main} for $\mathcal{Q}_{\bm f}$ with $W=\openone$ gives Eq.~\eqref{eq:sensing}.
For $A=\mathcal{Q}_{\bm f}-\tilde{V}$, Eq.~\eqref{eq:Dbound} gives $A-i\tilde{\Omega}\succeq0$, so $A_{11}A_{22}\ge\det A\ge\nu^2/4$. This gives Eq.~\eqref{eq:sensingTradeoff} of Ref.~\cite{SM}, whose boundary is approached as $b\to\infty$ by varying the diagonal weights.
\endgroup

\onecolumngrid
\clearpage
\allowdisplaybreaks[3]
\setcounter{secnumdepth}{2}
\setcounter{tocdepth}{2}
\setcounter{section}{0}
\setcounter{equation}{0}
\setcounter{figure}{0}
\counterwithout*{equation}{section}
\renewcommand{\theequation}{S\arabic{equation}}
\renewcommand{\thefigure}{S\arabic{figure}}
\renewcommand{\thesection}{S\arabic{section}}
\renewcommand{\thesubsection}{\thesection.\Alph{subsection}}

\hypertarget{supplement}{}
\pdfbookmark[0]{Supplemental Material}{supplement-title}
\begin{center}
  {\large\bfseries Supplemental Material for\\
  ``Thermodynamic Precision Limits in Non-Abelian Quantum Transport''\par}
  \bigskip
  \renewcommand{\thefootnote}{\fnsymbol{footnote}}
  Hongzhen Chen\footnote{\href{mailto:hzchen@szu.edu.cn}{hzchen@szu.edu.cn}}\par
  {\small\itshape Institute of Quantum Precision Measurement, State Key Laboratory of Radio Frequency Heterogeneous Integration,\\
  College of Physics and Optoelectronic Engineering, Shenzhen University, Shenzhen, China\par}
  {\small (Dated: \today)\par}
\end{center}
\bigskip
\pagenumbering{arabic}
\thispagestyle{empty}

{\hypersetup{linkcolor=black}
\section*{Contents}
\startcontents
\printcontents{}{1}{}}

\section{Collisional transport and single-current precision limit}
\label{sec:setting}

Two reservoirs, $A$ and $B$, emit carriers that collide pairwise, as in Fig.~\ref{fig:scheme}(a) of the main text, and we follow the charges that a collision transfers from one carrier to the other.
Each carrier has Hermitian charges $Q_\alpha$ that need not commute with one another.
The charges whose transfer is measured are $Q_1,\dots,Q_m$. The carrier states may also depend on charges whose transfer is not measured, such as the energy. We assume finite-dimensional carriers except when considering bosonic modes.
For a pair of carriers, one from $A$ and one from $B$, we write $Q^{A}_\alpha=Q_\alpha\otimes\openone$, $Q^{B}_\alpha=\openone\otimes Q_\alpha$, and
\begin{equation}
  Q^{A+B}_\alpha=Q^{A}_\alpha+Q^{B}_\alpha,\qquad D_\alpha=Q^{B}_\alpha-Q^{A}_\alpha .
  \label{eq:charges}
\end{equation}
A collision is a known unitary $U$ that conserves every total charge, $[U,Q^{A+B}_\alpha]=0$.
Carriers leave the reservoirs in generalized Gibbs states, with affinities $\bm\lambda_A=\bm\lambda+\bm f/2$ for $A$ and $\bm\lambda_B=\bm\lambda-\bm f/2$ for $B$. Their difference $\bm f=\bm\lambda_A-\bm\lambda_B$ is the thermodynamic force. In Secs.~\ref{sec:setting}--\ref{sec:attain} we take it nonzero only along the measured charges. The state of a pair is
\begin{equation}
  \rho_{\bm f}=\frac{e^{-G_{\bm f}}}{\mathcal Z_{\bm f}},\qquad
  G_{\bm f}=G_0-\frac12\,\bm f\cdot\bm D,\qquad G_0=\bm\lambda\cdot\bm Q^{A+B} .
  \label{eq:family}
\end{equation}
The reference state is $\rho\equiv\rho_{0}=\gamma\otimes\gamma$ with $\gamma\propto e^{-\bm\lambda\cdot\bm Q}$, which has full rank.
Since $U$ commutes with $G_0$, the reference is invariant, $U\rho U^{\dagger}=\rho$.

The charge that the carrier from $A$ gains in a collision is the current of $Q_\alpha$, the Heisenberg-picture operator
\begin{equation}
  J_\alpha=U^{\dagger}Q^{A}_\alpha U-Q^{A}_\alpha=-\bigl(U^{\dagger}Q^{B}_\alpha U-Q^{B}_\alpha\bigr),
  \label{eq:Jdef}
\end{equation}
where the second form follows from conservation.

How close a single current comes to the thermodynamic uncertainty relation (TUR) of the main text, Eq.~\eqref{eq:TUR}, is decided by two quantities, its fluctuations and the entropy that a collision produces.
That entropy is $\Sigma(\bm f)=D(U\rho_{\bm f}U^{\dagger}\|\rho_{\bm f})$, the relative entropy of the outgoing state of the pair to the incoming one, as in the main text.
Since the von Neumann entropy is invariant under $U$,
\begin{equation}
  \Sigma(\bm f)=-\operatorname{Tr}(U\rho_{\bm f}U^{\dagger}\ln\rho_{\bm f})+\operatorname{Tr}(\rho_{\bm f}\ln\rho_{\bm f})=\operatorname{Tr}\bigl[\rho_{\bm f}\,(U^{\dagger}G_{\bm f}U-G_{\bm f})\bigr].
  \label{eq:entropyG}
\end{equation}
The term $G_0$ of $G_{\bm f}$ is conserved, and Eq.~\eqref{eq:Jdef} gives $U^{\dagger}D_\alpha U-D_\alpha=-2J_\alpha$, so that $U^{\dagger}G_{\bm f}U-G_{\bm f}=\bm f\cdot\bm J$ and
\begin{equation}
  \Sigma(\bm f)=\bm f\cdot\bm j(\bm f),\qquad j_\alpha(\bm f)=\operatorname{Tr}(\rho_{\bm f}J_\alpha),
  \label{eq:entropy}
\end{equation}
the sum of fluxes times forces, exact for any $\bm f$.
At $\bm f=0$ the state is the invariant reference, and all mean currents vanish, $\bm j(0)=0$.

\subsection{Fluctuation--dissipation relation}
\label{sec:fdt}

To determine the leading term of the entropy production in Eq.~\eqref{eq:entropy}, we need the response of the currents to the thermodynamic force.
For Hermitian observables $\mathcal O,\mathcal O'$, the Kubo--Mori (KM) inner product at $\rho$ is
\begin{equation}
  \langle\mathcal O,\mathcal O'\rangle_{\mathrm{KM}}=\int_0^1\!d\mu\,\operatorname{Tr}\bigl(\rho^{\mu}\,\mathcal O\,\rho^{1-\mu}\,\mathcal O'\bigr)
  =\sum_{i,j}\Lambda(p_i,p_j)\,\mathcal O_{ij}\,\mathcal O'_{ji},
  \qquad \Lambda(p,p')=\frac{p-p'}{\ln p-\ln p'},
  \label{eq:KM}
\end{equation}
where the second expression holds in an eigenbasis of $\rho$ with eigenvalues $p_i$, $\Lambda(p,p')$ is the logarithmic mean of $p$ and $p'$, and $\Lambda(p,p)=p$.
This inner product is real, symmetric, and positive definite. The Kubo--Mori covariance is the inner product of the centered observables $\delta\mathcal O=\mathcal O-\operatorname{Tr}(\rho\mathcal O)$ and $\delta\mathcal O'$.
Its role comes from Duhamel's formula: for the family $\rho_\epsilon=e^{-G+\epsilon\mathcal O}/\operatorname{Tr} e^{-G+\epsilon\mathcal O}$ with $\rho_0=\rho$ and a Hermitian perturbation $\mathcal O$ of the generator,
\begin{equation}
  \frac{d\rho_\epsilon}{d\epsilon}\bigg|_{\epsilon=0}=\int_0^1\!d\mu\,\rho^{\mu}\,\delta\mathcal O\,\rho^{1-\mu},
  \qquad\text{so that}\qquad
  \frac{d}{d\epsilon}\operatorname{Tr}(\rho_\epsilon\mathcal O')\Big|_{\epsilon=0}=\langle\delta\mathcal O,\delta\mathcal O'\rangle_{\mathrm{KM}}.
  \label{eq:duhamel}
\end{equation}
At the reference the currents have the symmetrized covariance matrix $V$ and the Kubo--Mori covariance matrix $\mathcal{B}$,
\begin{equation}
  V_{\alpha\beta}=\operatorname{Re}\operatorname{Tr}(\rho J_\alpha J_\beta),\qquad \mathcal{B}_{\alpha\beta}=\langle J_\alpha,J_\beta\rangle_{\mathrm{KM}}.
  \label{eq:VB}
\end{equation}

Near equilibrium the currents respond linearly to the force.
Let $L_{\alpha\beta}=\partial j_\alpha/\partial f_\beta$ at $\bm f=0$ be the Onsager matrix. Since the family~\eqref{eq:family} is exponential in $\bm f$, Duhamel's formula~\eqref{eq:duhamel}, with the perturbation $-\partial G_{\bm f}/\partial f_\beta=\tfrac12D_\beta$, gives $L_{\alpha\beta}=\tfrac12\langle D_\beta,J_\alpha\rangle_{\mathrm{KM}}$.
To express the response in terms of the charges of carrier $A$, write $\mathcal U(\mathcal O)=U^\dagger\mathcal O U$. Since $U$ commutes with $\rho$, $\mathcal U$ preserves the Kubo--Mori inner product. Charge conservation gives $2J_\alpha=(1-\mathcal U)D_\alpha$ and $\mathcal U Q_\beta^{A+B}=Q_\beta^{A+B}$, so
\begin{equation}
  2\langle J_\alpha,Q_\beta^{A+B}\rangle_{\mathrm{KM}}=\langle D_\alpha,(1-\mathcal U^{-1})Q_\beta^{A+B}\rangle_{\mathrm{KM}}=0.
  \label{eq:orth}
\end{equation}
With $D_\beta=Q^{A+B}_\beta-2Q^{A}_\beta$ the response becomes
\begin{equation}
  L_{\alpha\beta}=\frac14\langle(1-\mathcal U)D_\alpha,D_\beta\rangle_{\mathrm{KM}}=\frac12\langle J_\alpha,D_\beta\rangle_{\mathrm{KM}}=-\langle J_\alpha,Q_\beta^A\rangle_{\mathrm{KM}}.
  \label{eq:response}
\end{equation}
Charge conservation also ties this response to the Kubo--Mori covariance matrix $\mathcal{B}$ of the currents.
Moving $\mathcal U$ to the second argument replaces it by $\mathcal U^{-1}$. Hence $L(U^\dagger)=L(U)^{\mathsf{T}}$ and
\begin{equation}
  \mathcal{B}_{\alpha\beta}=\frac14\langle(2-\mathcal U-\mathcal U^{-1})D_\alpha,D_\beta\rangle_{\mathrm{KM}}=L_{\alpha\beta}+L_{\beta\alpha}.
  \label{eq:FD}
\end{equation}
Equation~\eqref{eq:FD} fixes the symmetric part of $L$. For a collision that is its own inverse up to a phase, $U^{2}=e^{i\phi}\openone$, as in complete exchange, $L(U^\dagger)=L(U)$ and hence $L=L^{\mathsf{T}}$.
In general, the antisymmetric part of $L$ can affect the current but drops out of $\bm f^{\mathsf{T}}L\bm f$. Since $\bm j(0)=0$ and $\Sigma=\bm f\cdot\bm j$,
\begin{equation}
  \bm j=L\bm f+O(|\bm f|^{2}),\qquad \Sigma=\frac12\,\bm f^{\mathsf{T}}\mathcal{B}\bm f+O(|\bm f|^{3}).
  \label{eq:quadratic}
\end{equation}
Equations~\eqref{eq:FD} and~\eqref{eq:quadratic} give Eq.~\eqref{eq:FDT} of the main text.
We take $J_1,\dots,J_m$ linearly independent. Then $\mathcal{B}\succ0$, because the Kubo--Mori inner product is positive definite on centered operators and the reference has full rank. The Onsager matrix is invertible as well, because $L\bm v=0$ implies $\bm v^{\mathsf{T}}\mathcal{B}\bm v=2\bm v^{\mathsf{T}}L\bm v=0$ and hence $\bm v=0$.
Near equilibrium the entropy production is fixed by $\mathcal{B}$, whereas the fluctuations of the currents are governed by $V$.

\subsection{Single-current thermodynamic uncertainty relation and intrinsic cost}
\label{sec:single}

For a single driven charge ($m=1$), a projective measurement of its current $J$ gives the mean and variance entering the TUR ratio $\mathcal{Q}$.
The thermodynamic force $f$ is then a scalar.
The entropy production is exactly $\Sigma=fj$ by Eq.~\eqref{eq:entropy}, and the current is $j=Lf+O(f^{2})$ with $\mathcal{B}=2L$ by Eqs.~\eqref{eq:FD} and~\eqref{eq:quadratic}.
As $f\to0$ the variance of $J$ in the driven state tends to its value $V=\operatorname{Tr}(\rho J^{2})$ at the reference, so that
\begin{equation}
  \mathcal{Q}=\frac{\Sigma\,\operatorname{Var}(J)}{2j^{2}}=\frac{f\,\operatorname{Var}(J)}{2j}\;\longrightarrow\;\frac{V}{2L}=\frac{V}{\mathcal{B}},
  \label{eq:singleTUR}
\end{equation}
with $\mathcal{B}=\langle J,J\rangle_{\mathrm{KM}}$ the Kubo--Mori variance of the current.

The TUR near equilibrium is thus a comparison of $V$ with $\mathcal{B}$.

In the eigenbasis of $\rho$ used in Eq.~\eqref{eq:KM},
\begin{equation}
  V=\sum_{ij}\frac12(p_i+p_j)\,|J_{ij}|^{2},\qquad \mathcal{B}=\sum_{ij}\Lambda(p_i,p_j)\,|J_{ij}|^{2},
  \label{eq:VN}
\end{equation}
so that the two differ only through the matrix elements of $J$ between levels of different weight, that is, through the noncommutativity of the current with the state. With $p_i/p_j=e^{\nu_{ij}}$, their difference is
\begin{equation}
  V-\mathcal{B}=\sum_{p_i\ne p_j}\Lambda(p_i,p_j)\Bigl[\frac{\nu_{ij}}{2}\coth\frac{\nu_{ij}}{2}-1\Bigr]|J_{ij}|^{2}\ge0 ,
  \label{eq:sign}
\end{equation}
because the ratio of the arithmetic mean to the logarithmic mean is the factor $(\nu_{ij}/2)\coth(\nu_{ij}/2)\ge1$ of the quantum fluctuation--dissipation theorem, with equality only for $\nu_{ij}=0$.
Equations~\eqref{eq:singleTUR} and~\eqref{eq:sign} give $\lim_{f\to0}\mathcal{Q}\ge1$, with equality if and only if $[\rho,J]=0$.
If $[Q_1,Q_\beta]=0$, conservation of $Q_\beta^{A+B}$ gives
\begin{equation}
  [J,Q^{A+B}_\beta]
  =U^{\dagger}[Q^{A}_1,Q^{A+B}_\beta]U-[Q^{A}_1,Q^{A+B}_\beta]
  =U^{\dagger}\bigl([Q_1,Q_\beta]\otimes\openone\bigr)U-[Q_1,Q_\beta]\otimes\openone=0.
  \label{eq:commute}
\end{equation}
When $Q_1$ commutes with every charge entering $G_0$, summing these identities with coefficients $\lambda_\beta$ gives $[J,G_0]=0$ and hence $[J,\rho]=0$.
The limiting ratio can therefore exceed one only if $\rho$ depends on a charge that does not commute with $Q_1$, as for the transverse currents of polarized spins.

For several currents the same comparison applies to every combination $J_{\bm v}=\sum_\alpha v_\alpha J_\alpha$ with a real vector $\bm v$. Its variance and Kubo--Mori variance are $\bm v^{\mathsf{T}}V\bm v$ and $\bm v^{\mathsf{T}}\mathcal{B}\bm v$, so that
\begin{equation}
  \mathcal{B}\preceq V,\qquad\text{with}\quad \bm v^{\mathsf{T}}\mathcal{B}\bm v=\bm v^{\mathsf{T}}V\bm v\quad\text{if and only if}\quad[\rho,J_{\bm v}]=0 .
  \label{eq:intrinsic}
\end{equation}
In terms of the normalized covariance, Eq.~\eqref{eq:intrinsic} reads $\tilde{V}=\mathcal{B}^{-1/2}V\mathcal{B}^{-1/2}\succeq\openone$. The intrinsic cost is the excess $\tilde V-\openone$ over the classical bound.

\section{Precision limits for joint measurements of noncommuting currents}
\label{sec:lower}

Currents that do not commute have no projective measurement in common.
To extend the TUR of Sec.~\ref{sec:single} to unbiased joint measurements, we bound the added noise in terms of the mean commutators of the currents.

\subsection{Unbiased joint measurements and added noise}

A measurement with positive operator-valued measure (POVM) $M(d\bm x)$ and outcome $\bm x\in\mathbb R^{m}$ is an unbiased joint measurement of the currents if its second moments are finite and its first-moment operators are the currents,
\begin{equation}
  \int x_\alpha\,M(d\bm x)=J_\alpha\qquad\text{for all }\alpha,
  \label{eq:unbiased}
\end{equation}
so that the mean of $\bm x$ equals that of the currents in every state.

The meter acts on the outgoing carriers [Fig.~\ref{fig:scheme}(a) of the main text]. If its POVM there is $M_{\mathrm{out}}(d\bm x)$, the POVM of Eq.~\eqref{eq:unbiased} is $M(d\bm x)=U^{\dagger}M_{\mathrm{out}}(d\bm x)\,U$ on the incoming pair. Measuring $M$ on any input state $\varrho$ gives the same outcome probabilities as measuring $M_{\mathrm{out}}$ on $U\varrho U^\dagger$.

Write $\langle J_\alpha\rangle=\operatorname{Tr}(\varrho J_\alpha)$. The covariance of the outcome is
\begin{equation}
  \operatorname{Cov}_\varrho(\bm x)_{\alpha\beta}=\int(x_\alpha-\langle J_\alpha\rangle)\,(x_\beta-\langle J_\beta\rangle)\,\operatorname{Tr}[\varrho\,M(d\bm x)] .
  \label{eq:cov}
\end{equation}
With $x_\alpha-\langle J_\alpha\rangle=(x_\alpha-J_\alpha)+(J_\alpha-\langle J_\alpha\rangle)$, the cross terms in the expansion vanish by Eq.~\eqref{eq:unbiased} and $\int M(d\bm x)=\openone$, and
\begin{equation}
  \operatorname{Cov}_\varrho(\bm x)_{\alpha\beta}=\operatorname{Tr}(\varrho\,\delta J_\alpha\,\delta J_\beta)+\operatorname{Tr}\Bigl[\varrho\int(x_\alpha-J_\alpha)\,M(d\bm x)\,(x_\beta-J_\beta)\Bigr],
  \label{eq:decomp}
\end{equation}
where $\delta J_\alpha=J_\alpha-\langle J_\alpha\rangle$.
The first term is $\operatorname{Tr}(\varrho\,\delta J_\alpha\,\delta J_\beta)=V^{\varrho}_{\alpha\beta}+i\Omega^{\varrho}_{\alpha\beta}$, with the mean commutator $\Omega^{\varrho}_{\alpha\beta}=\operatorname{Tr}(\varrho[J_\alpha,J_\beta])/2i$.
Since the covariance is real, the second term is $N_{\alpha\beta}-i\Omega^{\varrho}_{\alpha\beta}$.
Taking the real parts gives~$\operatorname{Cov}_\varrho(\bm x)=V^{\varrho}+N$, with
\begin{equation}
  \begin{aligned}
  V^{\varrho}_{\alpha\beta}&=\operatorname{Re}\operatorname{Tr}(\varrho\,\delta J_\alpha\,\delta J_\beta),\\
  N_{\alpha\beta}&=\operatorname{Re}\operatorname{Tr}\Bigl[\varrho\int(x_\alpha-J_\alpha)\,M(d\bm x)\,(x_\beta-J_\beta)\Bigr],
  \end{aligned}
  \label{eq:covs}
\end{equation}
where $V^{\varrho}$ is the covariance of the currents, and the added noise $N$ is the excess covariance of the outcome.
For any real $\bm v$, write $x_{\bm v}=\bm v^{\mathsf{T}}\bm x$ and $J_{\bm v}=\bm v^{\mathsf{T}}\bm J$. Positivity of the POVM gives
\begin{equation}
  \bm v^{\mathsf{T}}N\bm v=\operatorname{Tr}\Bigl[\varrho\int(x_{\bm v}-J_{\bm v})\,M(d\bm x)\,(x_{\bm v}-J_{\bm v})\Bigr]\ge0,\qquad N\succeq0 .
  \label{eq:Npos}
\end{equation}

At the reference $\rho=\gamma\otimes\gamma$, we write $V=V^\rho$, as in Eq.~\eqref{eq:VB}, and $\Omega=\Omega^\rho$.
Consider a block of $b$ independent collisions with identically prepared incoming pairs. The block currents are $J^{(b)}_\alpha=\sum_{k=1}^{b}\openone^{\otimes(k-1)}\otimes J_\alpha\otimes\openone^{\otimes(b-k)}$. At the reference $\rho_b\equiv\rho^{\otimes b}$, their covariance matrix and matrix of mean commutators are $bV$ and $b\Omega$.
The superscript $(b)$ always marks such a sum over the block, whereas a superscript equal to a summation index, as in $K^{(k)}=\openone^{\otimes(k-1)}\otimes K\otimes\openone^{\otimes(b-k)}$, places an operator of one pair on the $k$th pair.

The POVM is arbitrary: it may act collectively on all $2b$ carriers, use ancillas, proceed in adaptive steps, and process its outcomes classically. We write $\mathcal M_b$ for the set of unbiased joint measurements on $b$ collisions.

In random switching, each collision is used to measure a single current $J_\alpha$, chosen independently with probability $p_\alpha>0$, where $\sum_\alpha p_\alpha=1$. The outcome is divided by $p_\alpha$ and reported for that current, with zero for all others. This reproduces each $J_\alpha$ as a first-moment operator. At the reference the mean currents vanish, so that summing over $b$ collisions gives $\operatorname{Cov}(\bm x)_{\alpha\beta}=bV_{\alpha\alpha}\delta_{\alpha\beta}/p_\alpha$. In particular, for $p_\alpha=1/m$ the variance of each outcome is $m$ times the variance of the corresponding block current.

\subsection{Measurement uncertainty relation for added noise}

To bound the added noise, we compare the commuting pointers of the joint measurement with the currents they represent.
By Naimark's theorem there are a Hilbert space $\mathcal K$, an isometry $\mathcal V$ into $\mathcal K$, and a projection-valued measure $E$ on $\mathbb R^{m}$ such that $M(d\bm x)=\mathcal V^{\dagger}E(d\bm x)\mathcal V$.
The pointers $O_\alpha=\int x_\alpha E(d\bm x)$ commute, and finiteness of the second moments makes $O_\alpha\mathcal V$ bounded.
The unbiasedness condition~\eqref{eq:unbiased} reads $\mathcal V^{\dagger}O_\alpha\mathcal V=J_\alpha$.
On the input subspace, each error operator is the difference between a pointer and the corresponding embedded current,
\begin{equation}
  \Delta_\alpha=O_\alpha\mathcal V-\mathcal VJ_\alpha=(\openone-\mathcal V\mathcal V^{\dagger})\,O_\alpha\mathcal V,\qquad \Delta_\alpha^{\dagger}\Delta_\beta=(O_\alpha\mathcal V)^{\dagger}(O_\beta\mathcal V)-J_\alpha J_\beta .
  \label{eq:errors}
\end{equation}
By Eq.~\eqref{eq:unbiased} and $\int M(d\bm x)=\openone$, $\Delta_\alpha^{\dagger}\Delta_\beta=\int(x_\alpha-J_\alpha)\,M(d\bm x)\,(x_\beta-J_\beta)$, the operator whose mean is the second term of Eq.~\eqref{eq:decomp}. Positivity of the Gram matrix $\operatorname{Tr}(\varrho\,\Delta_\alpha^{\dagger}\Delta_\beta)=N_{\alpha\beta}-i\Omega^{\varrho}_{\alpha\beta}$ gives
\begin{equation}
  N-i\,\Omega^{\varrho}\succeq0 .
  \label{eq:gramSM}
\end{equation}
Because the pointers commute, the antisymmetric part of the Gram matrix comes from the commutator of the currents alone.
Inequality~\eqref{eq:gramSM} is standard~\cite{Holevo2011} and holds for arbitrary Hermitian observables in any state. The diagonal element $N_{\alpha\alpha}$ is the mean-square noise of Ozawa~\cite{Ozawa2004}.

For an operator $A$, write $|A|=\sqrt{A^{\dagger}A}$, $\|A\|_1=\operatorname{Tr}|A|$, $\|A\|_2=\sqrt{\operatorname{Tr}(A^{\dagger}A)}$, and $\|A\|$ for the operator norm.

\begin{theorem}[Lower bound on the added noise]\label{thm:lower}
Let $\varrho$ be any state of one pair and $\varrho_b=\varrho^{\otimes b}$.
The outcome $\bm x$ of every unbiased joint measurement of the currents on $b$ collisions has, in the state $\varrho_b$, the covariance $\operatorname{Cov}(\bm x)=bV^{\varrho}+N$, where the added noise obeys
\begin{equation}
  N-ib\,\Omega^{\varrho}\succeq0,\qquad\frac1b\operatorname{Tr}(WN)\;\ge\;\bigl\|\sqrt W\,\Omega^{\varrho}\sqrt W\bigr\|_1\quad\text{for every real }W\succeq0 .
  \label{eq:priceSM}
\end{equation}
\end{theorem}

\begin{proof}
In the state $\varrho_b$ the block currents have the covariance matrix $bV^{\varrho}$ and the matrix of mean commutators $b\,\Omega^{\varrho}$, so that the first statement of Eq.~\eqref{eq:priceSM} is Eq.~\eqref{eq:gramSM}.
Let $S$ be any real $m\times m$ matrix.
Then $P\equiv S(N-ib\,\Omega^{\varrho})S^{\mathsf{T}}\succeq0$, with real part $SNS^{\mathsf{T}}$ and imaginary part $-b\,S\Omega^{\varrho}S^{\mathsf{T}}$.
Since $P$ is positive semidefinite, $2\|\operatorname{Im} P\|_1=\|P-P^{\mathsf{T}}\|_1\le\|P\|_1+\|P^{\mathsf{T}}\|_1=2\operatorname{Tr} P$.
Hence
\begin{equation}
  \operatorname{Tr}(SNS^{\mathsf{T}})\;\ge\;b\,\bigl\|S\,\Omega^{\varrho}S^{\mathsf{T}}\bigr\|_1 .
  \label{eq:Sbound}
\end{equation}
The choice $S=\sqrt W$ gives Eq.~\eqref{eq:priceSM}.
\end{proof}

Equation~\eqref{eq:priceSM} holds at any force. For $b=1$ its trace bound reduces to Eq.~\eqref{eq:price} of the main text.

\subsection{Thermodynamic uncertainty relation and readout cost}
\label{sec:readout}

With $\mathcal{B}\succ0$ the bound on the added noise can be normalized by the dissipation.
For an input state $\varrho$ write $\mathcal{Q}^{\varrho}=\mathcal{B}^{-1/2}\operatorname{Cov}_{\varrho^{\otimes b}}(\bm x)\mathcal{B}^{-1/2}/b$, keeping $\mathcal{B}$ fixed at equilibrium. At the reference we write $\mathcal{Q}=\mathcal{Q}^\rho$.
Choose a unit vector $\bm u$ and set $\bm v=\mathcal{B}^{-1/2}\bm u$ and $\bm f=f\bm v$. The block outcome $x_{\bm v}=\bm v^{\mathsf{T}}\bm x$ satisfies $f\langle x_{\bm v}\rangle_{\bm f}=b\Sigma$ by unbiasedness and Eq.~\eqref{eq:entropy}. Hence, for $\Sigma>0$,
\begin{equation}
  \frac{b\Sigma\,\operatorname{Var}_{\bm f}(x_{\bm v})}{2\langle x_{\bm v}\rangle_{\bm f}^{2}}
  =\frac{f^2}{2\Sigma}\,\bm u^{\mathsf{T}}\mathcal{Q}^{\rho_{\bm f}}\bm u .
  \label{eq:ratiofinite}
\end{equation}
For fixed $b$ and a fixed POVM, continuity of the second moments gives $\mathcal{Q}^{\rho_{\bm f}}\to\mathcal{Q}$. Since $\Sigma=f^2/2+O(f^3)$ by Eq.~\eqref{eq:quadratic}, we obtain
\begin{equation}
  \frac{b\Sigma\,\operatorname{Var}(x_{\bm v})}{2\langle x_{\bm v}\rangle^{2}}\;\longrightarrow\;\bm u^{\mathsf{T}}\mathcal{Q}\bm u\quad\text{as }f\to0.
  \label{eq:unituq}
\end{equation}
At the reference, with $\tilde{V}=\mathcal{B}^{-1/2}V\mathcal{B}^{-1/2}$ and $\tilde{\Omega}=\mathcal{B}^{-1/2}\Omega \mathcal{B}^{-1/2}$, the choice $S=\sqrt W\mathcal{B}^{-1/2}$ in Eq.~\eqref{eq:Sbound} gives, for any number $m$ of currents, any unbiased joint measurement on $b$ collisions, and any real $W\succeq0$,
\begin{equation}
  \operatorname{Tr}(W\mathcal{Q})\;\ge\;\operatorname{Tr}(W\tilde{V})+\bigl\|\sqrt W\tilde{\Omega}\sqrt W\bigr\|_1 ,
  \label{eq:lowerSM}
\end{equation}
because $\operatorname{Tr}(SNS^{\mathsf{T}})=b\,[\operatorname{Tr}(W\mathcal{Q})-\operatorname{Tr}(W\tilde{V})]$ and $S\Omega S^{\mathsf{T}}=\sqrt W\tilde{\Omega}\sqrt W$.
Equation~\eqref{eq:lowerSM} is the per-collision form of Eq.~\eqref{eq:main} of the main text.
The same proof applies in any state $\varrho$, with $\mathcal{Q}^\varrho$, $\tilde V^\varrho=\mathcal{B}^{-1/2}V^\varrho\mathcal{B}^{-1/2}$ and $\tilde\Omega^\varrho=\mathcal{B}^{-1/2}\Omega^\varrho\mathcal{B}^{-1/2}$ in place of $\mathcal{Q}$, $\tilde V$ and $\tilde\Omega$.

For a single current measured projectively, $N=0$, so $\mathcal{Q}=\tilde{V}$ recovers the $f\to0$ limit in Eq.~\eqref{eq:singleTUR}. For several noncommuting currents, the trace-norm term is the readout cost, a lower bound on the contribution of the added noise to $\operatorname{Tr}(W\mathcal{Q})$.

\subsection{Intrinsic cost and rotating currents}
\label{sec:rotation}

Since $\operatorname{Tr}(\rho[J_\alpha,J_\beta])=\operatorname{Tr}([\rho,J_\alpha]J_\beta)$, a nonzero $\Omega$ requires a current that does not commute with $\rho$, and hence $\tilde{V}\neq\openone$ by Eq.~\eqref{eq:intrinsic}.
To quantify this connection for two currents, we examine their matrix elements between eigenstates of $\rho$.
The normalized currents $X_\alpha=\sum_\beta(\mathcal{B}^{-1/2})_{\alpha\beta}J_\beta$ have the Kubo--Mori covariance matrix $\openone$, the covariance matrix $\tilde{V}$, and the matrix of mean commutators $\tilde{\Omega}$.
In the eigenbasis of Eq.~\eqref{eq:KM}, write $p_i/p_j=e^{\nu_{ij}}$, and let each matrix element of $X_+=X_1+iX_2$ carry the weight
\begin{equation}
  w_{ij}=\frac12\Lambda(p_i,p_j)\,\bigl|(X_+)_{ij}\bigr|^{2} .
  \label{eq:weights}
\end{equation}
The identities $\Lambda(p_i,p_j)\,\nu_{ij}=p_i-p_j$ and $\Lambda(p_i,p_j)\,(\nu_{ij}/2)\coth(\nu_{ij}/2)=(p_i+p_j)/2$ give
\begin{equation}
  \sum_{ij}w_{ij}=1,\qquad \sum_{ij}w_{ij}\,\nu_{ij}=\frac12\operatorname{Tr}\bigl(\rho\,[X_+,X_+^{\dagger}]\bigr)=2\tilde{\Omega}_{12},\qquad \sum_{ij}w_{ij}\,\frac{\nu_{ij}}{2}\coth\frac{\nu_{ij}}{2}=\frac12\operatorname{Tr}\tilde{V},
  \label{eq:weightsums}
\end{equation}
where the cross terms between $X_1$ and $X_2$ cancel in the first and third sums because they are odd under $i\leftrightarrow j$ while the weights $\Lambda(p_i,p_j)$ and $(p_i+p_j)/2$ are symmetric. They survive in the second because $\Lambda(p_i,p_j)\nu_{ij}=p_i-p_j$ is odd, giving $2\tilde{\Omega}_{12}$.
The $w_{ij}$ thus form a probability distribution. The mean of $\nu_{ij}/2$ has magnitude $|\tilde\Omega_{12}|=\|\tilde\Omega\|_1/2$, the readout cost per current for $W=\openone_2$. The mean of $(\nu_{ij}/2)\coth(\nu_{ij}/2)$ is the intrinsic contribution per current, $\tfrac12\operatorname{Tr}\tilde V$.
Since $(\nu/2)\coth(\nu/2)$ is even and strictly convex, with second derivative $\tfrac12\operatorname{csch}^{2}(\nu/2)\,[(\nu/2)\coth(\nu/2)-1]>0$ for $\nu\ne0$ and $1/6$ at $\nu=0$, Jensen's inequality gives
\begin{equation}
  \frac12\operatorname{Tr}\tilde{V}\;\ge\;\frac\kappa2\coth\frac\kappa2,\qquad \kappa=\|\tilde{\Omega}\|_1=\frac{|\operatorname{Tr}(\rho[J_1,J_2])|}{\sqrt{\det \mathcal{B}}} ,
  \label{eq:intrinsictwo}
\end{equation}
with equality if and only if $\nu_{ij}$ takes one value wherever $(X_+)_{ij}\neq0$. Since $[G_0,X_+]_{ij}=-\nu_{ij}(X_+)_{ij}$ by Eq.~\eqref{eq:family}, this is equivalent to $[G_0,X_+]=-2\tilde{\Omega}_{12}X_+$. For $\tilde{\Omega}_{12}\neq0$ the evolution generated by $G_0$ then rotates the normalized currents into each other, whereas for $\tilde{\Omega}_{12}=0$ it leaves $X_+$ invariant and both currents commute with $\rho$.
With Eq.~\eqref{eq:lowerSM} for $W=\openone$, every unbiased joint measurement of two currents therefore obeys
\begin{equation}
  \frac12\operatorname{Tr}\mathcal{Q}\;\ge\;\frac12\operatorname{Tr}\tilde{V}+\frac\kappa2\;\ge\;\frac{\kappa}{1-e^{-\kappa}} .
  \label{eq:twoLevel}
\end{equation}

We next consider the case in which $G_0$ rotates the original currents $J_1$ and $J_2$ into each other. With $J_+=J_1+iJ_2$, we choose the sign of $J_2$ so that $[G_0,J_+]=\nu J_+$ with $\nu>0$.
The evolution generated by $G_0$ is $J_\alpha(s)=e^{iG_0s}J_\alpha e^{-iG_0s}$, with dimensionless parameter $s$. For $G_0=\mathcal H/(k_{\mathrm{B}} T)$, the corresponding physical time is $t=\hbar s/(k_{\mathrm{B}} T)$.
To identify such pairs of currents, suppose the charges close under commutation, $[Q_\alpha,Q_\beta]=i\sum_\gamma C_{\alpha\beta}^{\gamma}Q_\gamma$.
For every conserving collision,
\begin{equation}
  [Q^{A+B}_\beta,J_\alpha]
  =U^{\dagger}[Q^{A+B}_\beta,Q^{A}_\alpha]U-[Q^{A+B}_\beta,Q^{A}_\alpha]
  =U^{\dagger}\bigl([Q_\beta,Q_\alpha]\otimes\openone\bigr)U-[Q_\beta,Q_\alpha]\otimes\openone,
\end{equation}
hence
\begin{equation}
  [G_0,J_\alpha]=i\sum_{\beta,\gamma}\lambda_\beta C_{\beta\alpha}^{\gamma}\,J_\gamma .
  \label{eq:rotation}
\end{equation}
The index $\gamma$ runs over all charges needed to close the algebra, including those whose transfer is not measured. The corresponding currents therefore span a subspace invariant under the evolution generated by $G_0$.
For carriers of arbitrary spin polarized along $z$, take $G_0=-\nu(S_z^{A}+S_z^{B})$ with $\nu>0$ and let $U=\sum_je^{i\phi_j}\Pi_j$ be any rotation-invariant collision, where $\Pi_j$ projects onto total spin $j$.
With $J_1=J_x$ and $J_2=-J_y$, the commutation relation $[S_z,S_x-iS_y]=-(S_x-iS_y)$ and Eq.~\eqref{eq:rotation} give $[G_0,J_1+iJ_2]=\nu(J_1+iJ_2)$.

For any pair of currents satisfying the rotation relation, the evolution at $s=\pi/(2\nu)$ maps $(J_1,J_2)$ to $(-J_2,J_1)$.
Since $\rho$ is invariant, this rotation leaves the real symmetric matrices $V$ and $\mathcal{B}$ unchanged.
Both must therefore be proportional to $\openone$, so $X_+\propto J_+$.
The relation $\rho J_+=e^{-\nu}J_+\rho$ implies $\nu_{ij}=-\nu$ for every nonzero weight in Eq.~\eqref{eq:weights}.
Equation~\eqref{eq:weightsums} then yields
\begin{equation}
  \tilde V=\frac{\nu}{2}\coth\frac{\nu}{2}\,\openone,\qquad \tilde\Omega_{12}=-\frac{\nu}{2}.
  \label{eq:JpmSM}
\end{equation}
Thus $\kappa=\nu$ and the bound of Eq.~\eqref{eq:intrinsictwo} is saturated. Reversing the sign of $J_2$ reverses that of $\Omega_{12}$ without changing the bounds, which depend only on $\|\tilde{\Omega}\|_1=\nu$.

For a single collision, take $\bm u=\bm e_\alpha$ in Eq.~\eqref{eq:unituq}. Since $\mathcal{B}\propto\openone$, only $Q_\alpha$ is driven and the scale factor in $x_{\bm v}$ cancels in the ratio, giving $\Sigma\,\operatorname{Var}(x_\alpha)/(2\langle x_\alpha\rangle^{2})\to\mathcal{Q}_{\alpha\alpha}$ as $f\to0$. When the two charges are driven separately with the same meter and the same reference state, the mean of the two limiting ratios is $\tfrac12\operatorname{Tr}\mathcal{Q}$. Equation~\eqref{eq:twoLevel} with $\kappa=\nu$ then gives $\tfrac12\operatorname{Tr}\mathcal{Q}\ge\nu/(1-e^{-\nu})$, as in Eq.~\eqref{eq:thermal} of the main text.

\emph{Several currents.}
For $m$ currents, choose an orthogonal $O$ such that $O\tilde\Omega O^{\mathsf{T}}=\bigoplus_{j=1}^s\mu_j\mathbb{J}\oplus0$, with $\mu_j>0$ and $\mathbb{J}=\bigl(\begin{smallmatrix}0&1\\-1&0\end{smallmatrix}\bigr)$. The currents $\bm X'=O\mathcal{B}^{-1/2}\bm J$ are orthonormal in the Kubo--Mori inner product. Applying Eq.~\eqref{eq:intrinsictwo} to each pair and Eq.~\eqref{eq:intrinsic} to the remaining directions, then using Eq.~\eqref{eq:lowerSM} with $W=\openone$, gives
\begin{equation}
  \operatorname{Tr}\tilde V\ge m-2s+2\sum_{j=1}^s\mu_j\coth\mu_j,\qquad
  \operatorname{Tr}\mathcal{Q}\ge m-2s+\sum_{j=1}^s\frac{4\mu_j}{1-e^{-2\mu_j}} .
  \label{eq:manyintrinsic}
\end{equation}
To examine equality in the first bound, we use Eq.~\eqref{eq:KM}, which gives $\langle i[G_0,X'_\alpha],X'_\beta\rangle_{\mathrm{KM}}=-i\operatorname{Tr}(\rho[X'_\alpha,X'_\beta])=2(O\tilde\Omega O^{\mathsf{T}})_{\alpha\beta}$. If $i[G_0,X'_\alpha]$ lies in the span of the $X'_\beta$ for every $\alpha$, these coefficients determine the evolution of all the currents. Each pair then rotates at frequency $2\mu_j$, and the remaining currents commute with $\rho$. By Eqs.~\eqref{eq:intrinsictwo} and \eqref{eq:intrinsic}, these are precisely the conditions for equality in every term of the sum. Thus the first bound is saturated if and only if the evolution generated by $G_0$ preserves the span of the currents. The second bound also requires equality in Eq.~\eqref{eq:lowerSM} for $W=\openone$.

\subsection{Nagaoka-type bound for two currents}

For two noncommuting currents, the mean commutator can vanish. Equation~\eqref{eq:priceSM} then gives only $\operatorname{Tr} N\ge0$ for $W=\openone_2$. To retain the full commutator, we take the antisymmetric part of Eq.~\eqref{eq:errors} before averaging over $\varrho$.
Let $Y_\alpha=\Delta_\alpha\sqrt\varrho$, so that $N_{\alpha\alpha}=\|Y_\alpha\|_2^{2}$ in terms of the Hilbert--Schmidt norm.
Since $(O_1\mathcal V)^\dagger(O_2\mathcal V)=(O_2\mathcal V)^\dagger(O_1\mathcal V)=\int x_1x_2\,M(d\bm x)$, we obtain
\begin{equation}
  Y_1^{\dagger}Y_2-Y_2^{\dagger}Y_1=-\sqrt\varrho\,[J_1,J_2]\sqrt\varrho ,
  \label{eq:gramidentity}
\end{equation}
and the triangle and H\"older inequalities for Schatten norms, $\|Y_1^{\dagger}Y_2\|_1\le\|Y_1\|_2\|Y_2\|_2$, together with $2xy\le x^{2}+y^{2}$, yield
\begin{equation}
  N_{11}+N_{22}\;\ge\;\bigl\|\sqrt\varrho\,[J_1,J_2]\sqrt\varrho\bigr\|_1\;\ge\;2|\Omega^{\varrho}_{12}| ,
  \label{eq:witnessSM}
\end{equation}
where the second inequality is $\|Z\|_1\ge|\operatorname{Tr} Z|$.
When $\varrho$ commutes with $K=-i[J_1,J_2]$, the trace norm is the mean of the modulus of the commutator,
\begin{equation}
  \bigl\|\sqrt\varrho\,[J_1,J_2]\sqrt\varrho\bigr\|_1=\operatorname{Tr}(\varrho|K|)\equiv\langle|K|\rangle_\varrho ,
  \label{eq:meanmod}
\end{equation}
whereas $|\langle K\rangle_\varrho|=2|\Omega^{\varrho}_{12}|$ is the modulus of its mean.
In that case, the two differ exactly when both positive and negative eigenvalues of $K$ have nonzero probability.
Equation~\eqref{eq:witnessSM} follows from the same trace-norm inequality as the Nagaoka bound~\cite{Nagaoka2005}. Here unbiasedness fixes the first-moment operators to be the two currents, a special case of the observable-approximation problem in Ref.~\cite{ChenWangYuan2024}.

For two currents on $b$ collisions in the state $\varrho_b=\varrho^{\otimes b}$, let $K_b=-i[J_1^{(b)},J_2^{(b)}]$ and let $W\succeq0$ be a real $2\times2$ weight.
Then $\sqrt W\bm x$ is the outcome of an unbiased joint measurement of the block currents $\sum_\beta(\sqrt W)_{\alpha\beta}J_\beta^{(b)}$, whose commutator is $\sqrt{\det W}\,[J_1^{(b)},J_2^{(b)}]$ and whose noise has the trace $\operatorname{Tr}(WN)$.
Equation~\eqref{eq:witnessSM} therefore gives
\begin{equation}
  \operatorname{Tr}(WN)\;\ge\;\sqrt{\det W}\;\bigl\|\sqrt{\varrho_b}\,K_b\sqrt{\varrho_b}\bigr\|_1\;\ge\;\sqrt{\det W}\;|\langle K_b\rangle| ,
  \label{eq:witnessW}
\end{equation}
whose last member is $b\,\|\sqrt W\Omega^{\varrho}\sqrt W\|_1$, the bound of Eq.~\eqref{eq:priceSM}.

To compare the two bounds in Eq.~\eqref{eq:witnessW} for $W\succ0$, consider two noncommuting currents on finite-dimensional carriers in a full-rank state $\varrho$.
Both $K=-i[J_1,J_2]$ and $K_b=\sum_kK^{(k)}$ are Hermitian and traceless. Since the normalized partial trace of $K_b$ over all pairs but one is $K\ne0$, $K_b$ is also nonzero.
Therefore $K_b$ has eigenvalues of both signs, and by Sylvester's law of inertia so has $\sqrt{\varrho_b}K_b\sqrt{\varrho_b}$, because $\sqrt{\varrho_b}$ is invertible.
A Hermitian matrix with eigenvalues of both signs has a trace norm strictly larger than the modulus of its trace, so that
\begin{equation}
  \bigl\|\sqrt{\varrho_b}\,K_b\sqrt{\varrho_b}\bigr\|_1\;>\;|\langle K_b\rangle|=2b\,|\Omega^{\varrho}_{12}| ,
  \label{eq:strict}
\end{equation}
and for every real $2\times2$ weight $W\succ0$, every unbiased joint measurement of the two currents on $b$ collisions has $\operatorname{Tr}(WN)/b>\|\sqrt W\Omega^{\varrho}\sqrt W\|_1$.
For a rank-one weight, random switching in the eigenbasis of $W$ makes the cost arbitrarily small at fixed $b$ as the probability of measuring the weighted current tends to one. Zero noise in that direction would force the two currents to commute by Eq.~\eqref{eq:gramidentity} and full rank.

\section{Attainability of the precision limits}
\label{sec:attain}

Consider a block of $b$ collisions with input $\varrho^{\otimes b}$, where $\varrho$ is an arbitrary state of a pair of finite-dimensional carriers.
For each weight $W\succeq0$, we show how to approach the bound on $\operatorname{Tr}(WN)/b$ in Eq.~\eqref{eq:priceSM} as $b\to\infty$. Measuring one current can disturb a second current that does not commute with it. For Gaussian meters, we seek to compensate for this disturbance so that the first-moment operators equal the block currents exactly at every $b$. Both the finite resolution of the meters and their back-action contribute to the added noise.

\subsection{Gaussian meters and their back-action}
\label{sec:gaussmeters}

For a Hermitian operator $G$ and a noise variance $s>0$, the Gaussian meter is the instrument with Kraus operators~\cite{CavesMilburn1987,JacobsSteck2006,Clerk2010}
\begin{equation}
  \Gamma_z=(2\pi s)^{-1/4}\exp\Bigl[-\frac{(z-G)^{2}}{4s}\Bigr],\qquad z\in\mathbb R .
  \label{eq:kraus}
\end{equation}
It can be realized by coupling $G$ to the momentum of a pointer prepared in a pure Gaussian state with position variance $s$ and reading the pointer position.
In the eigenbasis of $G$, with eigenvalues $g_i$, direct integration shows that the meter is unbiased and adds variance $s$,
\begin{equation}
  \int\Gamma_z^{2}\,dz=\openone,\qquad\int z\,\Gamma_z^{2}\,dz=G,\qquad\int z^{2}\,\Gamma_z^{2}\,dz=G^{2}+s .
  \label{eq:gaussmoments}
\end{equation}

Completing the square gives
\begin{equation}
  (\Gamma_z)_{ii}(\Gamma_z)_{jj}
  =(2\pi s)^{-1/2}\,e^{-[z-(g_i+g_j)/2]^2/(2s)}\,e^{-(g_i-g_j)^2/(8s)} .
  \label{eq:gaussInt}
\end{equation}
Thus the back-action on a subsequently measured observable $\mathcal O$ is
\begin{equation}
  \mathcal{D}_{G,s}(\mathcal O)\equiv\int\Gamma_z\mathcal O\,\Gamma_z\,dz,\qquad
  [\mathcal{D}_{G,s}(\mathcal O)]_{ij}=e^{-(g_i-g_j)^{2}/(8s)}\,\mathcal O_{ij} .
  \label{eq:dephasing}
\end{equation}
To compensate for this dephasing, measure $\check{\mathcal O}=\mathcal{D}_{G,s}^{-1}(\mathcal O)$ on the state left by the Gaussian meter. This Hermitian observable has matrix elements
\begin{equation}
  \check{\mathcal O}_{ij}=e^{+(g_i-g_j)^{2}/(8s)}\,\mathcal O_{ij} .
  \label{eq:correction}
\end{equation}
The two exponential factors cancel, restoring the first moment in every input state,
\begin{equation}
  \mathcal{D}_{G,s}(\check{\mathcal O})=\mathcal O .
  \label{eq:restore}
\end{equation}
Using the Gaussian mean $(g_i+g_j)/2$ in Eq.~\eqref{eq:gaussInt}, we obtain the operator whose expectation gives the mixed moment of the two readings,
\begin{equation}
  \int z\,\Gamma_z\,\mathcal{D}_{G,s}^{-1}(\mathcal O)\,\Gamma_z\,dz=\frac12\bigl\{G,\mathcal O\bigr\} .
  \label{eq:mixed}
\end{equation}

For $G=\sum_k G_k^{(k)}$ and $\mathcal O=\sum_k\mathcal O_k^{(k)}$, the correction acts term by term. In a product eigenbasis of the $G_k$, each local operator connects states differing on at most one pair, so
\begin{equation}
  \mathcal{D}_{G,s}^{\pm1}(\mathcal O)=\sum_k\bigl[\mathcal{D}_{G_k,s}^{\pm1}(\mathcal O_k)\bigr]^{(k)} .
  \label{eq:sums}
\end{equation}
To evaluate the added variance in the second reading, we apply Eq.~\eqref{eq:dephasing} to $\check{\mathcal O}^2$,
\begin{equation}
  \begin{aligned}
  \bigl[\mathcal{D}_{G,s}(\check{\mathcal O}^{2})-\mathcal O^{2}\bigr]_{ij}
  &=\sum_k\mathcal O_{ik}\mathcal O_{kj}\Bigl[e^{[(g_i-g_k)^{2}+(g_k-g_j)^{2}-(g_i-g_j)^{2}]/(8s)}-1\Bigr]\\
  &=\sum_k\mathcal O_{ik}\mathcal O_{kj}\Bigl[e^{-(g_i-g_k)(g_k-g_j)/(4s)}-1\Bigr].
  \end{aligned}
  \label{eq:sqdeviation}
\end{equation}
The nested commutators have matrix elements
\begin{equation}
  \operatorname{ad}_G\mathcal O=[G,\mathcal O],\qquad (\operatorname{ad}_G^n\mathcal O)_{ik}=(g_i-g_k)^n\mathcal O_{ik}.
  \label{eq:ad}
\end{equation}
Expanding the last exponential in Eq.~\eqref{eq:sqdeviation} and summing over $k$ therefore gives
\begin{equation}
  \mathcal{D}_{G,s}(\check{\mathcal O}^2)-\mathcal O^2
  =\sum_{n\ge1}\frac{(i^n\operatorname{ad}_G^n\mathcal O)^2}{n!\,(4s)^n}.
  \label{eq:secondmoment}
\end{equation}
Each term is positive semidefinite because $i^n\operatorname{ad}_G^n\mathcal O$ is Hermitian. In this notation $\mathcal{D}_{G,s}^{\pm1}=e^{\mp\operatorname{ad}_G^2/(8s)}$.

The Gaussian characteristic function gives an equivalent description of the back-action in terms of random kicks,
\begin{equation}
  \mathcal{D}_{G,s}(\mathcal O)=\mathbb{E}_t\bigl[e^{itG}\mathcal Oe^{-itG}\bigr],\qquad t\sim\mathcal N\Bigl(0,\frac1{4s}\Bigr) .
  \label{eq:randomkick}
\end{equation}
For block sums, this average uses the same $t$ on every pair.

Let $G_1$ and $G_2$ be Hermitian operators of one pair. Measure $G_1$ with a Gaussian meter of noise variance $s$ and outcome $x_1$, and then measure projectively the corrected observable $\check G_2=\mathcal{D}_{G_1,s}^{-1}(G_2)$, with outcome $x_2$. Equations~\eqref{eq:gaussmoments} and~\eqref{eq:restore} give $G_1$ and $G_2$ as the first-moment operators for every $s>0$, so the measurement is unbiased. The mixed moment is $\mathbb{E}[x_1x_2]=\operatorname{Tr}(\varrho\,\tfrac12\{G_1,G_2\})=\operatorname{Re}\operatorname{Tr}(\varrho G_1G_2)$ by Eq.~\eqref{eq:mixed}, so that the added noise is diagonal. With $K=-i[G_1,G_2]$, Eq.~\eqref{eq:secondmoment} gives
\begin{equation}
  N_{11}=s,\qquad N_{22}=\frac{\langle K^2\rangle}{4s}
  +\sum_{n\ge2}\frac{\langle(i^n\operatorname{ad}_{G_1}^n G_2)^2\rangle}{n!\,(4s)^n}.
  \label{eq:twostep}
\end{equation}
Reducing $s$ improves the precision of the first reading at the cost of stronger back-action on $G_2$.

\subsection{Rate of convergence for two currents}
\label{sec:twocurrents}

\begin{figure}[t]
\includegraphics[width=0.9\textwidth]{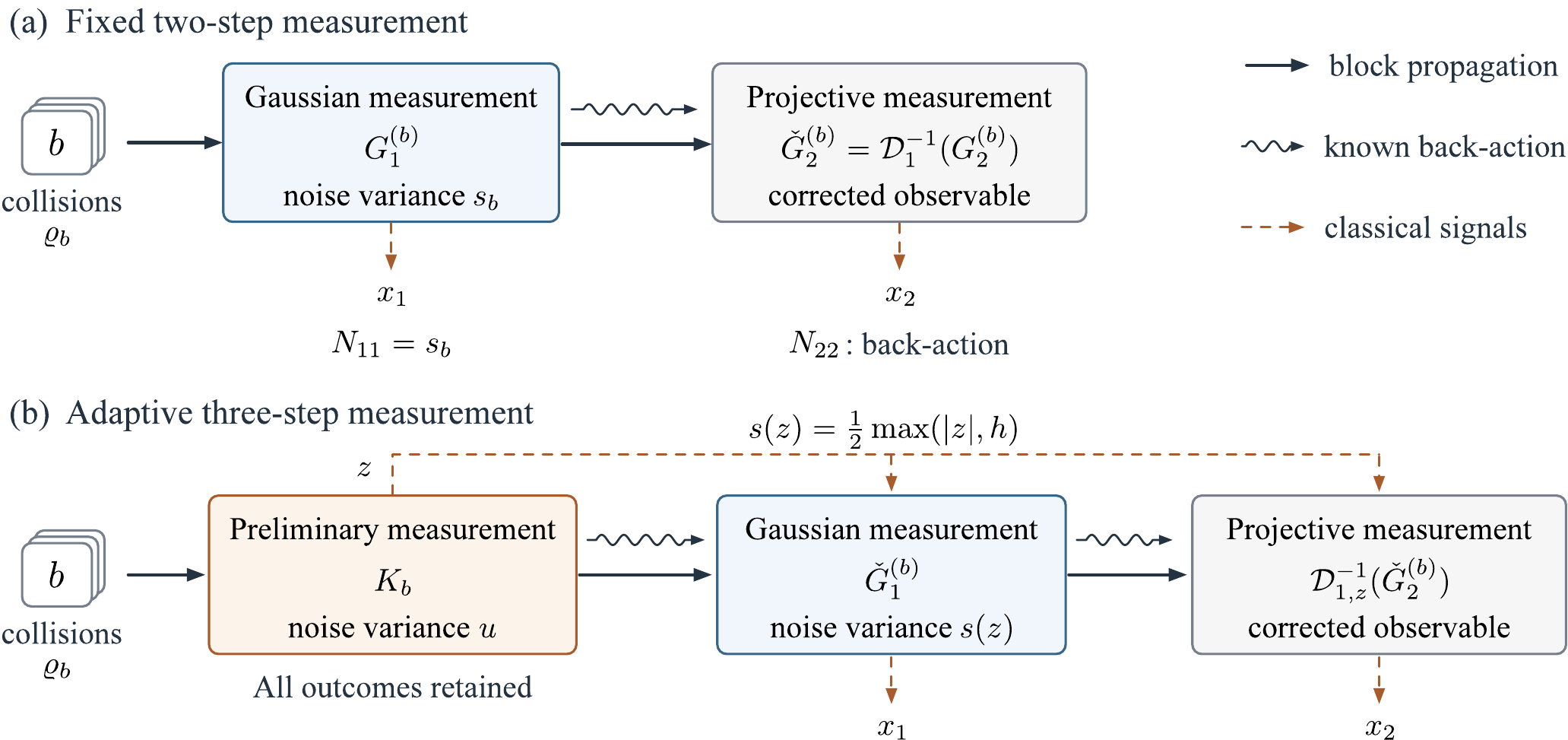}
\caption{Joint measurements with back-action correction. (a)~The first meter has a fixed noise variance $s_b$. Correcting for its back-action ensures that $\langle x_2\rangle=\langle G_2^{(b)}\rangle$ in every input state. (b)~For a nonzero eigenvalue $\mu$ of $K_b=-i[G_1^{(b)},G_2^{(b)}]$, the leading noise $s+\mu^2/(4s)$ is minimized at $s=|\mu|/2$. A preliminary measurement of $K_b$ with noise variance $u$ gives a reading $z$ that sets $s(z)=\max(|z|,h)/2$. The cutoff $h>0$ keeps the correction finite near $z=0$. Both subsequent observables are corrected for the back-action of the preliminary measurement.}
\label{fig:attain}
\end{figure}

Two block currents can now be measured jointly, one after the other, as sketched in Fig.~\ref{fig:attain}(a). Take $G_1,G_2$ to be centered in $\varrho$, and write $K_b=\sum_k K^{(k)}$ and $\Omega_{12}=\langle K\rangle_\varrho/2$. A Gaussian measurement of $G_1^{(b)}$ with noise variance $s_b$ is followed by a projective measurement of the corrected observable $\check G_2^{(b)}$ defined by
\begin{equation}
  \mathcal{D}_1(\check G_2^{(b)})=G_2^{(b)},\qquad
  \check G_2^{(b)}=\mathcal{D}_1^{-1}(G_2^{(b)}),\qquad
  \mathcal{D}_1=\mathcal{D}_{G_1^{(b)},s_b} .
  \label{eq:calibration}
\end{equation}
By Eq.~\eqref{eq:sums}, $\check G_2^{(b)}$ is again a sum over collisions. Equation~\eqref{eq:twostep} applies with $G_\alpha\to G_\alpha^{(b)}$ and $s\to s_b$.

In the state $\varrho_b$, $\langle K_b^{2}\rangle=b^{2}\langle K\rangle^{2}+b\operatorname{Var}(K)=4b^{2}\Omega_{12}^{2}+O(b)$.
To make $s_b$ and $\langle K_b^2\rangle/(4s_b)$ of the same order when $\Omega_{12}\ne0$, we take $s_b=bs$ with $s>0$ fixed.
For $n\ge2$, $i^{n}\operatorname{ad}_{G_1^{(b)}}^{n}G_2^{(b)}$ is a sum over collisions of operators of norm at most $(2\|G_1\|)^{n}\|G_2\|$, so that its second moment is at most $b^{2}(2\|G_1\|)^{2n}\|G_2\|^{2}$. Summing these estimates with the weights $1/[n!(4s_b)^n]$ from Eq.~\eqref{eq:twostep} bounds the remainder in $N_{22}$ by $O(b^{2}/s_b^{2})$.
It follows that
\begin{equation}
  \frac{N}{b}=\begin{pmatrix}s&0\\0&\Omega_{12}^{2}/s\end{pmatrix}+O(b^{-1}),
  \label{eq:twosteplimit}
\end{equation}
and for $\Omega_{12}\neq0$, the choice $s=|\Omega_{12}|$ minimizes $s+\Omega_{12}^{2}/s$ and gives $N/b\to|\Omega_{12}|\,\openone$.
Thus $\operatorname{Tr} N/b$ approaches the mean-commutator bound $2|\Omega_{12}|$ of Eq.~\eqref{eq:priceSM} with an excess of $O(b^{-1})$.
For the rotating pair at the reference state $\rho$, take $G_\alpha=X_\alpha$. The mean commutator entering Eq.~\eqref{eq:twosteplimit} is then $\tilde{\Omega}_{12}$, and Eq.~\eqref{eq:JpmSM} gives $\tilde{V}=(\nu/2)\coth(\nu/2)\,\openone$ and $|\tilde{\Omega}_{12}|=\nu/2$.
Hence $\mathcal{Q}\to\nu\,\openone/(1-e^{-\nu})$ as $b\to\infty$. The two limiting TUR ratios are equal, and their mean attains the bound in Eq.~\eqref{eq:twoLevel} with $\kappa=\nu$. Random switching with equal probabilities gives $\mathcal{Q}=2\tilde{V}=\nu\coth(\nu/2)\,\openone$, larger by a factor $1+e^{-\nu}$.

\emph{Uniform bound for a known state.}
When the mean commutator vanishes, the term proportional to $1/s_b$ in Eq.~\eqref{eq:twostep} comes entirely from the fluctuations of $K_b$, since $\langle K_b^2\rangle=b\langle K^2\rangle$. Choosing $s_b$ of order $\sqrt b$ then gives $s_b+b\langle K^2\rangle/(4s_b)=O(\sqrt b)$.
At this scale, a nonzero mean of $-i[G_1,K]$ can make the $n=2$ term in Eq.~\eqref{eq:twostep} grow linearly with $b$. Since rotations preserve $K$ and this mean is linear in the first measurement direction, we can rotate $(G_1,G_2)$ to make it vanish. Rotating the outcomes back preserves unbiasedness and $\operatorname{Tr} N$.
By independence, the $n=2$ term is then $O(b/s_b^2)$. The terms with $n\ge3$ sum to $O(b^2/s_b^3)$ by the norm estimate above. To cover both regimes, let $k=\langle K\rangle$ and choose $2s_b=\max\{\sqrt b,b|k|\}$. Using $s_b\ge\sqrt b/2$ and $0\le 2s_b-b|k|\le\sqrt b$ gives, uniformly over states and such rotations,
\begin{equation}
    \frac{\operatorname{Tr} N}{b}-|k|=\frac{(2s_b-b|k|)^2}{4bs_b}+O(s_b^{-1})=O(s_b^{-1}).
    \label{eq:zeromeanupper}
\end{equation}

The excess is $O(b^{-1/2})$ uniformly over states and $O(b^{-1})$ for fixed $k\ne0$. To see whether the $b^{-1/2}$ rate can be improved, consider $k=0$, $K\ne0$ and full-rank $\varrho$. Write $H=\sqrt\varrho K\sqrt\varrho$, choose a Hermitian unitary $F$ with $FH=|H|$, and set $R_t=e^{itF}$. Since $\operatorname{Tr} H=0$, $|\operatorname{Tr}(R_t H)|=\sin t\,\|H\|_1$ and $|\operatorname{Tr}(R_t\varrho)|\ge\cos t$ for $0<t<\pi/2$. Testing the trace norm in Eq.~\eqref{eq:witnessW} with $R_t^{\otimes b}$ at $W=\openone$ gives
\begin{equation}
  \operatorname{Tr} N\ge\bigl|\operatorname{Tr}(R_t^{\otimes b}\sqrt{\varrho_b}K_b\sqrt{\varrho_b})\bigr|
  =b\,|\operatorname{Tr}(R_t H)|\,|\operatorname{Tr}(R_t\varrho)|^{b-1}\ge b\sin t\,\cos^{b-1}t\,\|H\|_1 .
  \label{eq:zeromeanlower}
\end{equation}
For $b\ge2$, $\sin t=1/\sqrt b$ gives $\operatorname{Tr} N\ge\sqrt{b/e}\,\|H\|_1$. Since $H\ne0$, the infimum of $\operatorname{Tr} N/b$ is of order $b^{-1/2}$.

\subsection{Attainability for several currents and arbitrary weights}
\label{sec:several}

To measure several currents in sequence, we correct each observable for the back-action of all preceding meters.
For a given weight $W$, we must choose which linear combinations of the currents to measure, in what order, and with what meter variances.

\begin{theorem}[Attainability for arbitrary weights]\label{thm:attain}
Let $G_1,\dots,G_m$ be centered Hermitian operators of one pair and $\varrho$ a state of the pair, with $Z^{G}_{\alpha\beta}=\operatorname{Tr}(\varrho\,G_\alpha G_\beta)=V^{G}_{\alpha\beta}+i\Omega^{G}_{\alpha\beta}$.
For every real $W\succeq0$,
\begin{equation}
  \lim_{b\to\infty}\,\inf\,\frac1b\operatorname{Tr}\bigl[W\operatorname{Cov}(\bm x)\bigr]=h_W(Z^{G})\equiv\operatorname{Tr}\bigl(W\,V^{G}\bigr)+\bigl\|\sqrt W\,\Omega^{G}\sqrt W\bigr\|_1 ,
  \label{eq:hW}
\end{equation}
where the infimum runs over all unbiased joint measurements of the block sums $G_\alpha^{(b)}$, with the covariance taken in $\varrho_b$.
For each fixed $\varrho$ and $W$, we can approach this limit with a sequence of measurements whose first-moment operators are exactly $G_\alpha^{(b)}$ for every $b$. In finite dimensions, for full-rank $\varrho$ and $W\succ0$, the infimum in Eq.~\eqref{eq:hW} at finite $b$ equals $h_W(Z^G)$ if and only if the $G_\alpha$ commute pairwise.
\end{theorem}

We apply the theorem to the centered currents and to their normalized combinations.

(i) For $G_\alpha=\delta J_\alpha=J_\alpha-\operatorname{Tr}(\varrho J_\alpha)$, adding the constants $b\operatorname{Tr}(\varrho J_\alpha)$ to the outcomes gives unbiased joint measurements of the currents with $\operatorname{Tr}(WN)/b\to\|\sqrt W\Omega^{\varrho}\sqrt W\|_1$. Thus the bound on the added noise per collision in Eq.~\eqref{eq:priceSM} is attained as $b\to\infty$ in every state $\varrho$.

(ii) At the reference, take $G_\alpha=X_\alpha=\sum_\beta(\mathcal{B}^{-1/2})_{\alpha\beta}J_\beta$. If $\bm x'$ is the outcome of an unbiased joint measurement of the $X_\alpha^{(b)}$, then $\bm x=\mathcal{B}^{1/2}\bm x'$ is unbiased for the block currents. Here $\operatorname{Tr}(W\mathcal{Q})=\tfrac1b\operatorname{Tr}[W\operatorname{Cov}(\bm x')]$, $V^{X}=\tilde{V}$, and $\Omega^{X}=\tilde{\Omega}$. Hence the bound in Eq.~\eqref{eq:lowerSM} is attained in the limit,
\begin{equation}
  \lim_{b\to\infty}\ \inf_{\mathcal M_b}\operatorname{Tr}(W\mathcal{Q})=\operatorname{Tr}(W\tilde{V})+\bigl\|\sqrt W\tilde{\Omega}\sqrt W\bigr\|_1 .
  \label{eq:attainSM}
\end{equation}
For general $\varrho$, applying (i) to the normalized currents $\mathcal{B}^{-1/2}\bm J$ gives the same limit with $\mathcal{Q}^\varrho$, $\tilde V^\varrho$ and $\tilde\Omega^\varrho$.

\begin{proof}[Proof of Theorem~\ref{thm:attain}]
\emph{Lower bound.}
This is Eq.~\eqref{eq:Sbound} with $S=\sqrt W$, applied to the operators $G_\alpha^{(b)}$.

\emph{Canonical form.}
First suppose $W\succ0$.
Write $\mathbb{J}=\bigl(\begin{smallmatrix}0&1\\-1&0\end{smallmatrix}\bigr)$ for the standard symplectic matrix.
Since $\sqrt W\Omega^{G}\sqrt W$ is real and antisymmetric, an orthogonal matrix $O_W$ brings it to the canonical form
\begin{equation}
  O_W\sqrt W\,\Omega^{G}\sqrt W\,O_W^{\mathsf{T}}
  =\begin{pmatrix}
    0 & \mu_1 & & & & \\
    -\mu_1 & 0 & & & & \\
    & & \ddots & & & \\
    & & & 0 & \mu_r & \\
    & & & -\mu_r & 0 & \\
    & & & & & \mbox{\Large 0}
  \end{pmatrix}
  =\bigoplus_{j}\mu_j\,\mathbb{J}\oplus0,
  \qquad \mu_j>0,
  \label{eq:canonical}
\end{equation}
where the empty entries vanish and the last entry stands for the zero matrix on the remaining directions.
Pass to the operators $G'_\alpha=\sum_\beta(O_W\sqrt W)_{\alpha\beta}G_\beta$.
Let $\bm x'$ be the outcome of an unbiased joint measurement of the $G_\alpha'^{(b)}$. Then $\bm x=(O_W\sqrt W)^{-1}\bm x'$ has first-moment operators $G_\alpha^{(b)}$ and satisfies $\operatorname{Tr}[W\operatorname{Cov}(\bm x)]=\operatorname{Tr}\operatorname{Cov}(\bm x')$.
Renaming $G'\to G$, we may therefore assume $W=\openone$ and $\Omega^{G}=\bigoplus_{j}\mu_j\mathbb{J}\oplus0$, with
\begin{equation}
  h_{\openone}(Z^{G})=\operatorname{Tr} V^{G}+2\sum_j\mu_j .
\end{equation}
\emph{Equality at finite block size.}
Pairwise commuting observables admit a joint projective measurement with $N=0$. Otherwise, fix $b$ and suppose $\varrho$ has full rank. For each $\mu_j>0$, Eqs.~\eqref{eq:witnessW} and \eqref{eq:strict} applied to the corresponding pair give $\inf(N_{2j-1,2j-1}+N_{2j,2j})>2b\mu_j$, since the lower bound is independent of the measurement. If $\Omega^G=0$, at least one transformed pair fails to commute because the change of variables is invertible. The same inequalities then give a strictly positive lower bound for that pair. All remaining diagonal entries are nonnegative, so in either case $\inf\operatorname{Tr} N>2b\sum_j\mu_j$.

It remains to construct unbiased joint measurements of the $G_\alpha^{(b)}$ whose noise satisfies $\frac1b\operatorname{Tr} N\to\|\Omega^{G}\|_1=2\sum_j\mu_j$.

\emph{Construction.}
Read the operators in the order $\alpha=1,\dots,m$. Each observable is measured with a Gaussian meter, after correction for all earlier measurements. Set $s_*=b^{2/3}$. Use noise variance $s_{2j-1}=\max\{b\mu_j,s_*\}$ for the first member of each canonical pair and $s_\alpha=s_*$ for every other observable.
The $\alpha$th meter measures the block sum $\check G_\alpha^{(b)}=\sum_{k=1}^{b}\openone^{\otimes(k-1)}\otimes \check G_\alpha\otimes\openone^{\otimes(b-k)}$, where the corrected single-collision operators $\check G_\alpha$ are defined recursively by
\begin{equation}
  \mathcal K_\alpha(\check G_\alpha)=G_\alpha,\qquad \mathcal K_\alpha=\mathcal{D}_1\circ\mathcal{D}_2\circ\dots\circ\mathcal{D}_{\alpha-1},
  \label{eq:chained}
\end{equation}
with $\mathcal K_1=1$ and $\mathcal{D}_\gamma=\mathcal{D}_{\check G_\gamma,s_\gamma}$.
By Eq.~\eqref{eq:sums}, pulling the $\alpha$th pointer back through meters $\alpha-1,\dots,1$ gives the first-moment operator $\sum_k(\mathcal K_\alpha \check G_\alpha)^{(k)}=G_\alpha^{(b)}$.
Its mean in $\varrho_b$ vanishes because $G_\alpha$ is centered.
Since $s_\gamma\ge s_*$, induction in Eq.~\eqref{eq:chained} gives uniformly bounded $\check G_\alpha$ for large $b$ and
\begin{equation}
  \|\check G_\alpha-G_\alpha\|=O(s_*^{-1}),\qquad\|\mathcal K_\alpha^{\pm1}-1\|=O(s_*^{-1}).
  \label{eq:Zclose}
\end{equation}

\emph{Second moments.}
For $W=\openone$ we need only the diagonal entries of $N$. Let $\mathcal T$ be the Heisenberg channel of the first $\alpha-1$ meters on the block and write $Y=\check G_\alpha^{(b)}=\sum_kY_k$, where $Y_k$ acts on pair $k$. Since $\mathcal T(Y)=G_\alpha^{(b)}$, Eq.~\eqref{eq:gaussmoments} gives
\begin{equation}
  N_{\alpha\alpha}-s_\alpha=\bigl\langle\mathcal T(Y^2)-\mathcal T(Y)^2\bigr\rangle
  =\sum_{k,l}\bigl\langle\mathcal T(Y_kY_l)-\mathcal T(Y_k)\mathcal T(Y_l)\bigr\rangle .
\end{equation}
By Eq.~\eqref{eq:randomkick}, the channel of each preceding meter is an average over rotations $e^{it_\gamma A_\gamma}=(e^{it_\gamma\check G_\gamma})^{\otimes b}$ with $A_\gamma=\check G_\gamma^{(b)}$. Each summand thus involves at most two pairs, on which $\|\operatorname{ad}_{A_\gamma}\|\le4\|\check G_\gamma\|$. By Eq.~\eqref{eq:Zclose}, expanding $e^{-\operatorname{ad}_{A_\gamma}^2/(8s_\gamma)}$ to first order in $1/s_\gamma$ leaves a uniform remainder $O(s_*^{-2})$ per summand. Of the terms in $[A_\gamma,[A_\gamma,Y_kY_l]]$, only $2[A_\gamma,Y_k][A_\gamma,Y_l]$ survives the subtraction. The $O(s_*^{-1})$ corrections to the operators change this first-order term by $O(s_*^{-2})$ per summand. Summing gives
\begin{equation}
  N_{\alpha\alpha}-s_\alpha=\sum_{\gamma<\alpha}\frac{\bigl\langle\bigl(i[G_\gamma^{(b)},G_\alpha^{(b)}]\bigr)^2\bigr\rangle}{4s_\gamma}+O(b^2/s_*^2).
\end{equation}
By independence the numerator is $4b^2(\Omega^G_{\gamma\alpha})^2+O(b)$, so
\begin{equation}
  N_{\alpha\alpha}=s_\alpha+b^{2}\sum_{\gamma<\alpha}\frac{(\Omega^{G}_{\gamma\alpha})^{2}}{s_\gamma}+O(b/s_*+b^{2}/s_*^2).
  \label{eq:Ndiag}
\end{equation}
The choice $s_*=b^{2/3}$ balances the minimum meter variance $s_*$ against the $b^2/s_*^2$ term in the remainder.
In canonical form $\Omega^{G}_{\gamma\alpha}$ with $\gamma<\alpha$ is nonzero only for $\gamma=2j-1$, $\alpha=2j$.
Writing $t_j=s_{2j-1}/b=\max\{\mu_j,b^{-1/3}\}$, the first meter's noise and its back-action on the second contribute $t_j+\mu_j^2/t_j=2\mu_j+(t_j-\mu_j)^2/t_j$ per collision. The excess is at most $b^{-1/3}$, as is $s_*/b$ for each remaining meter. Summing Eq.~\eqref{eq:Ndiag} gives
\begin{equation}
  \frac1b\operatorname{Tr} N=2\sum_j\mu_j+O(b^{-1/3})
  \;\longrightarrow\;2\sum_j\mu_j=\|\Omega^{G}\|_1 .
  \label{eq:approach}
\end{equation}
Hence $\tfrac1b\operatorname{Tr}\operatorname{Cov}(\bm x)\to\operatorname{Tr} V^{G}+2\sum_j\mu_j$.

For singular $W\ne0$, choose an orthonormal basis in which $W=W_+\oplus0$ with $W_+\succ0$.
Only the first block contributes to the weighted cost and to $h_W(Z^G)$.
Apply the construction to this block, then measure the remaining observables with the corrections of Eq.~\eqref{eq:chained}.
This preserves the earlier outcome distribution and ensures unbiasedness in every direction. The case $W=0$ is immediate.
\end{proof}

\emph{Attainable noise matrices.}
Fix a state $\varrho$ in finite dimensions. By Eq.~\eqref{eq:priceSM}, any limiting noise matrix $R=\lim_{b\to\infty}N/b$ must satisfy $R-i\Omega^\varrho\succeq0$. To establish sufficiency, we first determine the limiting noise matrix of measurements that asymptotically minimize $\operatorname{Tr}(WN)/b$.
For $W\succ0$, set $C_b=\sqrt W N\sqrt W/b$ and $H=i\sqrt W\Omega^\varrho\sqrt W$. Equation~\eqref{eq:priceSM} and its complex conjugate give $C_b\succeq\pm H$. In an eigenbasis of $H$ with eigenvalues $h_j$, $(C_b)_{jj}\ge|h_j|$. Theorem~\ref{thm:attain} gives measurements with $\operatorname{Tr} C_b\to\operatorname{Tr}|H|$, so $(C_b)_{jj}\to|h_j|$ for every $j$. For each $j$, one of $C_b\pm H$ then has a vanishing $jj$ entry in the limit. Its nonnegative $2\times2$ principal minors and bounded diagonal imply $(C_b)_{jk}\to0$ for $k\ne j$. Thus any asymptotically optimal sequence satisfies
\begin{equation}
  N/b\longrightarrow R_W=W^{-1/2}|H|W^{-1/2}.
  \label{eq:optimalnoise}
\end{equation}
Given $R-i\Omega^\varrho\succeq0$, take $W$ equal to the inverse of $R$ on its range and the identity on its kernel. Then $\sqrt W R\sqrt W$ is the projector $\Pi$ onto that range and $\Pi\succeq\pm H$. Thus $H$ vanishes on $\ker\Pi$ and $|H|\preceq\Pi$, giving $R_W\preceq R$. Adding independent zero-mean noise of covariance $b(R-R_W)$ to the outcomes attains $R$ in the limit. For a real symmetric matrix $R$, unbiased measurements with $N/b\to R$ as $b\to\infty$ exist if and only if $R-i\Omega^\varrho\succeq0$.

\emph{Unknown input state.}
The choice of basis in Eq.~\eqref{eq:canonical} and the meter variances depend on the input state through the mean commutators.
We estimate these commutators on part of the block to choose the measurement on the remaining pairs.
On each of the first $n=\lfloor b^{2/3}\rfloor$ pairs, independently select one observable from $\{J_\alpha\}_{\alpha=1}^m\cup\{[J_\alpha,J_\beta]/(2i)\}_{\alpha<\beta}$ with fixed positive probabilities and measure it. Divide the reading by its selection probability and record zero for all other observables. Keep the sum of the current readings and use the sample means of the commutator readings to estimate $\Omega^\varrho$ by an antisymmetric matrix $\widehat\Omega$. The readings are bounded, so the first $n$ pairs contribute $O(n)$ to $\operatorname{Tr}(WN)$ and $\mathbb{E}\|\widehat\Omega-\Omega^\varrho\|_2^2=O(1/n)$ uniformly.

On the remaining $\ell=b-n$ pairs, if any, use $\widehat\Omega$ to choose the orthogonal transformation and meter variances in the construction above. The currents need not be centered, since scalar shifts change only the readings and leave the meter channels unchanged. By Eq.~\eqref{eq:chained}, the second stage has first-moment operators $J_\alpha^{(\ell)}$ in every branch. Adding the two current records therefore gives an unbiased joint measurement of the block currents $J_\alpha^{(b)}$. On product inputs the conditional means of the second record are constant, so the noise costs add after averaging.

For singular $W$, we still sample all currents in the first stage and measure the zero-weight directions last in the second. We can then restrict the matrices in the following cost estimate to the range of $W$.
Choose $O$ orthogonal so that $\widehat A=O\sqrt W\widehat\Omega\sqrt W O^{\mathsf{T}}$ has the form~\eqref{eq:canonical}, and set $A=O\sqrt W\Omega^\varrho\sqrt W O^{\mathsf{T}}$ and $d=\|A-\widehat A\|_2$. With $\tau_i=s_i/\ell\ge\ell^{-1/3}$, Eq.~\eqref{eq:Ndiag} gives the conditional weighted noise per remaining pair as
\begin{equation}
  \sum_i \tau_i+\sum_{i<j}\frac{A_{ij}^2}{\tau_i}+O(\ell^{-1/3}).
  \label{eq:estimatedcost}
\end{equation}
The norm bounds used in Eq.~\eqref{eq:Ndiag} are uniform in $O$ and $\varrho$. As $|\widehat A_{ij}|\le \tau_i$ for $i<j$, replacing $A$ by $\widehat A$ changes the second term by at most $2\sum_{i<j}|A_{ij}-\widehat A_{ij}|+\ell^{1/3}d^2$. After this substitution, Eq.~\eqref{eq:approach} gives $\|\widehat A\|_1+O(\ell^{-1/3})$ for the two sums combined. The trace norm $\|\widehat A\|_1$ differs from $\|A\|_1$ by at most $\|A-\widehat A\|_1\le\sqrt m\,d$. Averaging with $\mathbb{E} d^2=O(1/n)$ and including the first $n$ pairs gives an excess per collision of $O(n/b+\ell^{-1/3}+n^{-1/2}+\ell^{1/3}/n)$.
For fixed currents in finite dimensions and $W\succeq0$, this protocol requires no prior knowledge of $\varrho$ and gives
\begin{equation}
  \sup_{\varrho}\left[\frac1b\operatorname{Tr}(WN)-\bigl\|\sqrt W\Omega^\varrho\sqrt W\bigr\|_1\right]=O(b^{-1/3}).
  \label{eq:unknownstate}
\end{equation}

\emph{Optimal rates for two currents.}
For two fixed noncommuting currents $A=J_1$ and $B=J_2$ in finite dimensions, let $K=-i[A,B]$ and write $e_b(M,\varrho)=\operatorname{Tr} N/b-|\operatorname{Tr}(\varrho K)|$ for the excess noise per collision at equal weights. Equation~\eqref{eq:zeromeanupper} gives a uniform $O(b^{-1/2})$ bound when the measurement can depend on the input state. The matching lower bound follows from Eq.~\eqref{eq:zeromeanlower} at the maximally mixed state.

To test whether a state-independent measurement can improve on the uniform $O(b^{-1/3})$ rate in Eq.~\eqref{eq:unknownstate}, take $\varrho_0\propto e^{\beta A}$ with $\beta>0$ and $\varrho_t=e^{-itB}\varrho_0 e^{itB}$. Let $m(t)=\operatorname{Tr}(\varrho_t A)$. In a common eigenbasis of $A$ and $\varrho_0$ with eigenvalues $a_i$ and $p_i$, respectively,
\begin{equation}
  m(t)=m(0)-\tfrac12\kappa t^2+O(t^3),\qquad
  m'(t)=\operatorname{Tr}(\varrho_t K),\qquad
  \kappa=\operatorname{Tr}(\varrho_0[B,[B,A]])=\sum_{ij}(p_i-p_j)(a_i-a_j)|B_{ij}|^2>0,
\end{equation}
since $p_i$ increases with $a_i$ and $[A,B]\ne0$.

The shift $b|m(t)-m(0)|$ in the block mean is comparable to the noise scale $\sqrt{b|m'(t)|}$ for $t\sim b^{-1/3}$. Set $d=(\kappa b)^{1/3}$ and $t=s/d$ for $0\le s\le1$. Suppose that along a subsequence there are measurements $M_b\in\mathcal M_b$ independent of $\varrho$ with $\sup_\varrho e_b(M_b,\varrho)=o(b^{-1/3})$. Then $\operatorname{Tr} N/d^2=b|m'(t)|/d^2+o(1)\to s$ uniformly in $s$. Since $\det N\ge b^2m'(t)^2/4$ by Eq.~\eqref{eq:priceSM}, both eigenvalues of $N/d^2$ tend uniformly to $s/2$.

Purify $\varrho_0$ as $|\psi_0\rangle=\sum_i\sqrt{p_i}|i\rangle|i\rangle$ in this basis, and let $A'$ denote $A$ on the purifying copy. For $|\psi_t\rangle=e^{-itB}|\psi_0\rangle$, $\operatorname{Var}_{\psi_t}(A-A')=O(t^2)$ because $(A-A')|\psi_0\rangle=0$. With the commuting pointers of Eq.~\eqref{eq:errors} for $M_b$, set
\begin{equation}
  |\Phi_s\rangle=e^{itO_B}\mathcal V|\psi_t\rangle^{\otimes b},\qquad
  X=\bigl(O_A-(A')^{(b)}\bigr)/d .
\end{equation}
The measurement acts only on the original pairs. Differentiation gives $d\,\partial_s|\Phi_s\rangle=i e^{itO_B}\Delta_B|\psi_t\rangle^{\otimes b}$, so
\begin{equation}
  \|\Phi_1-\Phi_0\|^2\le\int_0^1\|\partial_s\Phi_s\|^2\,ds
  =\int_0^1 N_{BB}/d^2\,ds\longrightarrow\tfrac14 .
\end{equation}
Since $X$ commutes with $e^{itO_B}$, unbiasedness gives $\langle X\rangle_{\Phi_s}=b[m(t)-m(0)]/d\to-s^2/2$ and $\operatorname{Var}_{\Phi_s}X=[N_{AA}+b\operatorname{Var}_{\psi_t}(A-A')]/d^2\to s/2$. Hence $\|X\Phi_0\|\to0$ and $\|X\Phi_1\|^2\to3/4$. Cauchy--Schwarz would then give
\begin{equation}
  \tfrac12=\lim|\langle X\rangle_{\Phi_1}|
  \le\limsup\bigl(\|\Phi_1-\Phi_0\|\,\|X\Phi_1\|+\|X\Phi_0\|\bigr)
  \le\tfrac{\sqrt3}{4},
\end{equation}
a contradiction.
Combining these bounds, we obtain
\begin{equation}
  \sup_\varrho\inf_{M\in\mathcal M_b}e_b(M,\varrho)=\Theta(b^{-1/2}),\qquad
  \inf_{M\in\mathcal M_b}\sup_\varrho e_b(M,\varrho)=\Theta(b^{-1/3}).
  \label{eq:worstcase}
\end{equation}
Both suprema range over all states of one pair, with $N$ evaluated in $\varrho^{\otimes b}$.

For complete exchange of two spins, Eq.~\eqref{eq:Jdef} gives $A=S_x^B-S_x^A$ and $B=S_y^B-S_y^A$. Both $e^{\beta A}$ and $e^{-itB}$ factorize over the two carriers. The states $\varrho_t$ used in the proof are therefore full-rank product Gibbs states.

\subsection{Finite-block cost for currents commuting with the reference state}
\label{sec:saturation}

For a known state with vanishing mean commutator, the two-step meter of Sec.~\ref{sec:twocurrents} achieves $\operatorname{Tr} N/b=O(b^{-1/2})$ by Eq.~\eqref{eq:zeromeanupper}.
We now determine the leading coefficient of the minimum added noise per collision for two centered Hermitian operators $G_1,G_2$ of one pair that commute with the full-rank reference state $\rho$. Within a degenerate eigenspace of $\rho$ they can still fail to commute with each other.
Write
\begin{equation}
  K=-i[G_1,G_2],\qquad\sigma_K^{2}=\operatorname{Tr}(\rho K^{2}),\qquad G_\alpha^{(b)}=\sum_kG_\alpha^{(k)},\qquad K_b=-i[G_1^{(b)},G_2^{(b)}]=\sum_kK^{(k)} .
  \label{eq:blockops}
\end{equation}
Then $[\rho,K]=0$ and $\langle K\rangle=0$.
Let $N_b^{\star}=\inf\operatorname{Tr} N$ be the least added noise over all unbiased joint measurements of $(G_1^{(b)},G_2^{(b)})$, the noise being evaluated in $\rho_b$.
For the two-step meter with a fixed noise variance $s_b$, Eq.~\eqref{eq:twostep} gives $\operatorname{Tr} N\ge s_b+\langle K_b^2\rangle/(4s_b)\ge\sqrt{\langle K_b^2\rangle}$. Whenever $|K_b|$ fluctuates, this root mean square exceeds the mean modulus $\langle|K_b|\rangle$.

\begin{theorem}[Cost of measuring a finite block]\label{thm:sqrtb}
Let $G_1$ and $G_2$ be centered Hermitian operators of one pair with $[\rho,G_1]=[\rho,G_2]=0$ and $\rho$ of full rank. There is a constant $c_\star$, independent of $b$, such that
\begin{equation}
  \langle|K_b|\rangle\;\le\;N_b^{\star}\;\le\;\langle|K_b|\rangle+c_\star\,b^{1/3},\qquad\langle|K_b|\rangle\equiv\operatorname{Tr}(\rho_b|K_b|).
  \label{eq:sqrtbSM}
\end{equation}
Consequently
\begin{equation}
  N_b^{\star}=\sqrt{\frac{2b}{\pi}}\;\sigma_K+O(b^{1/3}),
  \label{eq:sqrtblimit}
\end{equation}
and $\sigma_K>0$ unless $G_1$ and $G_2$ commute.
\end{theorem}

\begin{proof}
\emph{Lower bound.}
This is Eq.~\eqref{eq:witnessSM} together with Eq.~\eqref{eq:meanmod}, since $\rho_b$ commutes with $K_b$.

\emph{Protocol.}
For each eigenvalue $\mu$ of $K_b$, the sum $s+\mu^{2}/(4s)$ has infimum $|\mu|$, attained at $s=|\mu|/2$ for $\mu\ne0$. We therefore use a preliminary reading $z$ of $K_b$ to choose the noise variance $s(z)=\tfrac12\max(|z|,h)$ for the first current meter.
We set the cutoff in $s(z)$ to $h=b^{1/3}$ and the noise variance of the preliminary measurement to $u=h^2$. To compensate for its back-action on both currents, define
\begin{equation}
  \mathcal{D}_0(\check G_\alpha^{(b)})=G_\alpha^{(b)},\qquad \mathcal{D}_0=\mathcal{D}_{K_b,u},
  \label{eq:previewcorrection}
\end{equation}
for $\alpha=1,2$. The back-action of the first current measurement depends on $s(z)$, so we make a further correction to the second observable,
\begin{equation}
  \check G_{2,z}^{(b)}=\mathcal{D}_{1,z}^{-1}(\check G_2^{(b)}),\qquad
  \mathcal{D}_{1,z}(\check G_{2,z}^{(b)})=\check G_2^{(b)},\qquad
  \mathcal{D}_{1,z}=\mathcal{D}_{\check G_1^{(b)},s(z)} .
  \label{eq:secondcorrection}
\end{equation}
The three steps are sketched in Fig.~\ref{fig:attain}(b).
\begin{enumerate}
  \item[(1)] Measure $K_b$ with a Gaussian meter of noise variance $u$ and record $z$.
  \item[(2)] Measure $\check G_1^{(b)}$ with a Gaussian meter of noise variance $s(z)$ and report its outcome $x_1$.
  \item[(3)] Measure $\check G_{2,z}^{(b)}$ projectively and report its outcome $x_2$.
\end{enumerate}

Fix the outcome $z$ of the preliminary measurement. By Eq.~\eqref{eq:gaussmoments} and Eq.~\eqref{eq:secondcorrection}, the first-moment operators in this branch are $\check G_1^{(b)}$ and $\check G_2^{(b)}$, independently of $s(z)$.
Averaging over $z$ applies $\mathcal{D}_0$ to these operators and hence recovers the two block currents by Eq.~\eqref{eq:previewcorrection}.
The joint measurement is therefore unbiased.

By Eq.~\eqref{eq:sums} the corrected block operators $\check G_1^{(b)}$ and $\check G_2^{(b)}$ are sums over collisions of the single-collision ones
\begin{equation}
  \check G_1=e^{\operatorname{ad}_K^{2}/(8u)}G_1,\qquad \check G_2=e^{\operatorname{ad}_K^{2}/(8u)}G_2,\qquad\|\check G_1-G_1\|+\|\check G_2-G_2\|=O(u^{-1}).
  \label{eq:corrected}
\end{equation}

\emph{Exact noise.}
Let $\Gamma_z$ be the Kraus operators of the preliminary measurement and $\varrho_z=\Gamma_z\rho_b\Gamma_z$ the unnormalized conditional states, with $p(z)=\operatorname{Tr}\varrho_z$.
Because $\rho_b$ commutes with $K_b$, $\int\varrho_z\,dz=\rho_b$.
For each $z$, steps (2) and (3) implement the two-step meter of Eq.~\eqref{eq:twostep} for the corrected operators $\check G_1^{(b)}$ and $\check G_2^{(b)}$, with noise variance $s(z)$.
We average the conditional noise over $z$ and add $\delta_0$, the change in the sum of the second moments when $G_\alpha^{(b)}$ is replaced by $\check G_\alpha^{(b)}$. With $A_n=i^{n}\operatorname{ad}_{\check G_1}^{n}\check G_2$ and $A_{n,b}=\sum_kA_n^{(k)}$, this gives
\begin{equation}
  \operatorname{Tr} N=\delta_0+\int p(z)\,s(z)\,dz+\sum_{n\ge1}\frac{1}{4^{n}n!}\int\frac{\operatorname{Tr}(\varrho_zA_{n,b}^{2})}{s(z)^{n}}\,dz,
  \qquad\delta_0=\bigl\langle(\check G_1^{(b)})^{2}+(\check G_2^{(b)})^{2}-(G_1^{(b)})^{2}-(G_2^{(b)})^{2}\bigr\rangle_{\rho_b}.
  \label{eq:exactnoise}
\end{equation}
Using Eq.~\eqref{eq:previewcorrection} and the invariance of $\rho_b$ under $\mathcal{D}_0$, we obtain
\begin{equation}
  \delta_0=\sum_{\alpha=1,2}\Bigl\langle\mathcal{D}_0\bigl((\check G_\alpha^{(b)})^{2}\bigr)-\bigl(\mathcal{D}_0(\check G_\alpha^{(b)})\bigr)^{2}\Bigr\rangle_{\rho_b}\ge0 .
  \label{eq:delta0}
\end{equation}
The inequality follows from Eq.~\eqref{eq:secondmoment} with $G=K_b$, $\mathcal O=G_\alpha^{(b)}$ and $s=u$.

\emph{Remainders.}
(a) $\langle\check G_\alpha\rangle=\langle G_\alpha\rangle=0$ for $\alpha=1,2$, because $\operatorname{Tr}(\rho\,\operatorname{ad}_K(\cdot))=0$.
Independence of the collisions gives $\delta_0=b\,\langle \check G_1^{2}+\check G_2^{2}-G_1^{2}-G_2^{2}\rangle=O(b/u)$.
(b) Since $\rho$ commutes with $G_1$, $G_2$, and $K$, it commutes with $\check G_1$ and $\check G_2$ and with all their nested commutators. For $n\ge1$, $\langle A_n\rangle=i^{n}\operatorname{Tr}([\rho,\check G_1]\operatorname{ad}_{\check G_1}^{n-1}\check G_2)=0$ and $\|A_n\|\le c_0c_1^{n}$ with constants independent of $b$.
Positivity allows us to use $s(z)\ge h/2$ in each branch. We then average over $z$ and use independence of the collisions to obtain
\begin{equation}
  \sum_{n\ge2}\frac{1}{4^{n}n!}\int\frac{\operatorname{Tr}(\varrho_zA_{n,b}^{2})}{s(z)^{n}}dz\le\sum_{n\ge2}\frac{b\,c_0^{2}c_1^{2n}}{n!\,(2h)^{n}}=O\Bigl(\frac{b}{h^{2}}\Bigr).
\end{equation}
(c) $A_{1,b}=-\check K_b$ with $\check K=-i[\check G_1,\check G_2]$.
Set $\Delta=\check K-K$ and $\Delta_b=\sum_k\Delta^{(k)}$. Since $\Delta$ has zero mean and norm $O(u^{-1})$, independence gives $\langle\Delta_b^{2}\rangle=O(b/u^{2})$ and $\langle K_b^{2}\rangle=b\sigma_K^{2}$.
Applying Cauchy--Schwarz first in each branch and then over $z$, and using $1/s(z)\le2/h$, we bound the change in the $n=1$ term by
\begin{equation}
  \int\frac{\bigl|\operatorname{Tr}(\varrho_z(\check K_b^{2}-K_b^{2}))\bigr|}{4s(z)}\,dz
  \le\frac{1}{2h}\sqrt{\langle\Delta_b^{2}\rangle}\Bigl(\sqrt{\langle\check K_b^{2}\rangle}+\sqrt{\langle K_b^{2}\rangle}\Bigr)
  =O\!\left(\frac b{uh}\right).
\end{equation}

\emph{Leading term.}
What remains is $\int[p(z)s(z)+\operatorname{Tr}(\varrho_zK_b^{2})/(4s(z))]dz$.
Since $\rho_b$ and the Kraus operators $\Gamma_z$ are diagonal in an eigenbasis of $K_b$, this is the classical expectation of $s(z)+\mu^{2}/(4s(z))$, where $\mu$ has the spectral distribution of $K_b$ in $\rho_b$ and $z=\mu+\xi$ with an independent $\xi\sim\mathcal N(0,u)$.
To bound the excess over $|\mu|$ due to the noise in $z$ and the cutoff $h$, write $v=2s(z)=\max(|z|,h)$. Then
\begin{equation}
  s+\frac{\mu^{2}}{4s}-|\mu|=\frac{(v-|\mu|)^{2}}{2v}\le\frac{\xi^{2}+h^{2}}{2h},
  \label{eq:classicalexcess}
\end{equation}
since $v\ge h$ and $\bigl|v-|\mu|\bigr|\le\max\{|z-\mu|,h\}=\max\{|\xi|,h\}$.
The mean excess is therefore at most $(u+h^{2})/(2h)=h$.
Altogether,
\begin{equation}
  \operatorname{Tr} N\le\langle|K_b|\rangle+O\Bigl(\frac bu+\frac b{h^{2}}+\frac b{uh}+h\Bigr)=\langle|K_b|\rangle+O(b^{1/3}).
  \label{eq:noisebound}
\end{equation}
With $u=h^2$, the choice $h=b^{1/3}$ balances the terms $b/h^2$ and $h$.

\emph{Central limit.}
In $\rho_b$ the spectral variables of the $K^{(k)}$ are independent and identically distributed, with zero mean and variance $\sigma_K^{2}$.
To evaluate the leading term in Eq.~\eqref{eq:sqrtbSM}, we need to control the error in the first absolute moment when replacing the spectral distribution of $K_b$ by a centered Gaussian of variance $b\sigma_K^2$.
Let $Y_1,\ldots,Y_n$ be independent copies of a centered variable $Y$ with $|Y|\le M$, variance $v>0$, and $\beta=\mathbb{E}|Y|^3$. For $0\le t\le v/\beta$, Taylor expansion of $\phi(t)=\mathbb{E} e^{itY}$ and $e^{-vt^2/2}$ gives
\begin{equation}\label{eq:cfSingle}
  |\phi(t)|\le e^{-vt^2/3},\qquad
  |\phi(t)-e^{-vt^2/2}|\le\beta t^3/3,
\end{equation}
since $v^{3/2}\le\beta$. Thus for $n\ge2$,
\begin{equation}\label{eq:cfPower}
  |\phi(t)^n-e^{-nvt^2/2}|\le\frac{n\beta t^3}{3}e^{-nvt^2/6}.
\end{equation}
Using $|x|=(2/\pi)\int_0^\infty(1-\cos tx)\,dt/t^2$ and bounding the difference of the characteristic functions by $2$ for $t>v/\beta$, we obtain, for any $a\in\mathbb R$ and $Z\sim\mathcal N(0,1)$,
\begin{equation}\label{eq:absoluteMomentGaussian}
  \left|\mathbb{E}\left|a+\sum_{i=1}^nY_i\right|-\mathbb{E}|a+\sqrt{nv}Z|\right|
  \le\frac2\pi\left(
  \frac{n\beta}{3}\int_0^\infty t e^{-nvt^2/6}\,dt
  +\frac{2\beta}{v}\right)
  =\frac{6\beta}{\pi v}\le2M .
\end{equation}
For $K\ne0$, full rank gives $\sigma_K>0$. Taking $a=0$ and $M=\|K\|$ then gives $\langle|K_b|\rangle=\sqrt{2b/\pi}\,\sigma_K+O(1)$, which together with Eq.~\eqref{eq:sqrtbSM} proves Eq.~\eqref{eq:sqrtblimit}. For $K=0$ the result is immediate.
\end{proof}

Let two currents commute with $\rho$, and let $X_\alpha=\sum_\beta(\mathcal{B}^{-1/2})_{\alpha\beta}J_\beta$, $K=-i[X_1,X_2]$, and $K_b^{(X)}=\sum_{k=1}^{b}K^{(k)}=-i[J_1^{(b)},J_2^{(b)}]/\sqrt{\det\mathcal{B}}$.
The change of outcomes $\bm x\mapsto \mathcal{B}^{-1/2}\bm x$ gives a one-to-one correspondence between unbiased joint measurements of the original and normalized block currents. Since $\mathcal{B}=V$, the covariance matrix of $(X_1^{(b)},X_2^{(b)})$ is $b\tilde{V}=b\openone_2$. Thus $\operatorname{Tr}\mathcal{Q}=2+\operatorname{Tr} N_X/b$, where $N_X$ is the added noise for the normalized block currents.
Equations~\eqref{eq:sqrtbSM} and~\eqref{eq:sqrtblimit} then give
\begin{equation}
  \inf_{\mathcal M_b}\operatorname{Tr}\mathcal{Q}=2+\frac{\langle|K_b^{(X)}|\rangle}{b}+O(b^{-2/3})=2+\sqrt{\frac2{\pi b}}\,\sigma_K+O(b^{-2/3}).
  \label{eq:sqrtbQ}
\end{equation}

To leading order, Eq.~\eqref{eq:sqrtbQ} gives Eq.~\eqref{eq:sqrtb} of the main text. Retaining the error term, we obtain $\inf_{\mathcal M_b}\tfrac12\operatorname{Tr}\mathcal{Q}-1=\sigma_K/\sqrt{2\pi b}+O(b^{-2/3})$. For $\sigma_K>0$, this excess is strictly positive at every finite $b$ by Eqs.~\eqref{eq:witnessW} and~\eqref{eq:strict}. The smallest block size for which it is at most $\varepsilon$ therefore satisfies $b_{\min}\sim\sigma_K^{2}/(2\pi\varepsilon^{2})$ as $\varepsilon\to0$.

We now examine whether classical feed-forward between blocks can reduce this block-size requirement. Fix a partition of $B$ collisions into disjoint blocks of sizes $b_1,\ldots,b_n$. Measure each separately by a POVM that may depend on all earlier outcomes. Let $\mathcal F_i$ be the record through block $i$, initially empty, and $\bm\Phi$ any function of the record unbiased for the total currents in every state.
At the full-rank product reference, $\mathbb{E}_0\bm\Phi=0$, so $\bm\Phi$ is the sum of the increments $\bm\Phi_i=\mathbb{E}_0[\bm\Phi\mid\mathcal F_i]-\mathbb{E}_0[\bm\Phi\mid\mathcal F_{i-1}]$. These are uncorrelated since $\mathbb{E}_0[\bm\Phi_i\mid\mathcal F_{i-1}]=0$.

Replace only the input of block $i$ by an arbitrary state $\tau$. The earlier outcomes retain their distribution and the later ones their conditional distributions given the preceding record. Full rank ensures that the new record distribution is absolutely continuous with respect to the original one. Thus all increments except $\bm\Phi_i$ still have zero mean, so $\bm\Phi_i$ has mean $\operatorname{Tr}(\tau\bm J^{(b_i)})$ by unbiasedness.
Drawing the earlier record from its reference distribution, applying the corresponding POVM to block $i$ and reporting $\bm\Phi_i$ therefore defines an unbiased single-block measurement with noise $N_i$ at the reference. Subtracting $BV$ from $\operatorname{Cov}_0(\bm\Phi)=\sum_i\operatorname{Cov}_0(\bm\Phi_i)$ gives $N_{\bm\Phi}=\sum_i N_i$. For $W\succeq0$ let $c_k(W)=\inf_{\mathcal M_k}\operatorname{Tr}(WN)/k$. Since the blocks can also be measured independently with costs arbitrarily close to their infima,
\begin{equation}
  \inf_{\bm\Phi}\frac{\operatorname{Tr}(WN_{\bm\Phi})}{B}
  =\sum_{i=1}^n\frac{b_i}{B}\,c_{b_i}(W)
  \ge\min_{1\le k\le b_{\max}}c_k(W),\qquad b_{\max}=\max_i b_i ,
  \label{eq:blocks}
\end{equation}
where the infimum on the left runs over all such protocols for the fixed partition.
Classical feed-forward therefore gives the same infimum as measuring the blocks independently.
For the normalized currents, $e_k=c_k(\openone)/2$ is the least excess of $\tfrac12\operatorname{Tr}\mathcal{Q}$ above one. If the overall excess is at most $\varepsilon$, Eq.~\eqref{eq:blocks} requires $e_{b_i}\le\varepsilon$ for at least one block. Thus $b_{\max}\ge b_{\min}$ even with classical feed-forward. For $\sigma_K>0$, Eq.~\eqref{eq:sqrtbQ} gives $\sqrt k\,e_k\to\sigma_K/\sqrt{2\pi}$. Since $e_{b_{\max}}\to0$ while $e_k>0$ for every fixed $k$, any minimizing $k$ must diverge. Hence $\min_{k\le b_{\max}}e_k\sim\sigma_K/\sqrt{2\pi b_{\max}}$ as $b_{\max}\to\infty$.

\subsection{Spin exchange and attainability of the finite-block bound}
\label{sec:swap}

In spin-$1/2$ exchange, varying the polarization $r$ changes the mean of the current commutator relative to its fluctuations.

We take $S_\alpha=\sigma_\alpha/2$ and $\gamma=(\openone+r\sigma_z)/2$, with $0\le r<1$. Negative polarization is obtained by rotating the axes, and the scalar results below are even in $r$.
Swapping the two carriers, $U=P$, gives $J_\alpha=S_\alpha^{B}-S_\alpha^{A}=D_\alpha$. Since $G_0=-2\operatorname{artanh}(r)(S_z^{A}+S_z^{B})$, the transverse pair $J_1=J_x$, $J_2=-J_y$ obeys $[G_0,J_1+iJ_2]=\nu(J_1+iJ_2)$ with $\nu=2\operatorname{artanh} r$. With $\mathbb{J}$ the standard symplectic matrix,
\begin{equation}
  V=\frac12\,\openone_2,\qquad \mathcal{B}=\frac12\,\mathcal E(r)\,\openone_2,\qquad\Omega=-\frac r2\,\mathbb{J},\qquad \mathcal E(r)=\frac r{\operatorname{artanh} r},\quad \mathcal E(0)=1,
  \label{eq:swapmatrices}
\end{equation}
where $\langle J_\alpha^{2}\rangle=\langle(S_\alpha^{A})^{2}\rangle+\langle(S_\alpha^{B})^{2}\rangle=\tfrac12$ for $\alpha=x,y$. Since $[J_x,J_y]=i(S_z^{A}+S_z^{B})$ with $\langle S_z^{A}+S_z^{B}\rangle=r$, the choice $J_2=-J_y$ gives $\Omega_{12}=-r/2$. The operators $S_{x,y}$ connect the two eigenvalues $(1\pm r)/2$ of $\gamma$, whose logarithmic and arithmetic means have the ratio $\mathcal E(r)$.
Thus $\tilde V=\openone/\mathcal E(r)=(\nu/2)\coth(\nu/2)\,\openone$ and $\tilde\Omega_{12}=-r/\mathcal E(r)=-\nu/2$, as in Sec.~\ref{sec:rotation}. Since exchange is its own inverse, $L=L^{\mathsf{T}}=\mathcal{B}/2$.

For two spin-$1/2$ carriers, a rotation-invariant collision acts by a phase on each of the triplet and singlet subspaces. Since $P$ has eigenvalues $+1$ and $-1$ there, every such collision is a partial swap $U_\theta=e^{-i\theta P}$ up to an overall phase. From $PD_\alpha P=-D_\alpha$ we obtain
\begin{equation}
  J_\alpha(\theta)=\tfrac12(D_\alpha-U_\theta^\dagger D_\alpha U_\theta)
  =\sin\theta\,T_\theta^\dagger D_\alpha T_\theta,\qquad
  T_\theta=e^{-i(\theta-\pi/2)P/2}.
  \label{eq:partialswap}
\end{equation}
For each $b$, transform any unbiased measurement for complete exchange by $M\mapsto(T_\theta^{\otimes b})^\dagger M T_\theta^{\otimes b}$ and $\bm x\mapsto\sin\theta\,\bm x$. The first-moment operators are then the block currents for $U_\theta$. Since $[T_\theta,\rho]=0$, both the outcome covariance at the reference and the Kubo--Mori covariance $\mathcal{B}$ of Eq.~\eqref{eq:VB} scale by $\sin^2\theta$. For $\sin\theta\ne0$ this map is invertible, so the set of attainable $\mathcal{Q}$ is unchanged. We take complete exchange below.

Rotating every spin from $A$ by $\pi$ about $z$ preserves $\rho_b=\gamma^{\otimes 2b}$ and maps $(J_1^{(b)},J_2^{(b)})$ to $(\mathcal S_x,-\mathcal S_y)$, where $\bm{\mathcal S}$ is the total spin of all $2b$ carriers. We can therefore measure $(\mathcal S_x,\mathcal S_y)$ and reverse the second outcome. This leaves $\mathcal{Q}_{11}$ and $\mathcal{Q}_{22}$ unchanged. The commutator is
\begin{equation}
  [\mathcal S_x,\mathcal S_y]=i\mathcal S_z .
\end{equation}
At fixed $b$ and $r$, let $N_b^\star$ be the infimum of $\operatorname{Tr} N$ over unbiased joint measurements of $(\mathcal S_x,\mathcal S_y)$. Since $\rho_b$ has full rank, $\int|\bm x|^2\operatorname{Tr} M(d\bm x)$ is bounded along any minimizing sequence. In finite dimensions this gives a weakly convergent subsequence of POVMs with uniformly integrable first moments. Its limit preserves unbiasedness and attains the infimum by lower semicontinuity.
Rotations about the $z$ axis commute with $\rho_b$ and rotate $(\mathcal S_x,\mathcal S_y)$. Applying a rotation about $z$, chosen uniformly at random, to the carriers before the measurement, and the inverse rotation to the outcome, keeps the measurement unbiased, preserves $\operatorname{Tr} N$, and makes $N$ proportional to the identity. Thus we may take $N=\tfrac12N_b^{\star}\,\openone_2$ at the optimum.
With $g_b=N_b^{\star}/b$,
\begin{equation}
  \operatorname{Cov}(\bm x)=bV(1+g_b),\qquad\mathcal{Q}=\frac{1+g_b(r)}{\mathcal E(r)}\,\openone_2 .
  \label{eq:swapcov}
\end{equation}

Since $\rho_b$ commutes with $\mathcal S_z$, Eqs.~\eqref{eq:witnessSM} and \eqref{eq:meanmod} bound $\operatorname{Tr} N$ from below by $\langle|\mathcal S_z|\rangle$. Minimizing over unbiased joint measurements and dividing by $b$, we obtain
\begin{equation}
  g_b(r)\;\ge\;\ell_b(r)\equiv\frac{\langle|\mathcal S_z|\rangle}{b}=\frac{\mathbb{E}|\mu|}{b},\qquad\mu+b\sim\mathrm{Bin}\bigl(2b,\frac{1+r}2\bigr).
  \label{eq:ell}
\end{equation}
Jensen's inequality gives $\ell_b(r)\ge|\mathbb{E}\mu|/b=|r|$. Thus Eq.~\eqref{eq:ell} recovers the mean-commutator bound $g_b(r)\ge|r|$ of Eq.~\eqref{eq:priceSM}.
At $r=0$, $\ell_b(0)=\binom{2b}{b}4^{-b}=(\pi b)^{-1/2}[1+O(b^{-1})]$.

\emph{Trade-off between the two TUR ratios.}
Write $\mathcal E=\mathcal E(r)$. For $W=\operatorname{diag}(t,1/t)$ with $t>0$, Eq.~\eqref{eq:witnessW} gives $tN_{11}+N_{22}/t\ge b\ell_b$. Minimizing over $t$ gives $2\sqrt{N_{11}N_{22}}\ge b\ell_b$. Since $\operatorname{Cov}(\bm x)=bV+N$, Eq.~\eqref{eq:swapmatrices} then gives
\begin{equation}
  \mathcal{Q}_{\alpha\alpha}=\frac{1+2N_{\alpha\alpha}/b}{\mathcal E},\qquad
  (\mathcal E\mathcal{Q}_{11}-1)(\mathcal E\mathcal{Q}_{22}-1)\ge\ell_b^2 .
  \label{eq:spinprecisions}
\end{equation}
For $r>0$, $\ell_b\to r$ by the law of large numbers. In the two-step measurement of Sec.~\ref{sec:twocurrents}, choose the noise variance of the first meter to be $s_b=bs$, with $s>0$ fixed. Equation~\eqref{eq:twosteplimit} then gives $N_{11}/b\to s$ and $N_{22}/b\to r^2/(4s)$, saturating Eq.~\eqref{eq:spinprecisions} in the limit. Taking $s\to0$ after $b\to\infty$ gives $\operatorname{Var}(x_1)/b\to V_{11}=1/2$ and $\operatorname{Var}(x_2)/b\to\infty$, so $\mathcal{Q}_{11}\to1/\mathcal E$ and $\mathcal{Q}_{22}\to\infty$. For $s\to\infty$ the roles of the two currents are reversed. In random switching, measuring $J_1$ with probability $p$ and $J_2$ with probability $1-p$ gives $\mathcal{Q}_{11}=1/(p\mathcal E)$ and $\mathcal{Q}_{22}=1/[(1-p)\mathcal E]$.
In Fig.~\ref{fig:swap}(a) of the main text ($r=1/2$), varying $p\in(0,1)$ traces the dotted curve and varying $s>0$ traces the blue curve.

\emph{One collision.}
Here $|\mathcal S_z|$ projects onto the two states with parallel spins, so $\ell_1=[(1+r)^2+(1-r)^2]/4=(1+r^2)/2$. In the rotated frame write $(T_1,T_2)=(\mathcal S_x,\mathcal S_y)$, $|t_0\rangle=|1,0\rangle$ and $|t_\alpha\rangle=T_\alpha|t_0\rangle$ for $\alpha=1,2$. These three vectors form an orthonormal triplet basis and $T_\alpha=|t_\alpha\rangle\langle t_0|+|t_0\rangle\langle t_\alpha|$. Choose weights $p_1,p_2>0$ with $p_1+p_2=1$. For each $\alpha$ take two effects with outcomes along the coordinate vector $\bm e_\alpha$,
\begin{equation}
  |\chi_{\alpha,\pm}\rangle=\sqrt{p_\alpha}\,|t_0\rangle\pm|t_\alpha\rangle,\qquad
  M_{\alpha,\pm}=\tfrac12|\chi_{\alpha,\pm}\rangle\langle\chi_{\alpha,\pm}|,\qquad
  \bm x_{\alpha,\pm}=\pm\frac{\bm e_\alpha}{\sqrt{p_\alpha}} .
  \label{eq:povm}
\end{equation}
The four effects sum to the triplet projector. The singlet projector $|0,0\rangle\langle0,0|$ with outcome zero completes the POVM. Since $(M_{\alpha,+}-M_{\alpha,-})/\sqrt{p_\alpha}=T_\alpha$, the measurement is unbiased in every state. At the reference the diagonal entries of $\rho$ on $|t_0\rangle$ and $|t_\alpha\rangle$ are $(1-r^2)/4$ and $(1+r^2)/4$, respectively. The mean currents vanish, so
\begin{equation}
  \operatorname{Var}(x_\alpha)=\frac{1-r^2}{4}+\frac{1+r^2}{4p_\alpha},\qquad
  N_{\alpha\alpha}=\frac{1+r^2}{4}\frac{1-p_\alpha}{p_\alpha},\qquad
  2\sqrt{N_{11}N_{22}}=\ell_1 .
  \label{eq:singletradeoff}
\end{equation}
Varying $p_1$ over $(0,1)$ gives every $N_{11}>0$ and hence the entire open boundary in Eq.~\eqref{eq:spinprecisions}. At $r=1/2$ this is the orange curve in Fig.~\ref{fig:swap}(a) of the main text. For $W=\operatorname{diag}(w_1,w_2)\succ0$, taking $p_\alpha=\sqrt{w_\alpha}/(\sqrt{w_1}+\sqrt{w_2})$ saturates Eq.~\eqref{eq:witnessW}. In particular, $p_1=p_2=1/2$ minimizes $\operatorname{Tr} N$ and gives
\begin{equation}
  g_1=N_1^{\star}=\frac{1+r^{2}}2,\qquad\operatorname{Cov}(\bm x)=\frac{3+r^{2}}4\,\openone_2,\qquad\tfrac12\operatorname{Tr}\mathcal{Q}=\frac{3+r^{2}}{2\mathcal E(r)} .
  \label{eq:b1}
\end{equation}
At $r=0$ this symmetric measurement gives $\tfrac12\operatorname{Tr}\mathcal{Q}=3/2$, compared with $2$ for random switching with equal probabilities.
For general $r$, applying the POVM of Eq.~\eqref{eq:povm} with $p_1=p_2=1/2$ independently to $b$ collisions and summing the outcomes gives $\operatorname{Tr} N/b=g_1(r)$.
For each outgoing pair, conjugate the five effects by $U\exp(-i\pi S_z^{A})$ and report $(x_1,-x_2)$ to account for $J_2=-J_y$. This unitary maps the singlet to $|\Psi^+\rangle=(|{\uparrow\downarrow}\rangle+|{\downarrow\uparrow}\rangle)/\sqrt2$ up to a phase. The other four effects have rank one and sum to $\openone-|\Psi^+\rangle\langle\Psi^+|$. For $p_1=p_2=1/2$ each has nonzero eigenvalue $3/4$.

On the diagonal in Fig.~\ref{fig:swap}(a), $\mathcal{Q}_{11}=\mathcal{Q}_{22}=\tfrac12\operatorname{Tr}\mathcal{Q}$.
For random switching this requires $p=1/2$ and gives $2/\mathcal E$ for each ratio.
The minimum on the diagonal is $(1+\ell_1)/\mathcal E$ for $b=1$ and tends to $(1+r)/\mathcal E$ as $b\to\infty$.
At $r=1/2$ ($\nu=\ln 3$), the open, orange and blue circles in Fig.~\ref{fig:swap}(a,b) thus mark $2\ln 3$, $\tfrac{13}{8}\ln 3$ and $\tfrac32\ln 3$, respectively.
Measuring either current alone gives $1/\mathcal E=\ln 3$ for that current, but Eq.~\eqref{eq:spinprecisions} excludes the point $(\ln 3,\ln 3)$ marked by the cross.

\emph{Two collisions.}
For equal weights, resolve the total spin $j$ of the four spins in the rotated frame, leaving the multiplicity spaces untouched. Write $w=x_1+i x_2$. Report zero for $j=0$. For $j=1$ use Eq.~\eqref{eq:povm} with $p_1=p_2=1/2$ on the triplet.
For $j=2$, take $\vartheta=k\pi/3$ with $k=0,\dots,5$ and set
\begin{equation}
  |\chi_\vartheta\rangle=\sum_{m=-2}^{2}a_m e^{-im\vartheta}|2,m\rangle,\qquad
  a_0=a_{\pm1}=1,\quad a_{\pm2}=\sqrt{2/3},\qquad
  M_\vartheta=\frac16|\chi_\vartheta\rangle\langle\chi_\vartheta|,\quad w_\vartheta=\sqrt6\,e^{i\vartheta}.
  \label{eq:spin2povm}
\end{equation}
The phase sum gives $\sum_\vartheta M_\vartheta=\sum_m a_m^2|2,m\rangle\langle2,m|$. Complete the POVM with the effect $\tfrac13\sum_{m=\pm2}|2,m\rangle\langle2,m|$ at $w=0$.
In $\sum_\vartheta w_\vartheta M_\vartheta$ the phase sum selects $m-m'=1$. The entries $\sqrt6\,a_m a_{m-1}=\sqrt{(2+m)(3-m)}$ give $\mathcal S_x+i\mathcal S_y$.
The operator $\sum_\vartheta |w_\vartheta|^2M_\vartheta$ is diagonal with entries $6a_m^2=6-m^2+|m|$, so it equals $\mathcal S_x^2+\mathcal S_y^2+|\mathcal S_z|$. Both moment identities also hold for $j=0,1$. Hence $\operatorname{Tr} N=\langle|\mathcal S_z|\rangle$ and the binomial law in Eq.~\eqref{eq:ell} gives
\begin{equation}
  g_2(r)=\ell_2(r)=\frac{3+6r^2-r^4}{8},\qquad
  g_1(r)-g_2(r)=\frac{(1-r^2)^2}{8}>0 .
  \label{eq:b2}
\end{equation}

\emph{Three or more collisions.}
We next examine whether the bound in Eq.~\eqref{eq:ell} can still be attained for $b\ge3$. In the rotated frame, write $\mathcal S_\pm=\mathcal S_x\pm i\mathcal S_y$. The Naimark pointers form a normal operator $Z=O_1+iO_2$ with $\mathcal V^\dagger Z\mathcal V=\mathcal S_+$. For $v_m=\mathcal V|j,m\rangle$, suppressing the multiplicity index, compression gives
\begin{equation}
  \|Zv_m\|^2=\|Z^\dagger v_m\|^2\ge\max_{\pm}\|\mathcal S_\pm|j,m\rangle\|^2=j(j+1)-m^2+|m|.
\end{equation}
Averaging over the spin basis in $\rho_b$ gives $\operatorname{Tr} N\ge\langle|\mathcal S_z|\rangle$. If $g_b=\ell_b$, a minimizing measurement must give equality for every $j,m$ and every multiplicity, since all populations are positive.

For $b\ge3$ there is a $j=3$ sector. Equality of the norms before and after projection gives $Zv_0=\sqrt{12}\,v_1$ and $Z^\dagger v_2=\sqrt{10}\,v_1$, and we also have $\|Z^\dagger v_3\|=\sqrt6$.
In the spectral representation of $Z$, let $F$ multiply by $w/\bar w$ for $w\ne0$ and by $1$ at $w=0$. Then $F$ is unitary and $Zv_2=FZ^\dagger v_2=\sqrt{5/6}\,ZFv_0$. This gives the contradiction
\begin{equation}
  \sqrt6=|\langle v_3,Zv_2\rangle|
  =\sqrt{5/6}\,|\langle Z^\dagger v_3,Fv_0\rangle|
  \le\sqrt{5/6}\,\|Z^\dagger v_3\|=\sqrt5.
\end{equation}
Thus $g_b(r)>\ell_b(r)$ for every fixed $b\ge3$ and $|r|<1$.

\subsection{Adaptive meters and crossover to the large-block limit}
\label{sec:adaptive}

To bound $g_b(r)-\ell_b(r)$ from above, we apply the three-step meter constructed in the proof of Theorem~\ref{thm:sqrtb} to $(\mathcal S_x,\mathcal S_y)$.
A preliminary Gaussian measurement of $\mathcal S_z$ with noise variance $u$ gives a reading $z$. We then measure the corrected $\mathcal S_x$ with a Gaussian meter of noise variance $s(z)>0$ and the twice-corrected observable $\check G_{2,z}^{(b)}$ projectively.
This procedure is unbiased for every choice of $u$ and $s(\cdot)$ that keeps the second moments finite.
For spin exchange, $[\rho_b,\mathcal S_z]=0$ at every polarization, so averaging over the preliminary reading leaves $\rho_b$ unchanged. We can therefore use the exact noise formula~\eqref{eq:exactnoise}.

For the collective spin, $\operatorname{ad}_{\mathcal S_z}^{2}\mathcal S_{x,y}=\mathcal S_{x,y}$, so the correction for the preliminary measurement is
\begin{equation}
  \check G_1^{(b)}=\sqrt c\,\mathcal S_x,\qquad \check G_2^{(b)}=\sqrt c\,\mathcal S_y,\qquad c=e^{1/(4u)},
  \label{eq:spinpreview}
\end{equation}
and $\delta_0=(c-1)\langle \mathcal S_x^{2}+\mathcal S_y^{2}\rangle=(c-1)b$ in Eq.~\eqref{eq:exactnoise}.
Since $\operatorname{ad}_{\mathcal S_x}^{2}\mathcal S_y=\mathcal S_y$, the second correction gives
\begin{equation}
  \check G_{2,z}^{(b)}=\sqrt c\,e^{c/[8s(z)]}\,\mathcal S_y .
  \label{eq:spinGz}
\end{equation}
For a given $z$, the corrections can therefore be implemented by setting the Gaussian meter variance for $\mathcal S_x$ to $s(z)/c$ and multiplying the $\mathcal S_x$ and $\mathcal S_y$ readings by $\sqrt c$ and $\sqrt c\,e^{c/[8s(z)]}$, respectively.

Since $i\,\operatorname{ad}_{\mathcal S_x}\mathcal S_y=-\mathcal S_z$ and $i\,\operatorname{ad}_{\mathcal S_x}\mathcal S_z=\mathcal S_y$, $A_{n,b}^{2}=c^{n+1}\mathcal S_z^{2}$ for odd $n$ and $c^{n+1}\mathcal S_y^{2}$ for even $n$.
Let $\mu$ have the distribution in Eq.~\eqref{eq:ell}. The preliminary reading is $z=\mu+\xi$, where $\xi\sim\mathcal N(0,u)$ is independent of $\mu$.
Writing $\langle\cdot\rangle_z=\operatorname{Tr}(\varrho_z\,\cdot)/p(z)$, we have $\langle\mathcal S_z^{2}\rangle_z=\mathbb{E}[\mu^{2}\mid z]$. Since $\varrho_z$ is diagonal in the product basis of the $S_z^{(i)}$, only the $2b$ single-spin terms $(S_y^{(i)})^2$ contribute to $\langle\mathcal S_y^2\rangle_z$, giving $b/2$. With $a(z)=c/[4s(z)]$, the odd and even terms of Eq.~\eqref{eq:exactnoise} sum at fixed $z$ to $c\,\mathbb{E}[\mu^{2}\mid z]\sinh a(z)$ and $\tfrac{bc}2[\cosh a(z)-1]$, respectively.
Averaging over $z$ gives
\begin{equation}
  \operatorname{Tr} N=b(c-1)+\mathbb{E}\Bigl[s(z)+c\,\mu^{2}\sinh a(z)+\frac{bc}2\bigl(\cosh a(z)-1\bigr)\Bigr],\qquad c=e^{1/(4u)},\quad a(z)=\frac{c}{4s(z)}.
  \label{eq:exactgauss}
\end{equation}
Without the preliminary measurement, that is, with $u\to\infty$, $c=1$, and constant $s$, it reduces to $\operatorname{Tr} N=s+\langle \mathcal S_z^{2}\rangle\sinh\tfrac1{4s}+\tfrac b2(\cosh\tfrac1{4s}-1)$ with $\langle \mathcal S_z^{2}\rangle=b^{2}r^{2}+\tfrac b2(1-r^{2})$.

The two contributions to $\langle\mathcal S_z^2\rangle$, the squared mean and the variance, become comparable when $|r|\sim b^{-1/2}$.

\begin{theorem}[Crossover]\label{thm:cross}
(i) There is a constant $C$ such that for every $b\ge1$ and $|r|<1$,
\begin{equation}
  \ell_b(r)\;\le\;g_b(r)\;\le\;\ell_b(r)+C\,b^{-2/3}.
  \label{eq:window}
\end{equation}
(ii) Uniformly for $|r|<1$,
\begin{equation}
  g_b(r)=\frac{\mathcal G(r\sqrt b)}{\sqrt b}+O(b^{-2/3}),\qquad
  \mathcal G(t)=\frac{e^{-t^{2}}}{\sqrt\pi}+t\,\operatorname{erf} t .
  \label{eq:crossSM}
\end{equation}
For $r=\tilde r/\sqrt b$, the same expansion holds for $\inf_{\mathcal M_b}\tfrac12\operatorname{Tr}\mathcal{Q}-1$ uniformly on bounded intervals of $\tilde r$.
\end{theorem}

\begin{proof}
(i) In Eq.~\eqref{eq:exactgauss}, take $h=b^{1/3}$, $u=h^2$ and $s(z)=\tfrac12\max(|z|,h)$. Then $c=1+O(h^{-2})$ and $0<a=c/(4s)\le e^{1/4}/(2h)$, so uniformly in $z$,
\begin{equation}
  c\mu^2\sinh a=\frac{\mu^2}{4s}\,c^2\frac{\sinh a}{a}
  =\frac{\mu^2}{4s}\bigl[1+O(h^{-2})\bigr],\qquad \cosh a-1=O(h^{-2}).
\end{equation}
By Eq.~\eqref{eq:classicalexcess}, $\mathbb{E}[s+\mu^2/(4s)]\le\mathbb{E}|\mu|+h\le b+h$. Thus $\mathbb{E}[\mu^2/(4s)]=O(b)$ for all $r$, and $\operatorname{Tr} N\le\mathbb{E}|\mu|+h+O(b/h^2)=\mathbb{E}|\mu|+O(b^{1/3})$. Division by $b$ and Eq.~\eqref{eq:ell} give Eq.~\eqref{eq:window}.

(ii) By Eq.~\eqref{eq:ell}, $\mu$ has mean $br$ and variance $s_r^2=b(1-r^2)/2$. Each of the $2b$ independent spin components has magnitude at most one after centering. Equation~\eqref{eq:absoluteMomentGaussian} with $n=2b$, $a=br$ and $M=1$ therefore gives $\mathbb{E}|\mu|=\mathbb{E}|br+s_r Z|+O(1)$ uniformly in $r$, with $Z\sim\mathcal N(0,1)$.
Since $\partial_s\mathbb{E}|br+sZ|=\sqrt{2/\pi}\,e^{-b^2r^2/(2s^2)}$ for $s>0$, replacing $s_r$ by $s_0=\sqrt{b/2}$ increases the expectation by at most $\sqrt{b/\pi}\,r^2 e^{-br^2}=O(b^{-1/2})$.
Integrating the Gaussian density gives $\mathbb{E}|br+s_0 Z|=\sqrt b\,\mathcal G(r\sqrt b)$. Thus $\ell_b(r)=\mathcal G(r\sqrt b)/\sqrt b+O(b^{-1})$, and Eq.~\eqref{eq:window} gives Eq.~\eqref{eq:crossSM}.
For bounded $\tilde r=r\sqrt b$, $1/\mathcal E(r)=1+O(b^{-1})$, so Eq.~\eqref{eq:swapcov} gives $\inf_{\mathcal M_b}\tfrac12\operatorname{Tr}\mathcal{Q}-1=g_b(r)+O(b^{-1})$.
\end{proof}

At $r=0$, Eq.~\eqref{eq:swapmatrices} gives $\mathcal{B}=\openone_2/2$, so that the normalized currents $X_\alpha=\sqrt2 J_\alpha$ have $\sigma_K=2\sqrt{\langle(S_z^A+S_z^B)^2\rangle}=\sqrt2$. The fluctuation cost $\sigma_K/\sqrt{2\pi b}$ in Eq.~\eqref{eq:sqrtbQ} therefore agrees with $\mathcal G(0)/\sqrt b=1/\sqrt{\pi b}$.
In the window $|r|\lesssim b^{-1/2}$, the intrinsic cost $1/\mathcal E(r)-1=r^2/3+O(r^4)$ is $O(b^{-1})$.
The leading contribution to the excess above the classical TUR comes from the added noise, $g_b(r)/\mathcal E(r)$, of order $b^{-1/2}$.
For $|r|\sqrt b\gg1$, $\mathcal G(r\sqrt b)/\sqrt b\simeq |r|$, the mean-commutator bound.

Equation~\eqref{eq:worstcase} shows that, over all input states, tailoring the measurement to the state improves the optimal worst-case scaling of the excess noise per collision from $b^{-1/3}$ to $b^{-1/2}$. We now examine whether knowing $r$ offers the same advantage for $b$ copies of $\varrho=(\openone/2+rS_z)^{\otimes2}$ with a fixed polarization axis. The adaptive meter used to prove Eq.~\eqref{eq:window} requires no knowledge of $r$ and satisfies $\operatorname{Tr} N/b\le\ell_b(r)+O(b^{-2/3})$ uniformly for $|r|<1$. Using the expansion of $\ell_b(r)$ above and $\mathcal G(t)-|t|\le e^{-t^2}/\sqrt\pi$, we obtain $\sup_{|r|<1}[\operatorname{Tr} N/b-|r|]\le 1/\sqrt{\pi b}+O(b^{-2/3})$. At $r=0$, Eq.~\eqref{eq:ell} gives the matching lower bound $g_b(0)\ge\ell_b(0)\sim1/\sqrt{\pi b}$. Thus the optimal worst-case rate and its leading coefficient are the same whether or not $r$ is known.

\emph{Resolving the total spin.}
To obtain a numerical upper bound on $g_b(r)$ at finite $b$, we now allow the meter in each total-spin sector $j$ to depend on the polarization $r$.
In the rotated frame of Sec.~\ref{sec:swap}, measuring $j$ first leaves both currents unchanged, since $\mathcal S^2$ commutes with $\mathcal S_x$ and $\mathcal S_y$. In sector $j$, denote conditional means by $\langle\cdot\rangle_j$ and write $m$ for the eigenvalue of $\mathcal S_z$. Let $n_j$ be the sum of the added noise variances in sector $j$. For $j=0$ report zero, so $n_0=0$. For $j=1,2$ the measurements of Sec.~\ref{sec:swap} give $n_j=\langle|m|\rangle_j$. For $j\ge3$ use the two-step meter of Eq.~\eqref{eq:twostep} without measuring $\mathcal S_z$. Summing the odd and even terms as in Eq.~\eqref{eq:exactgauss}, now with $\langle\mathcal S_y^2\rangle_j=[j(j+1)-M_j]/2$, gives
\begin{equation}
  n_j=s_j+M_j\sinh a_j+\frac{j(j+1)-M_j}{2}(\cosh a_j-1),\qquad
  M_j=\langle m^2\rangle_j,\quad s_j=\frac{\sqrt{M_j}}2,\quad a_j=\frac1{4s_j}.
  \label{eq:spinsector}
\end{equation}
Here $s_j$ minimizes the leading terms $s_j+M_j/(4s_j)$.

With $p=(1+r)/2$, the joint probability of $j,m$ is $d_jp^{b+m}(1-p)^{b-m}$, where $d_j=\binom{2b}{b-j}-\binom{2b}{b-j-1}$ is the spin multiplicity.
Averaging over the spin sectors gives $g_b\le\sum_j\Pr(j)n_j/b$. For $b=10$, measuring five blocks of two collisions independently gives a second upper bound, $g_{10}\le g_2$. The green curve in Fig.~\ref{fig:swap}(b) shows the tighter of the two resulting upper bounds on $(1+g_b)/\mathcal E(r)$.

\emph{Convergence at fixed nonzero polarization.}
For fixed $0<|r|<1$, Eq.~\eqref{eq:crossSM} gives $g_b\to|r|$. Equation~\eqref{eq:swapcov} then yields
\begin{equation}
  \lim_{b\to\infty}\inf_{\mathcal M_b}\tfrac12\operatorname{Tr}\mathcal{Q}=\frac{1+|r|}{\mathcal E(r)}=\frac{\nu}{1-e^{-\nu}} ,
  \label{eq:fixedr}
\end{equation}
which attains the lower bound in Eq.~\eqref{eq:twoLevel} with $\kappa=\nu=2\operatorname{artanh}|r|$. At finite $b$, the optimal mean TUR ratio exceeds this limit by $[g_b(r)-|r|]/\mathcal E(r)$.
The $O(b^{-2/3})$ remainder in Eq.~\eqref{eq:crossSM} leaves the decay rate of this excess undetermined.

By symmetry it suffices to take $0<r<1$. Only negative values of $m$ contribute to $\ell_b-r=\mathbb{E}(|m|-m)/b$. When all $2b$ spins point down, $m=-b$ and $(|m|-m)/b=2$. This event alone gives $\ell_b-r\ge2[(1-r)/2]^{2b}$.

To bound $g_b-r$ from above, write $w=x_1+i x_2$. In the rotated frame, the two first-moment conditions in Eq.~\eqref{eq:unbiased} combine into $\int wM=\mathcal S_+$. Naimark compression then gives $H=\int |w|^2M\succeq\mathcal S_+\mathcal S_-$. Since $\mathcal S_+\mathcal S_-=\mathcal S_x^2+\mathcal S_y^2+\mathcal S_z$, we have $\operatorname{Tr} N-br=\langle H-\mathcal S_+\mathcal S_-\rangle$.

Resolve $j$ as above and report zero for $j=0$. In each copy of a spin-$j$ multiplet with $j>0$, set $n=2j$, $|k\rangle=|j,j-k\rangle$ and $a_k=\sqrt{k(n+1-k)}$, so $\mathcal S_+=\sum_{k=1}^n a_k|k-1\rangle\langle k|$. The populations fall as $\Pr(k\mid j)\propto\lambda^k$ with $\lambda=(1-r)/(1+r)<1$. We therefore aim to suppress the excess second moment on the most populated levels while reproducing $\mathcal S_+$ exactly throughout the multiplet.

Let $K=\lfloor n/20\rfloor$, $R=n^2/4$, $P_0=1$ and $P_k=\prod_{\ell=1}^k a_\ell^2$. The coefficients $c_k=w^k/\sqrt{P_k}$ satisfy $a_kc_k=wc_{k-1}$ for $1\le k\le n$, matching the action of $\mathcal S_+$ on adjacent levels. Since $|c_k|^2=x^k/P_k$ for $x=|w|^2$, we seek a nonnegative radial weight $f$ on $[0,R]$ with normalized moments
\begin{equation}
  1-2^{-K}\le h_k\equiv\frac1{P_k}\int_0^R x^k f(x)\,dx\le1,\qquad 0\le k\le K .
  \label{eq:radialmoments}
\end{equation}
For any such $f$, extend the sequence $(h_k)_{k=0}^{K}$ by zero for $k>K$. To correct the first moment, we reserve at least a fraction $\eta_k=\min(1,2^{k-K})$ of the weight of $|k\rangle$. For $w=\sqrt x\,e^{i\phi}$ with $0\le x\le R$ and $0\le\phi<2\pi$, take
\begin{equation}
  M_0=|u_w\rangle\langle u_w|f(x)\,dx\,\frac{d\phi}{2\pi},\qquad
  |u_w\rangle=\sum_{k<K}\sqrt{\frac{1-\eta_k}{P_k}}\,w^k|k\rangle .
  \label{eq:radialpovm}
\end{equation}
Write $D=\openone-\int M_0$, $T=\mathcal S_+-\int w M_0$ and $H_0=\int |w|^2M_0$. Integrating over $\phi$ leaves only the entries
\begin{equation}
  \begin{aligned}
  \delta_k\equiv D_{kk}&=1-(1-\eta_k)h_k,\qquad (H_0)_{kk}=a_{k+1}^2(1-\eta_k)h_{k+1}\le a_{k+1}^2,\\
  T_{k-1,k}&=a_k\bigl[1-\sqrt{(1-\eta_{k-1})(1-\eta_k)}\,h_k\bigr]\le a_k \delta_k .
  \end{aligned}
  \label{eq:radialresidual}
\end{equation}
Thus $H_0\preceq\mathcal S_+\mathcal S_-$ and $0\le T_{k-1,k}\le n \delta_k$. The choice of $\eta_k$ ensures that $\eta_k\le \delta_k\le\eta_k+2^{-K}$ and hence $\delta_{k+1}\le3\delta_k$.

To restore normalization and enforce $\int wM=\mathcal S_+$, add a measurement on a circle,
\begin{equation}
  M_1(d\phi)=\left[D+\frac{e^{-i\phi}T+e^{i\phi}T^\dagger}{4n}\right]\frac{d\phi}{2\pi},
  \qquad w=4n e^{i\phi}.
  \label{eq:circlepovm}
\end{equation}
The sum of the off-diagonal magnitudes in row $k$ is at most $(\delta_k+\delta_{k+1})/4\le \delta_k$, with $\delta_{n+1}=0$. The matrix in brackets is therefore positive semidefinite by diagonal dominance. Since $\int M_1=D$ and $\int wM_1=T$, the full POVM is normalized and unbiased in every state. In each spin sector, its second moment $H$ satisfies $H-\mathcal S_+\mathcal S_-\preceq H-H_0=16n^2D$.

Splitting the geometric distribution at $k=K/2$ gives $\langle D\rangle_j\le2\mathbb{E}(\eta_k\mid j)\le2(2^{-K/2}+\lambda^{K/2})$. Also $j\ge m$, so Hoeffding's inequality applied to Eq.~\eqref{eq:ell} gives $\Pr(j<br/2)\le e^{-br^2/4}$. For $j\ge br/2$, $K\ge br/20-1$ and $\lambda\le e^{-2r}$ give $\langle D\rangle_j=O(e^{-c_* br^2})$ with $c_*=(\ln 2)/40$. Since $D\preceq\openone$, averaging over the spin sectors gives $\sum_{j>0}\Pr(j)\langle D\rangle_j=O(e^{-c_* br^2})$.

\emph{Radial moments.}
It remains to construct a nonnegative radial weight $f$ satisfying Eq.~\eqref{eq:radialmoments}. For $K=0$ take $f=0$. For $K\ge1$, we choose $f$ so that integration by parts generates the ratios $P_k/P_{k-1}=k(n+1-k)$. The series $f(x)=n!\sum_{\ell\ge0}(-x)^\ell/[\ell!(n+1+\ell)!]$ solves $xf''+(n+2)f'+f=0$ with $f(0)=1/(n+1)$. Thus $Y=x^{(n+2)/2}f$ satisfies $x^2Y''=[n(n+2)/4-x]Y$. Since $Y,Y'>0$ near zero, both stay positive up to $R$. Integrating $(x^{n+2}f')'=-x^{n+1}f$ gives $-f'(x)=\int_0^1t^{n+1}f(tx)\,dt$, so $f$ decreases and $-f'\ge f/(n+2)$. Hence $(n+1)f(R)\le e^{-R/(n+2)}\le e^{-n/5}$ for $n\ge20$.
Multiplying the equation for $f$ by $x^k$ and integrating by parts gives, with $h_{-1}=1$,
\begin{equation}
  h_{k-1}-h_k=\frac{R^k}{P_k}\bigl[(n+1-k)f(R)+Rf'(R)\bigr],\qquad 0\le k\le K .
  \label{eq:radialrecurrence}
\end{equation}
Since $Y'(R)>0$, we have $0\le-Rf'(R)\le(n+2)f(R)/2$. Thus the bracket lies between zero and $e^{-n/5}$ for $k\le n/20$. Using $P_\ell\ge(3n/4)^\ell\ell!$ for $\ell\le K$ gives
\begin{equation}
  0\le1-h_k\le e^{-n/5}\sum_{\ell=0}^K\frac{(n/3)^\ell}{\ell!}
  \le 4^K e^{-n/5+n/12}\le2^{-K},
  \label{eq:radialerror}
\end{equation}
where in the penultimate step we multiply each summand by $4^{K-\ell}\ge1$ and extend the sum to infinity. This proves Eq.~\eqref{eq:radialmoments}.

Averaging the sector bound $\langle H-\mathcal S_+\mathcal S_-\rangle_j\le16n^2\langle D\rangle_j$ over $j$ and using $n=2j\le2b$ gives $0\le g_b-r\le\operatorname{Tr} N/b-r\le64b\sum_{j>0}\Pr(j)\langle D\rangle_j=O(b e^{-c_* br^2})$. Equation~\eqref{eq:crossSM} also gives $g_b-r\le e^{-br^2}/\sqrt{\pi b}+O(b^{-2/3})$. To retain the $b^{-1/2}$ prefactor of the Gaussian term, we bound any excess over it using $\min\{b^{-2/3},b e^{-c_* br^2}\}\le (b^{-2/3})^{9/10}(b e^{-c_* br^2})^{1/10}=b^{-1/2}e^{-c_* br^2/10}$. Combining the resulting upper bound with $g_b\ge\ell_b$ and the contribution from $m=-b$, we obtain, for absolute constants $c,C>0$,
\begin{equation}
  2\left(\frac{1-r}{2}\right)^{2b}\le\ell_b(r)-r\le g_b(r)-r\le C b^{-1/2}e^{-cbr^2}.
  \label{eq:spinexponential}
\end{equation}

Let $b_{\min}$ be the smallest block size for which the excess added noise per collision $g_b(r)-|r|$ is at most $\varepsilon>0$. The corresponding tolerance for the optimal mean TUR ratio is $\varepsilon/\mathcal E(r)$. At fixed $0<|r|<1$, the two bounds in Eq.~\eqref{eq:spinexponential} give $b_{\min}=\Theta_r(\log(1/\varepsilon))$. At $r=0$, the excess noise is also the excess above the classical TUR, and Eqs.~\eqref{eq:ell} and~\eqref{eq:crossSM} give $b_{\min}\sim1/(\pi\varepsilon^2)$.

\subsection{Scale \texorpdfstring{$\sigma_K$}{sigma K} of the finite-block correction}
\label{sec:scale}

To determine whether $L,V$ and $\Omega$ fix the block size needed to approach the classical TUR, consider two spin-$s$ carriers ($s>0$, $d=2s+1$) at the maximally mixed reference $\rho=\openone/d^2$. We compare the partial swap $U_\theta=e^{-i\theta P}$ with $\sin\theta=2/d$ and the reflection $U_{\mathrm{ref}}=\openone-2|o\rangle\langle o|$, where $P$ interchanges the spins and $|o\rangle$ is their singlet. Write $v_0=\langle D_\alpha^2\rangle=2s(s+1)/3=(d^2-1)/6$.

For the partial swap, Eq.~\eqref{eq:partialswap} holds for any spin since $PD_\alpha P=-D_\alpha$. Thus $\langle J_\alpha^2\rangle=4v_0/d^2$ and $-i[J_x,J_y]=(4/d^2)(S_z^A+S_z^B)$ has variance $16v_0/d^4$.
For the reflection, let $|u_\alpha\rangle=D_\alpha|o\rangle=-2S_\alpha^A|o\rangle$. Each spin in the singlet is maximally mixed, so $\langle u_\alpha|u_\beta\rangle=2v_0\delta_{\alpha\beta}$. Equation~\eqref{eq:Jdef} gives $J_\alpha=|u_\alpha\rangle\langle o|+|o\rangle\langle u_\alpha|$. Hence $\langle J_\alpha^2\rangle=4v_0/d^2$ again, while $-i[J_x,J_y]=-i(|u_x\rangle\langle u_y|-|u_y\rangle\langle u_x|)$ has just two nonzero eigenvalues, $\pm2v_0$.

Both collisions therefore give $V=\mathcal{B}=v\openone_2$ with $v=4v_0/d^2$ and $\Omega=0$ for the transverse pair. Rotational invariance makes the response of the three spin components proportional to the identity, so Eq.~\eqref{eq:FD} gives $L=\mathcal{B}/2$ in both cases.
With $X_\alpha=J_\alpha/\sqrt v$ and $K=-i[X_x,X_y]$,
\begin{equation}
  \sigma_{K,\theta}^2=\frac{16v_0}{d^4v^2}=\frac1{v_0},\qquad \sigma_{K,\mathrm{ref}}^2=\frac{2(2v_0)^2}{d^2v^2}=\frac{d^2}{2}.
  \label{eq:sigmaKvals}
\end{equation}
By Eq.~\eqref{eq:sqrtbQ}, the minimum block sizes that bring $\tfrac12\operatorname{Tr}\mathcal{Q}$ within $\varepsilon$ of unity satisfy, at fixed $d$,
\begin{equation}
  \lim_{\varepsilon\to0}\frac{b_{\min,\mathrm{ref}}}{b_{\min,\theta}}
  =\frac{\sigma_{K,\mathrm{ref}}^2}{\sigma_{K,\theta}^2}
  =\frac{d^2(d^2-1)}{12}.
  \label{eq:blockratio}
\end{equation}
The ratio is six for spin one and grows without bound with the spin. Thus even collisions with identical $L,V$ and $\Omega$ can require arbitrarily different block sizes to approach the classical TUR to the same accuracy.

\section{Precision limits far from equilibrium at arbitrary dissipation}
\label{sec:finite}

In Eq.~\eqref{eq:ratiofinite} the TUR ratio is the normalized variance multiplied by $f^2/(2\Sigma)$. This factor tends to one near equilibrium but can depart from one when the current responds nonlinearly to the force.
A single current can be measured projectively without added noise. We therefore examine whether the entropy production alone places a positive lower bound on $\operatorname{Var}(J)/\langle J\rangle^2$.

\subsection{Current fluctuations at fixed entropy production}
\label{sec:cyclic}

We seek a collision that transfers one unit of charge with probability approaching one as the carrier dimension grows.

Let each carrier have the charge $Q=\sum_{n=0}^{d-1}n\,|n\rangle\langle n|$, and let the affinities be $f/2$ for $A$ and $-f/2$ for $B$, with $f>0$: the states are diagonal, with populations $\gamma_A(n)=e^{-fn/2}/\mathcal Z$ and $\gamma_B(n)=e^{-f(d-1-n)/2}/\mathcal Z$, where $\mathcal Z=\sum_{k=0}^{d-1}e^{-fk/2}$.
In the sector of total charge $s=n_A+n_B$ the values of $n_A$ range from $n_s^{-}=\max(0,s-d+1)$ to $n_s^{+}=\min(d-1,s)$.
Let $U$ increase $n_A$ by one for $n_A<n_s^{+}$ and map $n_s^{+}$ back to $n_s^{-}$, keeping $s$ fixed.
This cyclic permutation of the basis states $|n_A,n_B\rangle$ is unitary and conserves $Q^{A}+Q^{B}$.
The transferred charge $J=U^{\dagger}Q^{A}U-Q^{A}$ is diagonal in this basis. It equals $1$ on all configurations except those at the upper endpoint, where it equals $-(w_s-1)$ with $w_s=n_s^{+}-n_s^{-}+1\le d$.
This return occurs exactly when $n_A=d-1$ or $n_B=0$, with probability
\begin{equation}
  P_{\mathrm{top}}=2\gamma_{\mathrm{e}}-\gamma_{\mathrm{e}}^{2},\qquad\gamma_{\mathrm{e}}=e^{-f(d-1)/2}/\mathcal Z\le e^{-f(d-1)/2}.
  \label{eq:top-probability}
\end{equation}
Therefore
\begin{equation}
  0<1-\langle J\rangle\le d\,P_{\mathrm{top}},\qquad\operatorname{Var}(J)\le\bigl\langle(J-1)^{2}\bigr\rangle\le d^{2}P_{\mathrm{top}},\qquad\Sigma=f\,\langle J\rangle ,
  \label{eq:jmoments}
\end{equation}
the last equality being Eq.~\eqref{eq:entropy}.
Fix $\Sigma_0>0$. By Eq.~\eqref{eq:top-probability}, $d^2P_{\mathrm{top}}\le 2d^2e^{-\Sigma_0(d-1)/2}\to0$ uniformly for $f\ge\Sigma_0$ as $d\to\infty$.

At $f=\Sigma_0$ we have $f\langle J\rangle<\Sigma_0$, while at $f=2\Sigma_0$ the mean transfer exceeds $1/2$ for sufficiently large $d$, giving $f\langle J\rangle>\Sigma_0$. By continuity there is an $f_d\in(\Sigma_0,2\Sigma_0)$ such that $f_d\langle J\rangle=\Sigma_0$.
For every $\Sigma_0>0$, therefore, there are carriers of dimension $d$, Gibbs states of a single charge, and charge-conserving collisions such that, as $d\to\infty$,
\begin{equation}
  \Sigma=\Sigma_0,\qquad\langle J\rangle\to1,\qquad\frac{\operatorname{Var}(J)}{\langle J\rangle^{2}}\to0 ,
  \label{eq:cyclic}
\end{equation}
and no function $c(\Sigma)>0$ satisfies $\operatorname{Var}(J)\ge c(\Sigma)\langle J\rangle^{2}$ for all conserving collisions of Gibbs carriers.

For $\Sigma_0=1$ the ratio $\mathcal{Q}=\Sigma\operatorname{Var}(J)/(2\langle J\rangle^{2})$ equals $0.38$, $2.2\times10^{-3}$, and $7.6\times10^{-7}$ for $d=4$, $16$, and $32$.

With complex conjugation as the time-reversal operation $\Theta$, the time-reversed evolution of this real permutation is $\Theta U^\dagger\Theta^{-1}=U^\dagger$. It differs from $U$ in sectors containing more than two configurations.
We now apply $U^\dagger$ to the same input states at $f=f_d$.
The configuration $\left(n_A,n_B\right)=\left(0,d-1\right)$ has probability $\mathcal Z^{-2}\geq\left(1-e^{-\Sigma_0/2}\right)^2$ because $f_d\geq\Sigma_0$.
On this configuration $U^\dagger$ transfers $d-1$ units to $A$, and on every other configuration it transfers at least $-1$.
The reverse mean transfer thus satisfies $j_-\geq d\left(1-e^{-\Sigma_0/2}\right)^2-1$, so the inverse collision dissipates $\Sigma_-=f_dj_-\to\infty$ along the sequence of Eq.~\eqref{eq:cyclic}.
The forward process can therefore approach a deterministic current at fixed $\Sigma_0$ even as its inverse becomes increasingly dissipative.

\subsection{General bound from forward and reverse collisions}
\label{sec:fwdrev}

Motivated by this asymmetry and by hysteretic uncertainty relations~\cite{ProesmansHorowitz2019}, we take a general conserving collision $U$ and its inverse $U^\dagger$ as the forward and reverse collisions on the same incoming state $\rho_{\bm f}$.
Write $\varrho_1=U\rho_{\bm f}U^{\dagger}$, $\varrho_2=\rho_{\bm f}$, and $\bar\varrho=(\varrho_1+\varrho_2)/2$.
The forward and reverse currents are $J_{+,\alpha}=U^{\dagger}Q^{A}_\alpha U-Q^{A}_\alpha$ and $J_{-,\alpha}=UQ^{A}_\alpha U^{\dagger}-Q^{A}_\alpha$, with means $j_{\pm,\alpha}=\operatorname{Tr}(\rho_{\bm f}J_{\pm,\alpha})$.
Since the forward current on the outgoing carriers is $J^{\mathrm{out}}_\alpha=UJ_{+,\alpha}U^{\dagger}=Q^{A}_\alpha-UQ^{A}_\alpha U^{\dagger}=-J_{-,\alpha}$, the same outgoing observable $J^{\mathrm{out}}_\alpha$ has means $j_{+,\alpha}$ in $\varrho_1$ and $-j_{-,\alpha}$ in $\varrho_2$.
By unitary invariance of the relative entropy and Eq.~\eqref{eq:entropy}, the two entropy productions are $\Sigma_+=D(\varrho_1\|\varrho_2)$ and $\Sigma_-=D(\varrho_2\|\varrho_1)$, with $\Sigma_\pm=\bm f\cdot\bm j_\pm$ summed over all driven charges, and the protocol averages satisfy
\begin{equation}
  \bar{\bm j}=\frac{\bm j_++\bm j_-}{2},\qquad \bar\Sigma=\frac{\Sigma_++\Sigma_-}{2}=\bm f\cdot\bar{\bm j}.
  \label{eq:ffavg}
\end{equation}
When $\varrho_1=\varrho_2$, $\bar\Sigma=0$ and $\bar{\bm j}=0$.
With $\delta J_{\pm,\alpha}=J_{\pm,\alpha}-j_{\pm,\alpha}\openone$, each protocol has the intrinsic covariance matrix $V_\pm$ and the matrix of mean commutators $\Omega_\pm$, given by $(V_\pm)_{\alpha\beta}+i(\Omega_\pm)_{\alpha\beta}=\operatorname{Tr}(\rho_{\bm f}\,\delta J_{\pm,\alpha}\,\delta J_{\pm,\beta})$, and we set $\bar V=(V_++V_-)/2$.
If only a subset of driven currents is read out, $\bar{\bm j}$, $\bar V$, and $\Omega_\pm$ refer to the measured components while $\bar\Sigma$ remains the full mean entropy production.
Separate unbiased joint measurements on independent blocks of $b$ collisions per protocol return outcomes $\bm x_\pm$ with $\langle\bm x_\pm\rangle=b\bm j_\pm$ and average covariance $\overline{\operatorname{Cov}(\bm x)}=[\operatorname{Cov}(\bm x_+)+\operatorname{Cov}(\bm x_-)]/2$.

\begin{theorem}[Forward and reverse collisions at finite force]
\label{thm:fwdrev}
Consider finite-dimensional carriers, a full-rank input state $\rho_{\bm f}$, a conserving collision $U$, and its inverse $U^{\dagger}$ acting on the same state, with $\bar\Sigma>0$, and let $y_\Sigma>0$ solve $y_\Sigma\tanh y_\Sigma=\bar\Sigma/2$.
For any real weight $W\succeq0$ and unbiased joint measurements on separate blocks of $b$ collisions,
\begin{equation}
  \frac{1}{b}\operatorname{Tr}\bigl[W\,\overline{\operatorname{Cov}(\bm x)}\bigr]\ge\operatorname{Tr}(W\bar V)+\frac{\bigl\|\sqrt W\,\Omega_+\sqrt W\bigr\|_1+\bigl\|\sqrt W\,\Omega_-\sqrt W\bigr\|_1}{2},
  \label{eq:ffnoise}
\end{equation}
and the intrinsic covariance satisfies
\begin{equation}
  \bar V\succeq\frac{\bar{\bm j}\bar{\bm j}^{\mathsf{T}}}{\sinh^2 y_\Sigma}.
  \label{eq:ffchain}
\end{equation}
The inequality in Eq.~\eqref{eq:ffchain} is strict in every direction $\bm c$ with $\bm c\cdot\bm J^{\mathrm{out}}\ne0$, but the coefficient $\sinh^{-2}y_\Sigma$ is optimal over all finite dimensions at each $\bar\Sigma>0$.
\end{theorem}

Taking the weighted trace of Eq.~\eqref{eq:ffchain} and substituting the result into Eq.~\eqref{eq:ffnoise} gives Eq.~\eqref{eq:finiteTUR} of the main text.
The factor $\sinh^{-2}y_\Sigma$ appears in the exchange fluctuation theorem bound~\cite{Timpanaro2019}, which also bounds the change of an observable's mean between two quantum states~\cite{Salazar2024}.

\begin{proof}
Applying Theorem~\ref{thm:lower} to each protocol and averaging gives Eq.~\eqref{eq:ffnoise}. For fixed $W\succeq0$, the collective meters of Theorem~\ref{thm:attain} approach its right-hand side as $b\to\infty$.

To prove Eq.~\eqref{eq:ffchain}, let $\bm c\in\mathbb R^{m}$ and set $\mathcal A=\bm c\cdot\bm J^{\mathrm{out}}$, $a=\operatorname{Tr}(\bar\varrho\mathcal A)$, and $d_{\bm c}=\bm c\cdot\bar{\bm j}$.
If $d_{\bm c}=0$, $\bm c^{\mathsf{T}}\bar V\bm c\ge0$ holds trivially, so assume $d_{\bm c}\ne0$.
Because $\mathcal A$ has means $a+d_{\bm c}$ in $\varrho_1$ and $a-d_{\bm c}$ in $\varrho_2$, one has $\operatorname{Tr}[(\varrho_1-\varrho_2)(\mathcal A-a\openone)]=2d_{\bm c}$ and $\operatorname{Tr}[\bar\varrho(\mathcal A-a\openone)^{2}]=\bm c^{\mathsf{T}}\bar V\bm c+d_{\bm c}^{2}$.
Let $\mathcal A=\sum_k a_k P_k$ be its spectral decomposition, with nonzero orthogonal projectors $P_k$.
Since $\varrho_1$ and $\varrho_2$ have full rank, $p_k=\operatorname{Tr}(\varrho_1 P_k)>0$ and $q_k=\operatorname{Tr}(\varrho_2 P_k)>0$. Set $m_k=(p_k+q_k)/2$ and $u_k=|p_k-q_k|/(p_k+q_k)\in[0,1)$.
The two distributions have different means, so at least one $u_k$ is nonzero. Thus $0<\bar w\equiv\sum_k m_k u_k^{2}<1$, and the Cauchy--Schwarz inequality gives
\begin{equation}
  4d_{\bm c}^{2}=\Bigl[\sum_k(p_k-q_k)(a_k-a)\Bigr]^{2}\le\Bigl[\sum_k\frac{(p_k-q_k)^{2}}{p_k+q_k}\Bigr]\Bigl[\sum_k(p_k+q_k)(a_k-a)^{2}\Bigr]=4\bar w\,\bigl(\bm c^{\mathsf{T}}\bar V\bm c+d_{\bm c}^{2}\bigr),
\end{equation}
so that $\bm c^{\mathsf{T}}\bar V\bm c\ge[(1-\bar w)/\bar w]\,d_{\bm c}^{2}$.
Data processing of $D(\varrho_1\|\varrho_2)$ and $D(\varrho_2\|\varrho_1)$ under the projective measurement $\{P_k\}$ and Jensen's inequality give
\begin{equation}
  \bar\Sigma\ge\frac12\sum_k(p_k-q_k)\ln\frac{p_k}{q_k}=\sum_k m_k\,\psi(u_k^{2})\ge\psi(\bar w),\qquad \psi(w)=2\sqrt w\,\operatorname{artanh}\sqrt w=\sum_{n=0}^{\infty}\frac{2}{2n+1}\,w^{n+1},
  \label{eq:ffjensen}
\end{equation}
since $\psi$ has positive Taylor coefficients and is therefore strictly increasing and strictly convex on $[0,1)$.
Setting $\tanh y=\sqrt{\bar w}$ with $y>0$ yields $y\tanh y=\psi(\bar w)/2\le\bar\Sigma/2=y_\Sigma\tanh y_\Sigma$, hence $y\le y_\Sigma$. Then $(1-\bar w)/\bar w=\sinh^{-2}y\ge\sinh^{-2}y_\Sigma$, which proves $\bm c^{\mathsf{T}}\bar V\bm c\ge d_{\bm c}^{2}/\sinh^{2}y_\Sigma$.

\emph{Strictness.} Let $\mathcal A\ne0$. With $Q_{\bm c}=\sum_\alpha c_\alpha Q_\alpha$, the difference $\mathcal A=Q_{\bm c}^A-UQ_{\bm c}^AU^\dagger$ is traceless and has eigenvalues of both signs. It also vanishes on the top eigenspace of $Q_{\bm c}^A+Q_{\bm c}^B$, since $U$ preserves this space and $Q_{\bm c}^A$ is constant there.
For $d_{\bm c}=0$, full rank gives positive variance. For $d_{\bm c}\ne0$, equality in Cauchy--Schwarz would require $a_k-a$ to be proportional to $(p_k-q_k)/(p_k+q_k)$, and equality in Jensen's inequality would require all $u_k$ to coincide. This allows at most two distinct eigenvalues, a contradiction.

\emph{Optimality of the coefficient.} Use the carriers of Sec.~\ref{sec:cyclic} and swap adjacent configurations in pairs starting at the lower end of each total-charge sector. In sectors of odd size the unpaired upper endpoint stays fixed. Thus $U=U^\dagger$ and the probability of $J=0$ is $\epsilon_d\le P_{\mathrm{top}}\le2e^{-f(d-1)/2}$. Within each pair the probabilities of $J=1$ and $J=-1$ have ratio $e^f$, giving $j_d=(1-\epsilon_d)\tanh(f/2)$, $\langle J^2\rangle=1-\epsilon_d$ and $\bar\Sigma=fj_d$.

Fix $\bar\Sigma=\Sigma_0>0$ and let $f_0\tanh(f_0/2)=\Sigma_0$, so $f_0=2y_\Sigma$. On $[f_0,2f_0]$, $fj_d$ converges uniformly to the strictly increasing function $f\tanh(f/2)$ and is at most $\Sigma_0$ at $f_0$. By continuity, for all sufficiently large $d$ there is $f_d$ in this interval with $f_dj_d=\Sigma_0$, and $f_d\to f_0$. Hence
\begin{equation}
  \frac{\operatorname{Var}(J)}{j_d^2}=\frac{1}{(1-\epsilon_d)\tanh^2(f_d/2)}-1
  \;\longrightarrow\;\frac{1}{\sinh^2 y_\Sigma}.\qedhere
\end{equation}
\end{proof}

To take the near-equilibrium limit, drive only the measured charges and set $\bm f=t\bm v$ with $\bm v\ne0$. As $t\to0$, $U\rho U^{\dagger}=\rho$ and $J_{-,\alpha}=-UJ_{+,\alpha}U^{\dagger}$ give $V_\pm\to V$ and $\Omega_\pm\to\Omega$, so the readout term of Eq.~\eqref{eq:ffnoise} recovers $\|\sqrt W\,\Omega\sqrt W\|_1$. Meanwhile the reverse Onsager matrix is $L^{\mathsf{T}}$, giving $\bar{\bm j}=\tfrac12\mathcal{B}\bm f+O(|\bm f|^{2})$ and $\sinh^{2}y_\Sigma=\bar\Sigma/2+O(|\bm f|^{4})=\tfrac14\bm f^{\mathsf{T}}\mathcal{B}\bm f+O(|\bm f|^{3})$, so Eq.~\eqref{eq:ffchain} tends to $V\succeq(\mathcal{B}\bm v\bm v^{\mathsf{T}}\mathcal{B})/(\bm v^{\mathsf{T}}\mathcal{B}\bm v)$.
Varying $\bm v$ recovers only the classical intrinsic bound $V\succeq\mathcal{B}$, or $\tilde V\succeq\openone$.
For a rotating pair this misses the factor $(\nu/2)\coth(\nu/2)$ in Eq.~\eqref{eq:JpmSM}.

In the cyclic construction of Sec.~\ref{sec:cyclic}, $\Sigma_+=\Sigma_0$ stays fixed while $\Sigma_-=f_dj_-\to\infty$, so $\bar\Sigma\to\infty$ and $\sinh^{-2}y_\Sigma\to0$.
For a self-inverse collision up to a phase, $U^{2}=e^{i\phi}\openone$, the forward and reverse current operators coincide, $\bar{\bm j}=\bm j_+$, $\bar V=V_+$, $\Omega_-=\Omega_+$, $\bar\Sigma=\Sigma_+$, and Theorem~\ref{thm:fwdrev} applies to the forward experiment alone.

\subsection{Spin exchange at any entropy production}
\label{sec:spinFA}

For two spin-$1/2$ carriers, complete exchange $U=P$ is self-inverse and gives $\bm J=\bm D=\bm S^{B}-\bm S^{A}$ for all three spin components, as in Sec.~\ref{sec:swap}.
We now allow arbitrary forces. At fixed entropy production and mean polarization, we determine the optimal precision for the two transverse currents and the input states that achieve it, both for one collision and in the collective limit.

Every full-rank state of a spin $1/2$ is a Gibbs state of the spin components: the Bloch vector $\bm s$ corresponds to the affinities $\bm\lambda=-2\bm s/\mathcal E(|\bm s|)$, with $\mathcal E(t)=t/\operatorname{artanh} t$ and $\mathcal E(0)=1$.
The input states are thus all product states with Bloch vectors $|\bm s_A|,|\bm s_B|<1$ for $A$ and $B$, and $\bm f=\bm\lambda_A-\bm\lambda_B=2[\bm s_B/\mathcal E(|\bm s_B|)-\bm s_A/\mathcal E(|\bm s_A|)]$.
The collision conserves the mean polarization $(\bm s_A+\bm s_B)/2=\langle\bm S^{A}+\bm S^{B}\rangle$. Write this vector as $r\bm e_z$, with $r$ its magnitude and $\bm e_z$ arbitrary at $r=0$. We parametrize the input states by
\begin{equation}
  \bm s_A=r\,\bm e_z-\bm d,\qquad\bm s_B=r\,\bm e_z+\bm d,\qquad\bm d=j\,\bm n+z\,\bm e_z,\qquad\bm n\perp\bm e_z,\ |\bm n|=1,\ j\ge0,
  \label{eq:sources}
\end{equation}
with $0\le r<1$.
As $\bm d\to0$ at fixed $r$, the states in Eq.~\eqref{eq:sources} approach the reference state of Eq.~\eqref{eq:family} with $\bm\lambda=-2\operatorname{artanh}(r)\bm e_z$.

For any allowed $\bm d$, the three-component mean current is $\langle\bm J\rangle=(\bm s_B-\bm s_A)/2=\bm d$.
From $S_\alpha S_\beta=\tfrac14\delta_{\alpha\beta}+\tfrac i2\epsilon_{\alpha\beta\gamma}S_\gamma$ and the independence of the carriers, $\langle D_\alpha D_\beta\rangle=\tfrac12\delta_{\alpha\beta}-\tfrac14(s_{A,\alpha}s_{B,\beta}+s_{A,\beta}s_{B,\alpha})+\tfrac i4\epsilon_{\alpha\beta\gamma}(s_{A,\gamma}+s_{B,\gamma})$.
We use $\bm j$, $V$, and $\Omega$ for the transverse pair $(J_x,J_y)$, with the sign of the second current reversed relative to Sec.~\ref{sec:swap}.
For $\alpha,\beta\in\{x,y\}$, Eq.~\eqref{eq:sources} gives $\langle D_\alpha D_\beta\rangle=\tfrac12\delta_{\alpha\beta}+\tfrac12j^{2}n_\alpha n_\beta+\tfrac i2r\,\epsilon_{\alpha\beta z}$. Projecting the mean onto the $xy$ plane and subtracting $j_\alpha j_\beta$ from the transverse second moments, we obtain
\begin{equation}
  \bm j=j\,\bm n,\qquad V=\frac12\bigl(\openone_2-j^{2}\,\bm n\bm n^{\mathsf{T}}\bigr),\qquad\Omega_{xy}=\frac r2.
  \label{eq:spinV}
\end{equation}
Applying Eq.~\eqref{eq:entropy} to all three spin components gives the total entropy production
\begin{equation}
  \Sigma=\bm f\cdot\langle\bm J\rangle=2\Bigl[\frac{\bm s_B}{\mathcal E(|\bm s_B|)}-\frac{\bm s_A}{\mathcal E(|\bm s_A|)}\Bigr]\cdot\bm d .
  \label{eq:spinSigma}
\end{equation}

The longitudinal component $z$ enters the entropy production but drops out of the transverse current moments in Eq.~\eqref{eq:spinV}. Let $u=|\bm d|^{2}=j^{2}+z^{2}$ and $R=\sqrt{r^{2}+j^{2}}$.
To minimize $\Sigma$ over $z$ at fixed $j$ and $r$, let $u_0=r^{2}+u$ and $v_0=rz$, so that $|\bm s_B|^{2}=u_0+2v_0$, $|\bm s_A|^{2}=u_0-2v_0$, $\bm s_B\cdot\bm d=u+v_0$, and $\bm s_A\cdot\bm d=v_0-u$.
With $g(x)=\operatorname{artanh}\sqrt x/\sqrt x=\sum_{n\ge0}x^{n}/(2n+1)$ for $x\in[0,1)$ and $g(0)=1$, Eq.~\eqref{eq:spinSigma} becomes
\begin{equation}
  \frac{\Sigma}{2}=u\,[g(x_+)+g(x_-)]+v_0\,[g(x_+)-g(x_-)],\qquad x_\pm=u_0\pm2v_0 .
\end{equation}
The function $g$ is strictly increasing and convex because its power series has positive coefficients, so $v_0[g(x_+)-g(x_-)]\ge0$. Jensen's inequality then gives
\begin{equation}
  \frac{\Sigma}{2}\;\ge\;u\,[g(x_+)+g(x_-)]\;\ge\;2u\,g(u_0)=\frac{2u}{\mathcal E(\sqrt{r^{2}+u})}.
  \label{eq:convexEnvelope}
\end{equation}
Both inequalities in Eq.~\eqref{eq:convexEnvelope} become equalities when $rz=0$, since then $x_+=x_-$. For $rz\ne0$, the term $v_0[g(x_+)-g(x_-)]$ is strictly positive.
The function $4u\,g(r^2+u)$ increases strictly from zero to infinity on $[0,1-r^2)$. Since $u=j^2+z^2\ge j^2$, we obtain
\begin{equation}
  \Sigma\;\ge\;\frac{4u}{\mathcal E(\sqrt{r^{2}+u})}\;\ge\;\frac{4\,j^{2}}{\mathcal E(R)}.
  \label{eq:envelope}
\end{equation}
For a given transverse current $j$ and polarization $r$, the entropy production has its unique minimum at $z=0$.
If we prescribe $\Sigma>0$ instead of $j$, Eq.~\eqref{eq:envelope} gives $j^2\le u\le j_\Sigma^2$, where $j_\Sigma\in(0,\sqrt{1-r^{2}})$ is the unique solution of
\begin{equation}
  \Sigma=\frac{4\,j_\Sigma^{2}}{\mathcal E(R_\Sigma)},\qquad R_\Sigma=\sqrt{r^{2}+j_\Sigma^{2}} .
  \label{eq:pSigma}
\end{equation}

An unbiased joint measurement on $b$ collisions gives the estimate $\bm x/b$ of the mean transverse current $\bm j$.
For every input state with entropy production $\Sigma>0$ per collision and $j>0$, Theorem~\ref{thm:lower} with $W=\openone$ and Eq.~\eqref{eq:spinV} give the following bound on $b$ times the relative mean-square error,
\begin{equation}
  \frac{\operatorname{Tr}\operatorname{Cov}(\bm x)}{b\,|\bm j|^{2}}\;\ge\;\frac{\operatorname{Tr} V+2|\Omega_{xy}|}{j^{2}}=\frac{1+r}{j^{2}}-\frac12\;\ge\;\frac{1+r}{j_\Sigma^{2}}-\frac12 ,
  \label{eq:FI}
\end{equation}
where the last step uses $j\le j_\Sigma$.
For $z=0$ and $j=j_\Sigma$, both Bloch vectors have length $R_\Sigma<1$, and Eqs.~\eqref{eq:envelope} and~\eqref{eq:pSigma} give the prescribed entropy production $\Sigma$. Applying Theorem~\ref{thm:attain} with $G_\alpha=\delta J_\alpha$ to these input states attains the last bound in Eq.~\eqref{eq:FI} as $b\to\infty$.
For the intrinsic fluctuations, that is, with $\operatorname{Tr} V$ in place of $\operatorname{Tr}\operatorname{Cov}(\bm x)/b$, the same argument gives $1/j_\Sigma^{2}-\tfrac12$, attained by the same input states, so that the readout adds $r/j_\Sigma^{2}$ to the bound.

For $j>0$, we define the TUR ratio for the two transverse currents by $\bar{\mathcal{Q}}=\Sigma\,\operatorname{Tr}\operatorname{Cov}(\bm x)/(4bj^2)$.
Multiplying the bounds for the joint measurement and the intrinsic fluctuations by $\Sigma/4=j_\Sigma^{2}/\mathcal E(R_\Sigma)$ gives
\begin{equation}
  \bar{\mathcal{Q}}\;\ge\;\frac{1+r-j_\Sigma^{2}/2}{\mathcal E(R_\Sigma)},\qquad\text{whereas}\qquad\frac{\Sigma\,\operatorname{Tr} V}{4|\bm j|^{2}}\;\ge\;\frac{1-j_\Sigma^{2}/2}{\mathcal E(R_\Sigma)}.
  \label{eq:frontierSM}
\end{equation}
With $R=R_\Sigma$, Eq.~\eqref{eq:pSigma} reads $\Sigma=4(R^{2}-r^{2})\operatorname{artanh} R/R$, and the first inequality in Eq.~\eqref{eq:frontierSM} is Eq.~\eqref{eq:frontier} of the main text.
The difference between the two bounds is the readout cost $r/\mathcal E(R_\Sigma)$, positive for every $r>0$ and $\Sigma>0$.
For spins at $r=1/2$, Fig.~\ref{fig:swap}(c) of the main text shows this cost as the vertical gap between the solid curve (joint measurement) and the dashed curve (intrinsic fluctuations).
At any fixed $r$, $j_\Sigma\to0$ and $R_\Sigma\to r$ as $\Sigma\to0$. Along the optimal family $z=0$, Eq.~\eqref{eq:pSigma} gives $\bar{\mathcal{Q}}=\operatorname{Tr}\operatorname{Cov}(\bm x)/[b\,\mathcal E(R_\Sigma)]$. For a fixed meter, this ratio tends to $\tfrac12\operatorname{Tr}\mathcal{Q}$, since $\mathcal{B}=\tfrac12\mathcal E(r)\,\openone_2$ at the reference by Eq.~\eqref{eq:swapmatrices}. The two bounds in Eq.~\eqref{eq:frontierSM} tend to $(1+r)/\mathcal E(r)=\nu/(1-e^{-\nu})$ and $1/\mathcal E(r)=(\nu/2)\coth(\nu/2)$, respectively, with $\nu=2\operatorname{artanh} r$. These limits recover the optimal joint measurement cost in Eq.~\eqref{eq:fixedr} and the intrinsic contribution from Eq.~\eqref{eq:swapmatrices}, with both equal to unity at $r=0$ by continuity.
As $\Sigma\to\infty$, the Bloch vectors of the optimal input states approach unit length, $R_\Sigma\to1$. The mean transverse current therefore saturates, $j_\Sigma^{2}=R_\Sigma^{2}-r^{2}\to1-r^{2}$, while $\operatorname{Tr} V=1-j_\Sigma^{2}/2\to(1+r^{2})/2$. Since $\mathcal E(R_\Sigma)=4j_\Sigma^{2}/\Sigma$, both bounds grow linearly with $\Sigma$,
\begin{equation}
  \frac{1+r-j_\Sigma^{2}/2}{\mathcal E(R_\Sigma)}\sim\frac{(1+r)\Sigma}{8(1-r)},\qquad
  \frac{1-j_\Sigma^{2}/2}{\mathcal E(R_\Sigma)}\sim\frac{(1+r^2)\Sigma}{8(1-r^2)}.
  \label{eq:spinefficiencylimit}
\end{equation}
The ratio of the first bound to the second tends to $(1+r)^2/(1+r^2)$, or $9/5$ at $r=1/2$.

\emph{One collision.}
We first fix the input state and minimize $\operatorname{Tr} N$. The meter may be calibrated to the state, including the direction $\bm n$ of the transverse current. For $K=-i[J_x,J_y]=S_z^A+S_z^B$, the operator $\sqrt\varrho K\sqrt\varrho$ is the difference of the two rank-one operators formed from $\sqrt\varrho|\uparrow\uparrow\rangle$ and $\sqrt\varrho|\downarrow\downarrow\rangle$. For the inputs in Eq.~\eqref{eq:sources}, Eq.~\eqref{eq:witnessSM} therefore gives
\begin{equation}
  \operatorname{Tr} N\ge\|\sqrt\varrho K\sqrt\varrho\|_1
  =\sqrt{\langle K^2\rangle^2-4|\langle\uparrow\uparrow|\varrho|\downarrow\downarrow\rangle|^2}
  =2\sqrt{u_+u_-},\qquad u_\pm=\frac{1+r^2-z^2\pm j^2}{4}.
\end{equation}
In the rotated frame of Sec.~\ref{sec:swap}, choose the transverse axes parallel and perpendicular to $\bm n$. The populations of $|t_1\rangle$ and $|t_2\rangle$ in Eq.~\eqref{eq:povm} are then $u_+$ and $u_-$. The five-outcome measurement adds noise $\operatorname{Tr} N=u_+p_2/p_1+u_-p_1/p_2$, so $p_1/p_2=\sqrt{u_+/u_-}$ attains the bound while preserving unbiasedness in every state.

At fixed $\Sigma$ and $r$, the bound $j^2+z^2\le j_\Sigma^2<1+r^2$ implies $(1+r^2-z^2)/j^2\ge(1+r^2)/j_\Sigma^2$. Thus $z=0$ and $j=j_\Sigma$ minimize both $\operatorname{Tr} N/j^2$ and $\operatorname{Tr} V/j^2$. The minimum TUR ratio for one collision is
\begin{equation}
  \bar{\mathcal{Q}}_1^\star=\frac{1-j_\Sigma^2/2+\kappa_1}{\mathcal E(R_\Sigma)},\qquad
  \kappa_1=\frac12\sqrt{(1+r^2)^2-j_\Sigma^4}.
  \label{eq:singlefrontier}
\end{equation}
As $\Sigma\to0$, $\kappa_1\to(1+r^2)/2=g_1$. To compare the one-collision optimum with the collective optimum $\bar{\mathcal{Q}}_\infty^\star$ in Eq.~\eqref{eq:frontierSM} as $\Sigma\to\infty$, use $\kappa_1^2-r^2=(1-R_\Sigma^2)(1-r^2+j_\Sigma^2)/4$. This gives
\begin{equation}
  0\le\bar{\mathcal{Q}}_1^\star-\bar{\mathcal{Q}}_\infty^\star
  =\frac{\kappa_1-r}{\mathcal E(R_\Sigma)}
  \le\frac{\sqrt{1-R_\Sigma^2}}{\sqrt2\,\mathcal E(R_\Sigma)}\longrightarrow0 .
\end{equation}
Thus the gap vanishes even though both optima diverge.

\section{Bosonic quadratures under linear collisions}
\label{sec:bosons}

In spin exchange, the optimal precision depends on the driving and generally requires collective measurements. We turn to bosonic quadratures to examine which of these features follow from noncommutativity alone.

\subsection{Exact relations at any force}
\label{sec:exact}

Each carrier consists of $n$ modes with quadratures $\bm R=(q_1,p_1,\dots,q_n,p_n)$,
\begin{equation}
  [R_\alpha,R_\beta]=i\hbar\,\Xi_{\alpha\beta},\qquad\Xi=\bigoplus_{k=1}^{n}\mathbb{J},\qquad\mathcal H=\frac12\,\bm R^{\mathsf{T}}G_H\bm R,
  \label{eq:quadratures}
\end{equation}
where $\mathbb{J}=\bigl(\begin{smallmatrix}0&1\\-1&0\end{smallmatrix}\bigr)$ is the standard symplectic matrix and $G_H\succ0$ is a real symmetric matrix.
For polynomials in the quadratures we work on the Schwartz space of the modes~\cite{Holevo2011}.
The charges are the $2n$ quadratures, which do not commute, and the energy $\mathcal H$, whose transfer is not measured.
The two reservoirs have the same temperature $T$ and arbitrary affinities $\bm\lambda_A,\bm\lambda_B\in\mathbb R^{2n}$ for the quadratures,
\begin{equation}
  \gamma_X\propto\exp\bigl(-\mathcal H_X/k_{\mathrm{B}} T-\bm\lambda_X\cdot\bm R_X\bigr)\qquad(X=A,B),\qquad\varrho=\gamma_A\otimes\gamma_B,\qquad\bm f=\bm\lambda_A-\bm\lambda_B .
  \label{eq:bosgibbs}
\end{equation}
Completing the square gives $\mathcal H/k_{\mathrm{B}} T+\bm\lambda\cdot\bm R=(\bm R-\bm d)^{\mathsf{T}}G_H(\bm R-\bm d)/2k_{\mathrm{B}} T+\text{const}$ with $\bm d=-k_{\mathrm{B}} T\,G_H^{-1}\bm\lambda$: the state $\gamma_X$ is the thermal state of $\mathcal H$ displaced by $\bm d_X$.
Hence
\begin{equation}
  \langle\bm R_X\rangle=\bm d_X=-k_{\mathrm{B}} T\,G_H^{-1}\bm\lambda_X,\qquad\frac12\bigl\langle\{\delta R_{X,\alpha},\delta R_{X,\beta}\}\bigr\rangle=\Gamma_{\alpha\beta},
  \label{eq:bosmoments}
\end{equation}
where the covariance matrix $\Gamma$ of the thermal state does not depend on $\bm\lambda_X$.
The states $\gamma_X$ are Gaussian, so all their quadrature moments are finite.

The collision is an energy-preserving symplectic transformation of the relative modes.
With $\bm R_\pm=(\bm R_A\pm\bm R_B)/\sqrt2$,
\begin{equation}
  U^{\dagger}\bm R_+U=\bm R_+,\qquad U^{\dagger}\bm R_-U=S\bm R_-,\qquad S\,\Xi\,S^{\mathsf{T}}=\Xi,\qquad S^{\mathsf{T}}G_HS=G_H ,
  \label{eq:boscollision}
\end{equation}
that is, $U$ is generated by a quadratic Hamiltonian of the relative modes that commutes with $\tfrac12\bm R_-^{\mathsf{T}}G_H\bm R_-$.
It conserves all total quadratures, $\bm R_A+\bm R_B=\sqrt2\,\bm R_+$, and the total energy, $\mathcal H_A+\mathcal H_B=\tfrac12\bm R_+^{\mathsf{T}}G_H\bm R_++\tfrac12\bm R_-^{\mathsf{T}}G_H\bm R_-$.
For one mode of frequency $\omega$, let $a=(q+ip)/\sqrt{2\hbar}$. Then $\mathcal H=\omega(q^{2}+p^{2})/2=\hbar\omega(a^{\dagger}a+\tfrac12)$, $G_H=\omega\,\openone_2$, and
\begin{equation}
  U=\exp\bigl(-i\phi\,a_-^{\dagger}a_-\bigr),\qquad a_-=\frac{a_A-a_B}{\sqrt2},\qquad S=\begin{pmatrix}\cos\phi&\sin\phi\\-\sin\phi&\cos\phi\end{pmatrix},
  \label{eq:onemode}
\end{equation}
a beam-splitter interaction combined with phase shifts, which swaps the two modes for $\phi=\pi$.
For the general $n$-mode collision, the quadrature currents are
\begin{equation}
  \bm J=U^{\dagger}\bm R_AU-\bm R_A=C\,(\bm R_A-\bm R_B),\qquad C=\frac12(S-\openone).
  \label{eq:bosJ}
\end{equation}
Combinations $\bm v\cdot\bm J$ with $C^{\mathsf{T}}\bm v=0$ vanish identically.
We therefore restrict the currents to $(\ker C^{\mathsf{T}})^\perp$. Inverses in current space are taken on this active subspace.

Substituting the displacements in Eq.~\eqref{eq:bosmoments} into Eq.~\eqref{eq:bosJ} gives $\bm j=C(\bm d_A-\bm d_B)=-k_{\mathrm{B}} T\,CG_H^{-1}\bm f$, or
\begin{equation}
  \bm j=L\bm f,\qquad L=\frac12k_{\mathrm{B}} T\,(\openone-S)\,G_H^{-1}.
  \label{eq:bosL}
\end{equation}
This Onsager matrix is not symmetric unless $S=S^{-1}$, and for the one-mode collision~\eqref{eq:onemode} its antisymmetric part is $-k_{\mathrm{B}} T\sin\phi\,\mathbb{J}/2\omega$.
Subtracting the mean in Eq.~\eqref{eq:bosL} from Eq.~\eqref{eq:bosJ} gives $\delta\bm J=C(\delta\bm R_A-\delta\bm R_B)$. The two carriers are independent and have the same covariance $\Gamma$. Since $[R_{A,\alpha}-R_{B,\alpha},R_{A,\beta}-R_{B,\beta}]=2i\hbar\,\Xi_{\alpha\beta}$, we obtain
\begin{equation}
  V=2C\Gamma C^{\mathsf{T}},\qquad[J_\alpha,J_\beta]=2i\,\Omega_{\alpha\beta}\,\openone,\qquad\Omega=\hbar\,C\,\Xi\,C^{\mathsf{T}}.
  \label{eq:bosVOmega}
\end{equation}
Equation~\eqref{eq:boscollision} gives $4\Omega/\hbar=-\Xi S^{-\mathsf{T}}(S^{\mathsf{T}}-\openone)^2$. Since $G_H^{1/2}SG_H^{-1/2}$ is orthogonal, $S$ is diagonalizable over $\mathbb C$, so $\ker\Omega=\ker(S^{\mathsf{T}}-\openone)=\ker C^{\mathsf{T}}$ in the full space. Thus $\Omega$ is nonsingular on the active subspace.

By Eqs.~\eqref{eq:entropy} and \eqref{eq:bosL}, only the symmetric part of $L$ contributes to the entropy production. To relate this part to the current fluctuations, we evaluate the Kubo--Mori covariance.
For either carrier, Duhamel's formula~\eqref{eq:duhamel} and Eq.~\eqref{eq:bosmoments} give $\langle\delta R_{X,\alpha},\delta R_{X,\beta}\rangle_{\mathrm{KM}}=-\partial d_{X,\alpha}/\partial\lambda_{X,\beta}=k_{\mathrm{B}} T(G_H^{-1})_{\alpha\beta}$ at every displacement.
Independence of the carriers and Eq.~\eqref{eq:bosJ} therefore give $\mathcal{B}=2k_{\mathrm{B}} T\,C G_H^{-1}C^{\mathsf{T}}$.
Since $S^{\mathsf{T}}G_HS=G_H$ implies $SG_H^{-1}S^{\mathsf{T}}=G_H^{-1}$, comparison with Eq.~\eqref{eq:bosL} gives
\begin{equation}
  \Sigma\equiv D(U\varrho U^{\dagger}\|\varrho)=\bm f\cdot\bm j=\bm f^{\mathsf{T}}L\bm f=\frac12\bm f^{\mathsf{T}}\mathcal{B}\bm f,\qquad \mathcal{B}=L+L^{\mathsf{T}}.
  \label{eq:bosSigma}
\end{equation}
The fluctuation--dissipation relation~\eqref{eq:FD} thus holds at any force, and both remainder terms in Eq.~\eqref{eq:quadratic} vanish.

For the unbounded currents of this section, an unbiased joint measurement is a POVM $M$ such that $\int|\bm x|^{2}\langle\psi|M(d\bm x)|\psi\rangle<\infty$ and $\int x_\alpha\langle\psi|M(d\bm x)|\psi\rangle=\langle\psi|J_\alpha\psi\rangle$ for all vectors $\psi$ of the Schwartz space of the modes.~By polarization the symmetric compression $\mathcal V^\dagger O_\alpha\mathcal V$ agrees with $J_\alpha$ on the Schwartz space. Essential self-adjointness of $J_\alpha$ there implies $\mathcal V^\dagger O_\alpha\mathcal V\subseteq J_\alpha$.
For states $\varrho$ in which the quadratures and the outcomes have finite second moments, $O_\alpha\mathcal V\sqrt\varrho$ and $J_\alpha\sqrt\varrho$ are Hilbert--Schmidt. For $Y_\alpha=(\openone-\mathcal V\mathcal V^\dagger)O_\alpha\mathcal V\sqrt\varrho$, Eq.~\eqref{eq:errors} thus holds in the trace class as $Y_\alpha^\dagger Y_\beta=(O_\alpha\mathcal V\sqrt\varrho)^\dagger(O_\beta\mathcal V\sqrt\varrho)-(J_\alpha\sqrt\varrho)^\dagger(J_\beta\sqrt\varrho)$. With $N=\operatorname{Cov}_\varrho(\bm x)-V^{\varrho}$ as in Eq.~\eqref{eq:covs}, the Gram-matrix and H\"older arguments of Sec.~\ref{sec:lower} apply unchanged.

To evaluate the ratio in Eq.~\eqref{eq:ratiofinite}, let $\bm x$ be the outcome of an unbiased joint measurement on $b$ collisions, $\bm u$ a unit vector, $\bm v=\mathcal{B}^{-1/2}\bm u$, $\bm f=f\bm v$ with any $f>0$, and $x_{\bm v}=\bm v^{\mathsf{T}}\bm x$.
Equation~\eqref{eq:bosSigma} gives $\Sigma=f^2/2$ exactly, so that $\langle x_{\bm v}\rangle=b\Sigma/f=bf/2$.
Hence, with mean and covariance taken in the driven state $\varrho^{\otimes b}$,
\begin{equation}
  \frac{b\,\Sigma\,\operatorname{Var}(x_{\bm v})}{2\langle x_{\bm v}\rangle^{2}}=\bm u^{\mathsf{T}}\mathcal{Q}\,\bm u,\qquad\mathcal{Q}=\frac1b\,\mathcal{B}^{-1/2}\operatorname{Cov}(\bm x)\mathcal{B}^{-1/2}.
  \label{eq:bosratio}
\end{equation}
Here $\mathcal{Q}=\mathcal{Q}^\varrho$ in the notation of Eq.~\eqref{eq:ratiofinite}. By Eq.~\eqref{eq:bosVOmega}, $V$ and $\Omega$ are independent of displacement, so the bound in Eq.~\eqref{eq:lowerSM} is the same at every force. Only the added noise can make $\mathcal{Q}$ depend on the displacement.

\subsection{Gaussian joint measurements on single collisions}

Because the commutators of the currents are numbers, they can be canceled by those of an ancilla.

For a real weight $W\succ0$, choose an orthogonal matrix $O_W$ with $O_W\sqrt W\,\Omega\sqrt WO_W^{\mathsf{T}}=\bigoplus_j\mu_j\mathbb{J}$, $\mu_j>0$, and let $\bm J'=O_W\sqrt W\bm J$, so that $[J'_{2j-1},J'_{2j}]=2i\mu_j$ while all other commutators of the $J'_\alpha$ vanish.
For each $j$ take one ancillary mode with quadratures $(q'_j,p'_j)$, $[q'_j,p'_j]=i\hbar$, prepared in the ground state of $q_j'^{2}+p_j'^{2}$, that is, in its vacuum, and define
\begin{equation}
  Z'_{2j-1}=\sqrt{2\mu_j/\hbar}\;q'_j,\qquad Z'_{2j}=-\sqrt{2\mu_j/\hbar}\;p'_j .
  \label{eq:pointers}
\end{equation}
Then $[Z'_{2j-1},Z'_{2j}]=-2i\mu_j$, and the pointers $P'_\alpha=J'_\alpha+Z'_\alpha$ commute with one another.
They are linear in canonical quadratures, so that their Weyl operators commute as well and they possess a joint spectral measure.
The corresponding measurement has, in every state with finite second moments of the quadratures, the first-moment operators $J'_\alpha$ and the covariance $\operatorname{Cov}(\bm J')+\bigoplus_j\mu_j\openone_2$, because the ancillary means vanish and the vacuum variances are $\hbar/2$.
If $\bm x'$ is the joint reading of the pointers, reporting $(O_W\sqrt W)^{-1}\bm x'$ gives an unbiased joint measurement of $\bm J$ with the state-independent noise per collision
\begin{equation}
  N_1=(O_W\sqrt W)^{-1}\Bigl(\bigoplus_j\mu_j\openone_2\Bigr)(O_W\sqrt W)^{-\mathsf{T}}=W^{-1/2}\,\bigl|\,i\sqrt W\,\Omega\sqrt W\,\bigr|\,W^{-1/2},
  \label{eq:bosN}
\end{equation}
where $|A|=\sqrt{A^{\dagger}A}$ is the matrix modulus and the second form uses $|i\mu\mathbb{J}|=\mu\,\openone_2$.
Its weighted trace is $\operatorname{Tr}(WN_1)=2\sum_j\mu_j=\|\sqrt W\Omega\sqrt W\|_1$.
Thus for $W\succ0$ the Gaussian meter attains the bound in Eq.~\eqref{eq:priceSM} on a single collision.
For $b$ identically prepared pairs, let $\bm x$ be the sum of the independent readings. Then $\operatorname{Cov}_{\varrho^{\otimes b}}(\bm x)=b(V^{\varrho}+N_1)$ and $N=bN_1$. Together with the lower bound of Theorem~\ref{thm:lower}, this gives
\begin{equation}
  \inf_{\mathcal M_b}\frac1b\operatorname{Tr}(WN)=\bigl\|\sqrt W\,\Omega\sqrt W\bigr\|_1
  \label{eq:attainable}
\end{equation}
for every $b$, in every state with finite second moments of the quadratures.
For singular $W\succeq0$, Eq.~\eqref{eq:attainable} follows by applying Eq.~\eqref{eq:bosN} to $W+\epsilon\openone$ and letting $\epsilon\downarrow0$, since $\operatorname{Tr}(WN)\le\operatorname{Tr}[(W+\epsilon\openone)N]$. For a rank-one weight on a single canonical pair, the infimum is zero and cannot be attained because $\det(N/b)\ge\Omega_{12}^2>0$.

For $W\succ0$, the rescaled pairs $\sqrt{\hbar/(2\mu_j)}\,(J'_{2j-1},J'_{2j})$ are canonical quadratures. One can therefore measure the pointers by heterodyne detection~\cite{ArthursKelly1965,YuenShapiro1980} on these modes. This change of modes may require squeezing.
A balanced beam splitter mixes each mode with a vacuum ancilla. Homodyne detection of $q$ at one output and $p$ at the other gives the two pointers after rescaling.
In the Schr\"odinger picture, the outgoing quadratures enter through $U\bm JU^{\dagger}=CS^{-1}\sqrt2\,\bm R_-$.
The measurement requires a phase reference, and its settings depend on $W$ and $S$ but not on the unknown displacements.
In the original current coordinates the ancillary contribution is $\bm Z=(O_W\sqrt W)^{-1}\bm Z'=A\bm R_{\mathrm{a}}$, where $\bm R_{\mathrm{a}}$ collects the canonical ancillary quadratures with symplectic matrix $\Xi_{\mathrm{a}}$. By Eq.~\eqref{eq:pointers}, $A$ is invertible and $(\hbar/2)A\Xi_{\mathrm{a}}A^{\mathsf{T}}=-\Omega$. An ancillary state with zero mean and covariance $V_{\mathrm{a}}$ adds noise $N=AV_{\mathrm{a}}A^{\mathsf{T}}$, so the vacuum gives $N_1=(\hbar/2)AA^{\mathsf{T}}$ in Eq.~\eqref{eq:bosN}.

Conversely, for any real symmetric $N$ with $N-i\Omega\succeq0$, set $V_{\mathrm{a}}=A^{-1}NA^{-\mathsf{T}}$. Then $V_{\mathrm{a}}+i(\hbar/2)\Xi_{\mathrm{a}}=A^{-1}(N-i\Omega)A^{-\mathsf{T}}\succeq0$, so a centered Gaussian ancillary state with this covariance exists~\cite{Holevo2011}. Thus Eq.~\eqref{eq:gramSM} characterizes the attainable noise on a single collision.

To identify the modes that contribute to the currents, we bring $G_H$ to its normal form by a symplectic change of quadratures.
Equation~\eqref{eq:boscollision} gives $S\Xi G_H=\Xi S^{-\mathsf{T}}G_H=\Xi G_HS$.
In normal coordinates, $(\Xi G_H)^2=-\bigoplus_k\omega_k^2\openone_2$. Since $S$ commutes with this matrix, it can mix only modes of equal frequency. Its action within each frequency subspace is passive and takes the form of independent phase shifts in a suitable basis.
An invertible linear transformation thus groups the active currents into quadrature pairs, one for each nontrivial phase shift.

We now evaluate the intrinsic and readout contributions in Eq.~\eqref{eq:twoLevel} for one such pair at arbitrary force.
For the collision in Eq.~\eqref{eq:onemode} with $\sin(\phi/2)\neq0$ and $\nu=\hbar\omega/k_{\mathrm{B}} T$, one has $CC^{\mathsf{T}}=\tfrac14(2\,\openone-S-S^{\mathsf{T}})=\sin^{2}(\phi/2)\,\openone_2$, $C$ commutes with $\Xi=\mathbb{J}$, and $\Gamma=\tfrac\hbar2\coth(\nu/2)\,\openone_2$, so that Eqs.~\eqref{eq:bosL}, \eqref{eq:bosVOmega} and \eqref{eq:bosSigma} give
\begin{equation}
  V=\hbar\sin^{2}\frac\phi2\,\coth\frac\nu2\;\openone_2,\qquad\Omega=\hbar\sin^{2}\frac\phi2\;\mathbb{J},\qquad \mathcal{B}=\frac{2k_{\mathrm{B}} T\sin^{2}(\phi/2)}{\omega}\,\openone_2,
  \label{eq:bosthermal}
\end{equation}
and hence $\tilde{V}=(\nu/2)\coth(\nu/2)\,\openone_2$ and $\tilde{\Omega}=(\nu/2)\,\mathbb{J}$.
For the charges $(q,p)$, Eqs.~\eqref{eq:onemode} and~\eqref{eq:bosJ} give $J_1+iJ_2=\sqrt{\hbar}\,(e^{-i\phi}-1)a_-$, which lowers the energy by $\hbar\omega$. Choosing $-p$ as the second charge reverses the sign of $J_2$ and hence of $\tilde\Omega_{12}$. For this choice, $J_1+iJ_2=\sqrt{\hbar}\,(e^{i\phi}-1)a_-^\dagger$ raises the energy by $\hbar\omega$, and $\tilde\Omega_{12}=-\nu/2$ as in Eq.~\eqref{eq:JpmSM}.

The unbiased joint measurement of Eq.~\eqref{eq:bosN} with $W=\openone$ has, at any $\bm f$ and for $b=1$,
\begin{equation}
  \mathcal{Q}=\Bigl(\frac\nu2\coth\frac\nu2+\frac\nu2\Bigr)\openone_2=\frac{\nu}{1-e^{-\nu}}\;\openone_2 .
  \label{eq:zeros}
\end{equation}
Multiplying the two terms in Eq.~\eqref{eq:zeros} by $k_{\mathrm{B}} T$ gives the thermal mean energy $\hbar\omega(\bar n+\tfrac12)$, with $\bar n=(e^\nu-1)^{-1}$, and the vacuum noise $\hbar\omega/2$ of the auxiliary mode.
By Eq.~\eqref{eq:lowerSM} with $W=\openone_2$ and Eq.~\eqref{eq:bosthermal}, every unbiased joint measurement on any number of collisions satisfies $\lambda_{\max}(\mathcal{Q})\ge\tfrac12\operatorname{Tr}\mathcal{Q}\ge\nu/(1-e^{-\nu})$. The Gaussian meter attains both bounds on a single collision, as Eq.~\eqref{eq:zeros} shows.
Since $N_1$, $V$ and $\mathcal{B}$ are independent of displacement, driving the two quadratures separately with the same meter gives the two diagonal entries of the same $\mathcal{Q}$ by Eq.~\eqref{eq:bosratio}.

To compare a single bosonic mode with spin exchange, we use the ratio $\bar{\mathcal{Q}}=\Sigma\,\operatorname{Tr}\operatorname{Cov}(\bm x)/(4b|\bm j|^2)$ of Sec.~\ref{sec:spinFA}. Equations~\eqref{eq:bosL}, \eqref{eq:bosSigma} and~\eqref{eq:bosthermal} give $|\bm j|^2=(k_{\mathrm{B}} T/\omega)\Sigma$ and hence $\bar{\mathcal{Q}}=\sin^2(\phi/2)\,\operatorname{Tr}\mathcal{Q}/2$ for $\bm j\ne0$.
For complete exchange ($\phi=\pi$), $\bar{\mathcal{Q}}=\tfrac12\operatorname{Tr}\mathcal{Q}$.
The two terms in Eq.~\eqref{eq:zeros} then give the intrinsic and readout contributions to the minimum of $\bar{\mathcal{Q}}$.
At $\nu=\ln 3$, the minimum $\tfrac32\ln 3$ is marked by the blue circle in Fig.~\ref{fig:swap}(b) and the solid bosonic line in Fig.~\ref{fig:swap}(c) of the main text. The cross in (b) and the dashed bosonic line in (c) mark the intrinsic contribution $\ln 3$.

Both lines are horizontal because displacements change neither the current fluctuations nor the commutator. For spin exchange at fixed $r$, both the intrinsic fluctuations $1-j_\Sigma^2/2$ and the response factor $1/\mathcal E(R_\Sigma)$ vary along the optimal family in Eq.~\eqref{eq:frontierSM}.

Since $K_b=2b\,\Omega_{12}\,\openone$ has no fluctuations for a pair of quadrature currents, the two lower bounds in Eq.~\eqref{eq:witnessW} coincide for every $b$. In the reference state for spin exchange (Sec.~\ref{sec:swap}), $\mathcal S_z$ takes values of both signs when $|r|<1$. Equation~\eqref{eq:ell} then gives $g_b(r)\ge\ell_b(r)>|r|$ for every finite $b$.

\section{Application to force sensing and quantum estimation bounds}
\label{sec:estimators}

We use the two carriers as a differential sensor to estimate the affinity difference $\bm f$. A common shift $\bm\zeta$ of the affinities is a nuisance parameter. The input state of a pair is
\begin{equation}
  \rho_{\bm f,\bm\zeta}=\frac{e^{-G_{\bm f,\bm\zeta}}}{\mathcal Z_{\bm f,\bm\zeta}},\qquad G_{\bm f,\bm\zeta}=G_{\bm f}+\bm\zeta\cdot\bm Q^{A+B},
  \label{eq:familyzeta}
\end{equation}
with $G_{\bm f}$ of Eq.~\eqref{eq:family}, that is, with affinities $\bm\lambda+\bm\zeta\pm\bm f/2$ for $A$ and $B$.
We seek an estimator of $\bm f$ that is locally unbiased at the reference $(\bm f,\bm\zeta)=(0,0)$, where $\rho_{0,0}=\rho=\gamma\otimes\gamma$.

\subsection{Locally unbiased force estimates and the Holevo bound}
\label{sec:efficient}

Let $\bm f$ and $\bm\zeta$ vary along the charges $Q_1,\dots,Q_m$.
An estimator $\hat{\bm f}$ obtained by measuring $b$ pairs is locally unbiased at this reference if
\begin{equation}
  \mathbb{E}_0\hat f_\alpha=0,\qquad\partial_{f_\beta}\mathbb{E}_{\bm f,\bm\zeta}\hat f_\alpha\big|_0=\delta_{\alpha\beta},\qquad\partial_{\zeta_\beta}\mathbb{E}_{\bm f,\bm\zeta}\hat f_\alpha\big|_0=0\quad\text{for all }\alpha,\beta.
  \label{eq:lu}
\end{equation}

The measurement is designed at the nominal point, and the derivatives in Eq.~\eqref{eq:lu} are taken with the measurement held fixed.
For a known conserving collision $U$, conjugating any POVM on $b$ outgoing pairs with $U^{\otimes b}$ gives a POVM on the incoming pairs $\rho_{\bm f,\bm\zeta}^{\otimes b}$ with identical outcome probabilities for all $(\bm f,\bm\zeta)$, so optimal estimation of $\bm f$ is independent of $U$ at every $b$.

When the common shift $\bm\zeta$ is known, only the first two conditions in Eq.~\eqref{eq:lu} are required. Take any estimator satisfying them. With probability $1/2$, swap the carriers in every incoming pair before measurement and reverse the sign of the estimate.
By Eq.~\eqref{eq:familyzeta}, the swap reverses $\bm f$ at fixed $\bm\zeta$, so the mean $\bm m(\bm f,\bm\zeta)$ becomes $[\bm m(\bm f,\bm\zeta)-\bm m(-\bm f,\bm\zeta)]/2$.
This preserves the response to $\bm f$ and cancels the response to $\bm\zeta$. The second moments are unchanged because the reference state is invariant under the swap.
Thus, for every $b$, the same covariance matrices are attainable at the reference whether or not $\bm\zeta$ is known.

\emph{Symmetric logarithmic derivatives of the Gibbs family.}
We assume that the centered charges $\delta Q_\alpha=Q_\alpha-\operatorname{Tr}(\gamma Q_\alpha)$ are linearly independent and span a subspace invariant under the evolution generated by $-\ln\gamma$ on one carrier. Denote their symmetrized, Kubo--Mori, and complex covariance matrices in $\gamma$ by $S^{Q}\succ0$, $K^{Q}\succ0$, and $Z^{Q}$, respectively, with $\operatorname{Re} Z^{Q}=S^{Q}$.
In an eigenbasis of $\gamma$ with eigenvalues $p_i$, Duhamel's formula gives $(\partial_{\lambda_\alpha}\gamma)_{ij}=-\Lambda(p_i,p_j)(\delta Q_\alpha)_{ij}$.
The symmetric logarithmic derivative (SLD) $\ell^{Q}_\alpha$, defined by $\partial_{\lambda_\alpha}\gamma=\tfrac12\{\gamma,\ell^{Q}_\alpha\}$, is therefore
\begin{equation}
  (\ell^{Q}_\alpha)_{ij}=-\frac{2\Lambda(p_i,p_j)}{p_i+p_j}\,(\delta Q_\alpha)_{ij}=-\mathcal E(|t_{ij}|)\,(\delta Q_\alpha)_{ij},\qquad t_{ij}=\frac{p_i-p_j}{p_i+p_j},
  \label{eq:sldQ}
\end{equation}
with $\mathcal E(t)=t/\operatorname{artanh} t$.
The matrix unit $|i\rangle\langle j|$ is an eigenoperator of $\operatorname{ad}_{-\ln\gamma}$ with eigenvalue $s_{ij}=\ln(p_j/p_i)$. Since $t_{ij}=-\tanh(s_{ij}/2)$, the factor $\mathcal E(|t_{ij}|)$ in Eq.~\eqref{eq:sldQ} is $2\tanh(s_{ij}/2)/s_{ij}$, with value $1$ at $s_{ij}=0$.
The complex span of the $\delta Q_\alpha$ is invariant under $\operatorname{ad}_{-\ln\gamma}$ and hence under its spectral functions. Equation~\eqref{eq:sldQ} therefore places each $\ell_\alpha^Q$ in this span. Since the SLDs are Hermitian, their expansion coefficients are real, so $\ell^{Q}_\alpha=-\sum_\beta C_{\alpha\beta}\delta Q_\beta$.
With the inner product $\langle\mathcal O,\mathcal O'\rangle_\gamma=\operatorname{Re}\operatorname{Tr}(\gamma\mathcal O\mathcal O')$, $\langle\ell^{Q}_\alpha,\delta Q_\beta\rangle_\gamma=-K^{Q}_{\alpha\beta}$, which gives $CS^{Q}=K^{Q}$.
For one pair, $\mathcal L_{f_\alpha}=\tfrac12(\ell^{Q,A}_\alpha-\ell^{Q,B}_\alpha)=\tfrac12(C\bm D)_\alpha$ and $\mathcal L_{\zeta_\alpha}=\ell^{Q,A}_\alpha+\ell^{Q,B}_\alpha=-(C\,\delta\bm Q^{A+B})_\alpha$.
Independence of the identical carriers gives $\operatorname{Tr}(\rho D_\alpha D_\beta)=2Z^{Q}_{\alpha\beta}$ and $\operatorname{Tr}(\rho D_\alpha\delta Q^{A+B}_\beta)=0$, so the SLD Fisher block between $\bm f$ and $\bm\zeta$ vanishes, and
\begin{equation}
  \mathcal L_{f_\alpha}=\frac12\sum_\beta\bigl[K^{Q}(S^{Q})^{-1}\bigr]_{\alpha\beta}\,D_\beta,\qquad F^{\mathrm{SLD}}=\frac12K^{Q}(S^{Q})^{-1}K^{Q}.
  \label{eq:sldGibbs}
\end{equation}
Here $F^{\mathrm{SLD}}$ is the SLD Fisher matrix of $\bm f$.

\emph{Holevo bound.}
In finite dimensions, write $\rho_b=\rho^{\otimes b}$ and $\dot\rho_\beta=\partial_{f_\beta}\rho_{\bm f,\bm\zeta}^{\otimes b}|_0$. By the assumption on the centered charges, the complex span $\mathcal C$ of the $D_\alpha^{(b)}$ is invariant under $\operatorname{ad}_{-\ln\rho_b}$. Hence $\rho_b^s\mathcal C\rho_b^{-s}=\mathcal C$, and Duhamel's formula~\eqref{eq:duhamel} and independence give
\begin{equation}
  \dot\rho_\beta=\tfrac12\int_0^1\rho_b^s D_\beta^{(b)}\rho_b^{1-s}\,ds\in\mathcal C\rho_b,\qquad
  \operatorname{Tr}(D_\alpha^{(b)}\dot\rho_\beta)=bK^Q_{\alpha\beta}.
  \label{eq:forcespan}
\end{equation}
Since $K^Q$ is invertible, the $\dot\rho_\beta$ span $\mathcal C\rho_b$. The local unbiasedness conditions~\eqref{eq:lu} involve only the first-moment operators $G_\alpha=\int\hat f_\alpha M(d\hat{\bm f})$ of the estimator. By Eq.~\eqref{eq:forcespan} and antisymmetry under exchange, $\bm P=(bK^Q)^{-1}\bm D^{(b)}$ satisfies these conditions. Any admissible Hermitian operator $G_\alpha$ has the same response $\delta_{\alpha\beta}$ to $f_\beta$ as $P_\alpha$, so $\operatorname{Tr}[(G_\alpha-P_\alpha)\dot\rho_\beta]=0$ for all $\beta$. As $P_\beta\rho_b\in\mathcal C\rho_b$, it follows that $\operatorname{Tr}[\rho_b(G_\alpha-P_\alpha)P_\beta]=0$. Thus $Z^G=Z^P+Z^{G-P}$ in the notation of Eq.~\eqref{eq:hW}. The triangle inequality and the argument of Eq.~\eqref{eq:Sbound} applied to $Z^{G-P}\succeq0$ give $h_W(Z^G)\ge h_W(Z^P)$ for every real $W\succeq0$, so $\bm P$ minimizes the Holevo functional. For the first-moment operators $G_\alpha$, Eq.~\eqref{eq:gramSM} gives $\operatorname{Cov}_0(\hat{\bm f})\succeq Z^G\succeq Z^P$, hence the covariance bound~\cite{Holevo2011,SuzukiYangHayashi2020},
\begin{equation}
  b\,\operatorname{Cov}_0(\hat{\bm f})\succeq Z_f^{\mathrm{eff}}\equiv2\,(K^{Q})^{-1}Z^{Q}(K^{Q})^{-1}.
  \label{eq:holevo}
\end{equation}

For the quadratures of Sec.~\ref{sec:bosons}, an orthogonal change of modes concentrates the force dependence in $\bm D^{(b)}/\sqrt{2b}$, independent of the remaining modes. By Eq.~\eqref{eq:bosmoments}, these quadratures have mean $\sqrt{b/2}\,K^Q\bm f$ and complex covariance $Z^Q$. Equation~\eqref{eq:holevo} then follows from the local covariance bound for a Gaussian shift~\cite{Holevo2011}.

\subsection{Entropy production under complete exchange and sensing bounds}
\label{sec:force}

For the same incoming states, different conserving collisions can produce different amounts of entropy while allowing the same optimal precision for force estimation. We compare their entropy production with that of complete exchange.
With $K^{Q}$ and $Z^{Q}$ of Sec.~\ref{sec:efficient}, define
\begin{equation}
  F^{\mathrm{KM}}=\frac12K^{Q},\qquad\Sigma_{\mathrm{ex}}(\bm f,\bm\zeta)=D\bigl(\rho_{-\bm f,\bm\zeta}\big\|\rho_{\bm f,\bm\zeta}\bigr),\qquad
  \tilde{V}_{\mathrm{ex}}+i\tilde{\Omega}_{\mathrm{ex}}=(K^{Q})^{-1/2}Z^{Q}(K^{Q})^{-1/2}.
  \label{eq:exdefs}
\end{equation}
By Eq.~\eqref{eq:duhamel}, $\partial_{f_\alpha}\rho_{\bm f,0}|_{0}=\int_0^1d\mu\,\rho^{\mu}(D_\alpha/2)\rho^{1-\mu}$, so $D_\alpha/2$ is the Kubo--Mori logarithmic derivative of the state with respect to $f_\alpha$. Independence of the two carriers gives $\langle D_\alpha,D_\beta\rangle_{\mathrm{KM}}=2K^{Q}_{\alpha\beta}$. Thus $F^{\mathrm{KM}}$ is the Kubo--Mori Fisher matrix of $\bm f$, with $D(\rho_{\bm f,0}\|\rho)=\tfrac12\bm f^{\mathsf{T}}F^{\mathrm{KM}}\bm f+O(|\bm f|^{3})$.

Complete exchange, with $U=P$ the swap of the two carriers, maps $Q_\alpha^{A}$ to $Q_\alpha^{B}$ and $G_{\bm f,\bm\zeta}$ to $G_{-\bm f,\bm\zeta}=G_{\bm f,\bm\zeta}+\bm f\cdot\bm D$.
Its currents are $J_\alpha=D_\alpha$, with $\mathcal{B}=2K^{Q}=4F^{\mathrm{KM}}$, $V+i\Omega=2Z^{Q}$, $L=K^{Q}$ by Eq.~\eqref{eq:response}, $\tilde{V}=\tilde{V}_{\mathrm{ex}}$, and $\tilde{\Omega}=\tilde{\Omega}_{\mathrm{ex}}$.
Writing $\rho_{\bm f,\bm\zeta}=\gamma_+\otimes\gamma_-$, we have $P\rho_{\bm f,\bm\zeta}P=\gamma_-\otimes\gamma_+=\rho_{-\bm f,\bm\zeta}$. By additivity of the relative entropy, $\Sigma_{\mathrm{ex}}=D(\gamma_-\|\gamma_+)+D(\gamma_+\|\gamma_-)=\operatorname{Tr}(\rho_{\bm f,\bm\zeta}\,\bm f\cdot\bm D)$ for all $(\bm f,\bm\zeta)$. At any fixed $\bm\zeta$, reversing $\bm f$ interchanges the two relative entropies, so their sum is even in $\bm f$. Using this symmetry and $\mathcal{B}=4F^{\mathrm{KM}}$ in Eq.~\eqref{eq:quadratic}, we obtain $\Sigma_{\mathrm{ex}}(\bm f,\bm\zeta)=2\bm f^{\mathsf{T}}F^{\mathrm{KM}}\bm f+O(|\bm f|^{4})$, with $F^{\mathrm{KM}}$ evaluated at $(\bm 0,\bm\zeta)$.

\emph{A collision followed by a swap.}
If $U$ conserves the total charges, so does $PU$. By Eq.~\eqref{eq:Jdef}, $\bm J(PU)=U^\dagger\bm Q^B U-\bm Q^A=\bm D-\bm J(U)$.
Applying Eq.~\eqref{eq:entropy}, using unitary invariance of relative entropy, and comparing terms quadratic in $\bm f$, we obtain
\begin{equation}
  \Sigma_{\mathrm{ex}}-\Sigma_U=\Sigma_{PU}=D\bigl(U\rho_{\bm f,\bm\zeta}U^{\dagger}\big\|\rho_{-\bm f,\bm\zeta}\bigr)\ge0,\qquad 4F^{\mathrm{KM}}-\mathcal{B}_U=\mathcal{B}_{PU}\succeq0.
  \label{eq:Bex}
\end{equation}
For $\bm f=t\bm v$ with $t\ne0$, $\Sigma_{PU}=0$ exactly when $PU$ commutes with $\ln\rho_{\bm f,\bm\zeta}$.
By Eq.~\eqref{eq:familyzeta} and conservation, this is equivalent to $[PU,\bm v\cdot\bm D]=0$, or $J_{\bm v}(PU)=0$.
Since $J_{\bm v}(PU)$ is centered at the full-rank reference, it vanishes if and only if its Kubo--Mori variance $\bm v^{\mathsf{T}}\mathcal{B}_{PU}\bm v$ vanishes.
Thus equality to second order or at one nonzero force along $\bm v$ requires $U$ to exchange the charge $\bm v\cdot\bm Q$ completely, $J_{\bm v}(U)=\bm v\cdot\bm D$. Equality then holds for every $t$.

We use the matrix $F^{\mathrm{KM}}$ in the quadratic term of $\Sigma_{\mathrm{ex}}(\bm f,0)$ to normalize the covariance bound in Eq.~\eqref{eq:holevo}.

\begin{theorem}[Thermodynamic bound on sensing the force]\label{thm:force}
Let the centered charges $\delta Q_\alpha$ be linearly independent and span a subspace invariant under the evolution generated by $-\ln\gamma$. Let $\bm f$ and $\bm\zeta$ vary only in the affinity components conjugate to these charges. Consider independent input pairs $\rho_{\bm f,\bm\zeta}^{\otimes b}$, a conserving collision, and an estimator $\hat{\bm f}$ that is locally unbiased at $(\bm f,\bm\zeta)=(0,0)$ according to Eq.~\eqref{eq:lu}. Then
\begin{equation}
  \operatorname{Tr}(W\mathcal{Q}_{\bm f})\ge\operatorname{Tr}(W\tilde{V}_{\mathrm{ex}})+\bigl\|\sqrt W\tilde{\Omega}_{\mathrm{ex}}\sqrt W\bigr\|_1,\qquad\mathcal{Q}_{\bm f}=b\,(F^{\mathrm{KM}})^{1/2}\operatorname{Cov}_0(\hat{\bm f})\,(F^{\mathrm{KM}})^{1/2},
  \label{eq:forceTUR}
\end{equation}
for every real $W\succeq0$. For finite-dimensional carriers, the bound is approached as $b\to\infty$.
For exchange, the estimator $\hat{\bm f}=L^{-1}\bm x/b$ built from the outcome $\bm x$ of an unbiased joint measurement has $\mathcal{Q}_{\bm f}=\mathcal{Q}$.
\end{theorem}

\begin{proof}
By Sec.~\ref{sec:efficient}, optimal estimation of $\bm f$ does not depend on $U$, and conjugating Eq.~\eqref{eq:holevo} with $(F^{\mathrm{KM}})^{1/2}$ gives $\mathcal{Q}_{\bm f}\succeq\tilde{V}_{\mathrm{ex}}+i\tilde{\Omega}_{\mathrm{ex}}$, which yields Eq.~\eqref{eq:forceTUR} as in Eq.~\eqref{eq:Sbound} with $S=\sqrt W$.
For exchange, $L=K^Q$ and $\mathcal{B}=2K^Q$. Thus $\hat{\bm f}=L^{-1}\bm x/b$ has first-moment operators $P_\alpha$ for any unbiased joint measurement of $\bm D^{(b)}$. It satisfies Eq.~\eqref{eq:lu} and gives $\mathcal{Q}_{\bm f}=\mathcal{B}^{-1/2}\operatorname{Cov}_0(\bm x)\mathcal{B}^{-1/2}/b=\mathcal{Q}$.
For finite-dimensional carriers, Eq.~\eqref{eq:attainSM} for the exchange currents therefore proves asymptotic attainability for any known $U$.
\end{proof}

\emph{Hierarchy of Cram\'er--Rao bounds.}
For a rank-one weight $W=\bm u\bm u^{\mathsf{T}}$, the trace-norm term in the Holevo bound~\eqref{eq:forceTUR} vanishes. Since $\bm u$ is arbitrary, $\mathcal{Q}_{\bm f}\succeq\tilde{V}_{\mathrm{ex}}$. This is the SLD quantum Cram\'er--Rao bound, as Eqs.~\eqref{eq:sldGibbs} and~\eqref{eq:exdefs} give $\tilde{V}_{\mathrm{ex}}=(F^{\mathrm{KM}})^{1/2}(F^{\mathrm{SLD}})^{-1}(F^{\mathrm{KM}})^{1/2}$. Since $\tilde{V}_{\mathrm{ex}}\succeq\openone$ by Eq.~\eqref{eq:intrinsic}, this also implies the Kubo--Mori Cram\'er--Rao bound $\mathcal{Q}_{\bm f}\succeq\openone$.

\emph{Rotating charges.}
When the evolution generated by $-\ln\gamma$ rotates two centered charges into each other with $\nu>0$, $F^{\mathrm{KM}}\propto\openone_2$, $\tilde{V}_{\mathrm{ex}}=(\nu/2)\coth(\nu/2)\,\openone_2$ and $|\tilde{\Omega}_{{\mathrm{ex}},12}|=\nu/2$. Write $\Sigma_{\mathrm{ex}}^{(2)}=2\bm f^{\mathsf{T}}F^{\mathrm{KM}}\bm f$ for the quadratic term in $\Sigma_{\mathrm{ex}}(\bm f,0)$. For $\bm f\ne0$ this gives $(\mathcal{Q}_{\bm f})_{\alpha\alpha}=b\,\Sigma_{\mathrm{ex}}^{(2)}\operatorname{Var}_0(\hat f_\alpha)/(2|\bm f|^{2})$.
For $W=\openone_2$, Eq.~\eqref{eq:forceTUR} bounds the sum of the variances,
\begin{equation}
  \frac{\operatorname{Var}_0(\hat f_1)+\operatorname{Var}_0(\hat f_2)}{|\bm f|^{2}}=\frac{2\operatorname{Tr}\mathcal{Q}_{\bm f}}{b\,\Sigma_{\mathrm{ex}}^{(2)}}\ge\frac{1}{b\,\Sigma_{\mathrm{ex}}^{(2)}}\,\frac{4\nu}{1-e^{-\nu}}.
  \label{eq:sensingCR}
\end{equation}
Let $A=\mathcal{Q}_{\bm f}-\tilde{V}_{\mathrm{ex}}$. The matrix inequality $A-i\tilde{\Omega}_{\mathrm{ex}}\succeq0$ in the proof of Theorem~\ref{thm:force} gives $A\succeq0$ and $A_{11}A_{22}\ge\det A\ge\nu^2/4$.
With $v=\bigl(|\bm f|^2/(b\,\Sigma_{\mathrm{ex}}^{(2)})\bigr)\,\nu\coth(\nu/2)$, this gives the trade-off
\begin{equation}
  \bigl[\operatorname{Var}_0(\hat f_1)-v\bigr]\bigl[\operatorname{Var}_0(\hat f_2)-v\bigr]\ge v^{2}\tanh^{2}\frac\nu2 .
  \label{eq:sensingTradeoff}
\end{equation}
The variance sum in Eq.~\eqref{eq:sensingCR} corresponds to Eq.~\eqref{eq:sensing} of the main text.
For $W=\operatorname{diag}(t^{-1},t)$ with $t>0$, Theorem~\ref{thm:force} gives a sequence of measurements for which $A_{11}/t+tA_{22}\to\nu$. The two terms have product at least $\nu^2/4$, so both tend to $\nu/2$. Thus $\operatorname{Var}_0(\hat f_1)/v\to1+t\tanh(\nu/2)$ and $\operatorname{Var}_0(\hat f_2)/v\to1+t^{-1}\tanh(\nu/2)$. Varying $t$ traces the boundary of Eq.~\eqref{eq:sensingTradeoff} in these units.

\emph{Spin-$1/2$ probes.}
We now examine whether a finite number of spin pairs suffices to attain this boundary. We work in the rotated frame of Sec.~\ref{sec:swap} with physical transverse axes $(x,y)$. Let $\bm\theta=\mathcal E(r)\bm f/4$ and $\bm y=\mathcal E(r)\hat{\bm f}/4$. At the reference, with the common parameter held fixed, the first-order transverse Bloch displacements of the two spins are both $\bm\theta$. The SLDs for $(\theta_x,\theta_y)$ on $b$ pairs are therefore $(2\mathcal S_x,2\mathcal S_y)$. For these probes, the variance scale reduces to $v=8/[b\mathcal E(r)^2]$. Write $C=\operatorname{Cov}_0(\hat{\bm f})/v=2b\,\operatorname{Cov}_0(\bm y)$. Take $r\ge0$ by symmetry.

In a Naimark dilation of $\hat{\bm f}$ with pointers $O_\alpha$ and isometry $\mathcal V$, let $G_\alpha=\mathcal V^\dagger O_\alpha\mathcal V$ and $P_\alpha=4\mathcal S_\alpha/[b\mathcal E(r)]$. The orthogonality relation following Eq.~\eqref{eq:forcespan} gives $\operatorname{Tr}[\rho_b(G_\alpha-P_\alpha)P_\beta]=0$. Since $Z^P=v(\openone_2+ir\mathbb{J})$, we obtain
\begin{equation}
    E_\alpha=O_\alpha\mathcal V-\mathcal V P_\alpha,\qquad
    R_{\alpha\beta}=\frac1v\operatorname{Tr}(\rho_b E_\alpha^\dagger E_\beta),\qquad
    R=C-\openone_2-ir\mathbb{J} .
    \label{eq:spinresponse}
\end{equation}
The unweighted Gram matrix $T_{\alpha\beta}=\operatorname{Tr}(E_\alpha^\dagger E_\beta)/v$ is real. Indeed, $(O_\alpha\mathcal V)^\dagger(O_\beta\mathcal V)$ is Hermitian because the pointers commute, and the remaining terms are traces of products of two Hermitian operators. With $p=(1+r)/2$ and $q=1-p$, the extreme eigenvalues of $\rho_b$ give $q^{2b}T\preceq R\preceq p^{2b}T$. Combining the lower bound with the transpose of the upper bound gives
\begin{equation}
    R\succeq(q/p)^{2b}R^{\mathsf{T}},\qquad C-\openone_2\succeq i\delta_b\mathbb{J},\qquad
    \delta_b=r\coth(2b\,\operatorname{artanh} r)\quad(r>0).
    \label{eq:oneforceweighted}
\end{equation}
Only the first two conditions in Eq.~\eqref{eq:lu} were used. For an estimator locally unbiased at $r=0$, let $\bm m_r$ and $B_r$ be its mean and response matrix to $\bm f$ at a nearby reference $r>0$. At fixed $b$, finite dimensionality ensures continuity of the first two moments and $B_r\to B_0=\openone_2$ as $r\downarrow0$. Thus $B_r^{-1}(\hat{\bm f}-\bm m_r)$ satisfies both conditions for small $r>0$ and its covariance tends to the original one. The bound therefore extends to $r=0$ with $\delta_b=1/(2b)$.
Taking the determinant and applying the arithmetic--geometric mean inequality gives
\begin{equation}
  C-\openone_2\succ0,\qquad \det(C-\openone_2)\ge\delta_b^2>r^2,\qquad \frac{\operatorname{Tr} C}{2}\ge1+\delta_b .
  \label{eq:b1force}
\end{equation}
Since $(C_{11}-1)(C_{22}-1)\ge\delta_b^2>r^2=\tanh^2(\nu/2)$, no finite number of spin pairs attains the boundary in Eq.~\eqref{eq:sensingTradeoff}.
For $b=1$, $\delta_1=g_1=(1+r^2)/2$, so $\mathbb{E}_0|\bm y|^2\ge 1+g_1=(3+r^2)/2$. For the five-outcome measurement of Eq.~\eqref{eq:povm} with $p_1=1/(1+t)$, $t>0$, take $\hat{\bm f}=L^{-1}\bm x$. In this frame a common shift $\bm\zeta$ produces opposite transverse displacements of the two spins to first order, so their contributions to $\langle\bm x\rangle$ cancel. Equation~\eqref{eq:singletradeoff} gives $C_{11}=1+tg_1$ and $C_{22}=1+g_1/t$. Thus varying $t$ traces the entire one-pair boundary $(C_{11}-1)(C_{22}-1)=g_1^2$, with the minimum variance sum at $t=1$. Since $\mathcal{Q}_{\bm f}=C/\mathcal E(r)=\mathcal{Q}$ for these estimates, the orange curve in Fig.~\ref{fig:swap}(a) of the main text also gives the optimal trade-off for force sensing.
For $r\ne0$, a small rotation about either transverse axis changes the orthogonal Bloch component by $|r|$ times the angle in magnitude.
Multiplying the two-copy Nagaoka bound $(3+r^2)/(2r^2)$ on the sum of the angle variances~\cite{Conlon2023} by $r^2$ recovers the $b=1$ bound on $\mathbb{E}_0|\bm y|^2$. The same work reports an experimental realization of an optimal two-qubit measurement for these angles. At $r=0$ the angles are unidentifiable, but the displacement bound still holds.

For any $b$, choose an unbiased joint measurement of the two currents that minimizes $\operatorname{Tr} N$ and has $N=g_b\,bV$, as in Sec.~\ref{sec:swap}. Since $L=\mathcal E(r)\openone_2/4$, Eq.~\eqref{eq:swapcov} gives, for $\hat{\bm f}=L^{-1}\bm x/b$,
\begin{equation}
  \operatorname{Var}_0(\hat f_\alpha)=\frac{16\,\operatorname{Var}_0(x_\alpha)}{b^2\mathcal E(r)^2}
  =(1+g_b)v.
  \label{eq:uniform-variance}
\end{equation}
The ratio of the variance sum to the bound in Eq.~\eqref{eq:sensingCR} is $(1+g_b)/(1+|r|)\to1$ as $b\to\infty$.

\emph{Rescaling the outcomes by total-spin sector.}
The current measurement reproduces the mean currents in every input state, whereas local unbiasedness for force estimation fixes only the mean of the estimator and its first derivatives at the reference.
For one collision, this additional freedom leaves the minimum variance sum unchanged.
For $b\ge2$, several total-spin sectors contribute to the response. To test whether rescaling the outcomes separately in each sector can lower the variance sum obtained from Eq.~\eqref{eq:uniform-variance}, we first resolve the total spin $j$ and then perform the optimal current measurement. Since the projectors $\Pi_j$ commute with both currents and $\rho_b$, resolving $j$ preserves unbiasedness and $\operatorname{Tr} N$. For $j\ge1$ write
\begin{equation}
  A_j=\langle\Pi_j(\mathcal S_x^2+\mathcal S_y^2)\rangle,\qquad
  C_j=\Pr(j)\,\mathbb{E}_0[|\bm x|^2\mid j] .
\end{equation}
Sector $j$ contributes $C_j-A_j$ to $\operatorname{Tr} N$. Since the measurements in different sectors can be chosen independently, the optimal current measurement must minimize $C_j$ in each occupied sector.
Keeping these measurements fixed, we rescale their outcomes as $\bm y=c_j\bm x$, with $c_0=0$ and all coefficients chosen at the reference. By axial symmetry, $\mathbb{E}_0[\bm y\mid j]=0$. With the SLDs $2\mathcal S_x$ and $2\mathcal S_y$, sector $j$ contributes $c_jA_j\openone_2$ to the response of $\mathbb{E}\bm y$ to $\bm\theta$. Since $\Pi_j\mathcal S_{x,y}$ is invariant under interchange of $A$ and $B$ in this frame, the opposite first-order displacements induced by $\bm\zeta$ cancel separately in each sector. Thus local unbiasedness requires only $\sum_{j\ge1}c_j A_j=1$.

For $\hat{\bm f}=L^{-1}\bm x/b$, the rescaled estimate is $\bm y=\bm x/b$. The corresponding uniform choice $c_j=1/b$ for $j\ge1$ satisfies this constraint since $\sum_{j\ge1}A_j=\langle\mathcal S_x^2+\mathcal S_y^2\rangle=b$. By Cauchy--Schwarz, the minimum of $\mathbb{E}_0|\bm y|^2=\sum_{j\ge1}c_j^2 C_j$ over locally unbiased rescalings is attained precisely when $c_j\propto A_j/C_j$. For $j=1,2$, Sec.~\ref{sec:swap} gives $C_j=A_j+\langle\Pi_j|\mathcal S_z|\rangle$. Summing over $m$ gives
\begin{equation}
  \frac{C_1}{A_1}-\frac{C_2}{A_2}=\frac{(1-r^2)^2}{5+3r^2}>0 .
  \label{eq:sector-difference}
\end{equation}
For $b\ge2$, both sectors occur with positive probability, and Eq.~\eqref{eq:sector-difference} implies that the optimal coefficients satisfy $c_1\ne c_2$. Since $\operatorname{Tr}\operatorname{Cov}_0(\hat{\bm f})=2bv\,\mathbb{E}_0|\bm y|^2$, the optimal rescaling reduces the variance sum below the value $2(1+g_b)v$ obtained with the uniform choice.
Equation~\eqref{eq:b1force} gives the lower bound $\operatorname{Tr}\operatorname{Cov}_0(\hat{\bm f})\ge2(1+\delta_b)v>2(1+|r|)v$.
Thus, for $b\ge2$ and $|r|<1$, the minimum over all estimators satisfying Eq.~\eqref{eq:lu} obeys
\begin{equation}
  2(1+|r|)v<\min_{\hat{\bm f}}\operatorname{Tr}\operatorname{Cov}_0(\hat{\bm f})<2(1+g_b)v .
  \label{eq:spinrisk}
\end{equation}
The minimum exists by the compactness argument of Sec.~\ref{sec:swap}, since Eq.~\eqref{eq:lu} constrains only first moments.

\emph{Bosonic modes at arbitrary force.}
For a bosonic mode of frequency $\omega$ (Sec.~\ref{sec:bosons}), Eq.~\eqref{eq:familyzeta} is a Gaussian shift model with $K^{Q}=(k_{\mathrm{B}} T/\omega)\,\openone_2$ and $\Sigma_{\mathrm{ex}}=\Sigma_{\mathrm{ex}}^{(2)}=\bm f^{\mathsf{T}}K^{Q}\bm f$. Displacements map the local estimation problem at any $(\bm f,\bm\zeta)$ to that at the reference~\cite{Holevo2011}.
For $\bm f\ne0$, multiply Eq.~\eqref{eq:sensingCR} by $|\bm f|^2$. The identity $|\bm f|^2/\Sigma_{\mathrm{ex}}^{(2)}=\omega/(k_{\mathrm{B}}T)$ removes the force dependence from this bound and gives $v=\omega\nu\coth(\nu/2)/(bk_{\mathrm{B}}T)$ in Eq.~\eqref{eq:sensingTradeoff}, with $\nu=\hbar\omega/(k_{\mathrm{B}}T)$. The resulting bounds hold at every displacement, with local unbiasedness imposed and the variances evaluated there.
The coupling $-\bm F\cdot\bm R$ in the mode Hamiltonian defines the physical force $\bm F=-k_{\mathrm{B}} T\bm\lambda$. For the force difference $\Delta\bm F=-k_{\mathrm{B}} T\bm f$, the estimator $\Delta\hat{\bm F}=-k_{\mathrm{B}} T\hat{\bm f}$ satisfies
\begin{equation}
  \operatorname{Var}(\Delta\hat F_1)+\operatorname{Var}(\Delta\hat F_2)\ge\frac{4\hbar\omega^{2}(\bar n+1)}{b},\qquad \bar n=\frac{1}{e^{\hbar\omega/k_{\mathrm{B}} T}-1}.
  \label{eq:bounds}
\end{equation}
For one incoming pair, heterodyne detection of the two modes gives independent readings $\bm z_A$ and $\bm z_B$, each with covariance $\hbar(\bar n+1)\openone_2$. By Eq.~\eqref{eq:bosmoments}, $\Delta\hat{\bm F}=\omega(\bm z_A-\bm z_B)$ is unbiased. Each component of this estimate has variance $2\hbar\omega^2(\bar n+1)$, so the variance sum attains the bound in Eq.~\eqref{eq:bounds} for $b=1$.

We can also estimate the force difference by measuring the two quadrature currents on the outgoing carriers. For the collision in Eq.~\eqref{eq:onemode} with $\sin(\phi/2)\ne0$, the meter in Eq.~\eqref{eq:bosN} with $W=\openone_2$ has $N_1=|i\Omega|$. Summing the readings over $b$ independent collisions and using Eq.~\eqref{eq:bosthermal} gives $\operatorname{Cov}(\bm x)=b(V+N_1)=2b\hbar\sin^{2}(\phi/2)(\bar n+1)\,\openone_2$. From Eq.~\eqref{eq:bosL}, $LL^{\mathsf{T}}=(k_{\mathrm{B}} T/\omega)^{2}\sin^{2}(\phi/2)\,\openone_2$. Thus the estimator $\hat{\bm f}=L^{-1}\bm x/b$ also attains Eq.~\eqref{eq:bounds} after conversion to physical units.

\end{document}